\documentclass{article}

\usepackage{graphicx}

\graphicspath{{figures/}}

\usepackage{amssymb}
\usepackage{svg}
\usepackage{arxiv}
\usepackage[utf8]{inputenc} 
\usepackage[T1]{fontenc}    
\usepackage{CJKutf8} 
\usepackage{url}            
\usepackage{booktabs}       
\usepackage{amsfonts}       
\usepackage{nicefrac}       
\usepackage{microtype}      
\usepackage{lipsum}
\usepackage{graphicx}
\usepackage[colorlinks]{hyperref}
\usepackage{longtable}
\usepackage{tabularx}
\usepackage{multirow}
\usepackage{amsmath} 
\usepackage{comment}
\usepackage{algorithm}
\usepackage{amsmath}
\usepackage{algpseudocode}
\usepackage{booktabs}
\usepackage{caption}
\usepackage{placeins}
\usepackage{xcolor}
\usepackage{tcolorbox}
\tcbuselibrary{breakable} 
\usepackage{appendix}
\usepackage{subcaption}
\usepackage[
  style=numeric, 
  sorting=none,
  maxbibnames=10,    
  minbibnames=3,     
  maxcitenames=1     
]{biblatex}

\usepackage{booktabs,tabularx,array,makecell,multirow,threeparttable}
\usepackage[table]{xcolor}
\definecolor{evalblue}{RGB}{237,244,250}
\definecolor{evalgray}{RGB}{76,88,102}
\providecommand{\evalmissing}{\textemdash}
\providecommand{\evalNA}{\textit{n/a}}
\providecommand{\evaltodo}[1]{\textit{[Fill: #1]}}

\providecommand{\evalgroup}[2]{\multicolumn{#1}{l}{\textit{#2}}\\[2pt]}
\providecommand{\evalhead}[2]{\makecell{#1\\#2}}
\providecommand{\evalours}{\textbf{SkyAudio-V1}}
\providecommand{\evaloursrow}{\rowcolor{evalblue}}
\newcolumntype{L}{>{\raggedright\arraybackslash}X}

\bibliography{template}

\graphicspath{ {./images/} }

\title{\textbf{SkyAudio-V1}: Full-Scene Audio Understanding, Generation, and Editing}

\author{
 SkyAudio Team \\
  Skywork AI \\
}

\begin{document}
\maketitle

\begin{abstract}
    We present \textbf{SkyAudio-V1}, a unified model for full-scene audio understanding, generation, and editing. SkyAudio-V1 combines an audio tokenizer designed to support understanding, reconstruction, and generation with a Transfusion backbone. It handles speech, music, sound effects, and complex acoustic scenes that combine multiple audio elements. Its speech generation capabilities span over 400 languages and 26 Chinese dialects, supporting both standalone speech and speech embedded in rich acoustic scenes with background sounds and music. The model generates audio with durations ranging from 3 seconds to 5 minutes. Beyond generation, SkyAudio-V1 supports over 70 distinct editing task types, spanning both single- and multi-audio editing, with input clips serving as editing targets or references that guide the requested changes. Evaluations across a broad suite of public benchmarks demonstrate strong performance on speech synthesis and audio editing benchmarks, with competitive results across other audio domains.  We further introduce \textbf{SkyAudio-EditBench}, a comprehensive benchmark for single- and multi-audio editing across diverse audio domains and complex mixed-audio scenes. The benchmark is publicly available at \url{https://github.com/SkyworkAI/SkyAudio-V1}.
\end{abstract}

\section{Introduction}
\label{sec:introduction}

Real-world audio is inherently heterogeneous. Speech, music, sound effects, and environmental ambience may occur independently or coexist within the same recording, with their temporal and acoustic relationships jointly defining a scene. A general-purpose audio model should support understanding, generation, and modification across this spectrum. Recent audio-language and omni-modal models increasingly integrate audio understanding and production within shared frameworks. Qwen3.8-Omni and MiMo-Audio advance broad audio understanding and spoken interaction~\cite{qwen2026qwen38omni,xiaomi2025mimoaudio}. More directly addressing general audio unification, UALM jointly models audio understanding, text-to-audio generation, and reasoning, while UniAudio 2.0 studies unified understanding and generation across speech, sound, and music~\cite{tian2025ualm,yang2026uniaudio2}. These efforts pursue two complementary goals: unifying the tasks performed on audio and broadening the acoustic domains that a model can represent.

Full-scene audio brings these goals together in recordings where speech, music, and environmental sounds coexist. AudioChat and Audio-Omni investigate unified understanding, generation, and editing of rich acoustic content~\cite{chen2026audiochat,tian2026audioomni}, while Qwen-Audio-3.0-Gen-Preview and MiDashengLM-Gen explore coherent mixed-scene generation~\cite{dai2026qwenaudiogen,sun2026midashenglmgen}. Recent editors further emphasize selective control and preservation of surrounding content~\cite{ma2026auk,zhang2026anyedit}. Building on these advances, we study a coupled design challenge: preserving acoustic detail for reconstruction and editing, exposing semantics for understanding, and providing a tractable representation for generation across heterogeneous scenes. This motivates our combined design of the audio tokenizer, unified backbone, and training data.

We start from the audio tokenizer, which defines the information available to both downstream understanding and generative modeling. Full-scene modeling requires a representation that preserves heterogeneous acoustic content, exposes useful semantics, and remains tractable for generation. We adopt a continuous tokenizer trained on diverse recordings, including standalone speech, music, sound effects, and audio from video scenes. Continuous latents avoid an explicit vector-quantization bottleneck and provide a direct target space for continuous diffusion and flow modeling. However, reconstruction fidelity alone does not guarantee a semantically organized or easily modeled latent space. Recent visual tokenizer studies show that semantic objectives can improve the reconstruction--generation trade-off and downstream generative training~\cite{yao2025vavae,yao2025vtp}. This motivates considering downstream objectives during tokenizer pre-training rather than optimizing reconstruction in isolation.

To this end, we combine acoustic reconstruction with multitask language supervision and auxiliary generative training. An auxiliary LLM decoder provides a shared text interface for heterogeneous audio-to-text objectives, allowing semantic supervision to extend beyond a single captioning task. This design is informed by recent language-supervised representation learning in vision and audio~\cite{fang2026genlip,gong2026mossaudiotokenizer}. Complementing semantic supervision, we omit the conventional Gaussian KL penalty and incorporate unconditional flow-matching training with exponential-moving-average (EMA) stabilization. Recent audio work similarly demonstrates the value of exposing learned representations to latent generative objectives~\cite{parker2026same,shi2026uniteaudio}. Our tokenizer pre-training therefore targets acoustic fidelity, semantic accessibility, and generative tractability together, with the aim of reducing the mismatch between representation learning and downstream modeling.

Building on this tokenizer, we introduce \textbf{SkyAudio-V1}, a unified model for full-scene audio understanding, generation, and editing. SkyAudio-V1 adopts a Transfusion-based Mixture-of-Transformers (MoT) backbone, combining language modeling with continuous audio generation~\cite{zhou2024transfusion,liang2025mot}. Starting from a pretrained LLM, we introduce modality-specific audio parameters and jointly train understanding, generation, and editing tasks. Modality-specific processing provides capacity for acoustic modeling, while global attention enables interaction between textual instructions and audio content. Task-aware data mixtures balance these complementary learning requirements within a single model.

Data construction is equally important for modeling complex scenes. We develop domain-specialized captioners for speech and music, together with visually guided captioning for audio-video scenes. These annotation pipelines provide descriptions of heterogeneous acoustic content; visual context is used during data preparation to enrich scene descriptions. We combine the resulting resources with understanding, generation, and editing data through staged pre-training, continued pre-training, and supervised fine-tuning. Across these stages, we vary task mixtures and audio-duration distributions to support both short recordings and minute-scale scenes.

Our editing coverage spans five broad families: signal-level and acoustic transformations; sound-scene entity and attribute editing; music editing; speech editing; and temporal or structural manipulation. These tasks support single- and multi-audio inputs, with clips serving as editing targets or references. Editing quality depends on both executing the requested transformation and preserving task-specific non-target content, as emphasized by recent benchmark studies~\cite{ma2026mmae}. We therefore introduce and publicly release \textbf{SkyAudio-EditBench} to facilitate systematic evaluation across diverse audio domains and complex mixed-audio scenes. Figure~\ref{fig:editbench_task_families} gives the benchmark task inventory.

SkyAudio-V1 supports speech generation in over 400 languages and 26 Chinese dialects, including speech embedded in scenes containing background sounds and music. The complete language and dialect inventories
are provided in Appendix~\ref{app:language_coverage}. Its generation capabilities span durations from 3 seconds to 5 minutes across scene types. Evaluations across a broad suite of public benchmarks demonstrate strong performance on speech synthesis and audio editing benchmarks, with competitive
results across other audio domains. Our contributions are summarized as follows:
\begin{itemize}
    \item \textbf{Task-aware continuous audio tokenization.} We develop a full-scene tokenizer that combines reconstruction, multitask language supervision, and EMA-stabilized unconditional flow-matching training, addressing semantic and generative requirements during representation learning.
    \item \textbf{Unified full-scene audio modeling.} We integrate the tokenizer with a Transfusion-based MoT backbone for audio understanding, generation, and single- and multi-audio editing, supporting broad multilingual speech capabilities and generation from 3 seconds to 5 minutes across scene types.
    \item \textbf{Cross-domain data and staged training.} We construct supervision with speech, music, and visually guided scene captioners, and combine heterogeneous tasks and durations through pre-training, continued pre-training, and supervised fine-tuning.
    \item \textbf{Public audio editing evaluation.} We introduce and release SkyAudio-EditBench for evaluating editing across diverse acoustic domains, input roles, and mixed-audio scenes.
\end{itemize}

\section{Related Work}
\label{sec:related_work}

\subsection{Audio Generative Models}
\label{sec:audio_generative_models}

Recent audio generators use autoregressive token modeling, continuous
diffusion or flow matching, and hybrid combinations of these approaches.
Domain-specialized systems illustrate their complementary strengths.
CosyVoice 3 combines multitask-supervised speech tokenization with scaling
and post-training for multilingual speech synthesis~\cite{du2025cosyvoice3}.
ACE-Step 1.5 uses language-model planning to guide a diffusion Transformer
for music generation~\cite{gong2026acestep15}, while Stable Audio 3 operates
on semantic-acoustic continuous latents for variable-length music and
sound generation, inpainting, and continuation~\cite{evans2026stableaudio3}.

Unified audio models extend generation to shared interfaces for perception
and reasoning. UALM combines audio understanding, reasoning, and codec-token
generation within a shared language model~\cite{tian2025ualm}. UniAudio 2.0
introduces text-aligned reasoning and reconstruction tokens for unified
autoregressive modeling across speech, sound, and music~\cite{yang2026uniaudio2}.
Along a continuous-latent route, AudioChat jointly optimizes language
modeling and diffusion for audio storytelling, understanding, and
interactive editing~\cite{chen2026audiochat}. Audio-Omni instead couples
a frozen multimodal language model with a trainable diffusion Transformer,
supporting understanding, generation, and editing across general sound,
music, and speech~\cite{tian2026audioomni}.

Mixed-scene generation further requires coordinating heterogeneous sound
sources and their temporal relationships. Qwen-Audio-3.0-Gen-Preview uses
structured temporal descriptions and a non-autoregressive diffusion
Transformer to synthesize mixed waveforms~\cite{dai2026qwenaudiogen}.
MiDashengLM-Gen combines an autoregressive language model with conditional
flow matching for speech, music, and sound-effect scenes~\cite{sun2026midashenglmgen}.
Mixed-scene generation is also supported in audiovisual settings:
recent models, including Kling 3.0 and 4.0~\cite{kling2026v3,kling2026v4},
Seedance 2.0 and 2.5~\cite{seedance2026v2,seed2026v25},
Wan 3.0~\cite{wan2026v3}, MiniMax H3~\cite{minimax2026h3},
and SkyReels-V4~\cite{chen2026skyreelsv4}, generate video together with
synchronized audio, extending the coordination of heterogeneous sound
sources to visually grounded scenes.

Representation learning complements these architectural developments.
MOSS-Audio-Tokenizer studies scalable causal Transformer-based discrete
tokenization across audio domains~\cite{gong2026mossaudiotokenizer}, while
SAME combines continuous audio reconstruction with semantic and generative
alignment objectives~\cite{parker2026same}. These studies motivate treating
the tokenizer as part of downstream model design.

\subsection{Controllable Audio Generation}
\label{sec:controllable_audio_generation}

Controllable generation supplements textual descriptions with acoustic,
temporal, or reference-based constraints. Audio ControlNet supports
loudness, pitch, and event-roll conditioning, and extends these controls
to temporally specified event insertion and removal~\cite{zhu2026audiocontrolnet}.
Such interfaces provide explicit control over how sound events evolve
within a recording.

Instruction-guided editing additionally requires executing a requested
change while preserving unaffected content. AUDIT established an early
latent-diffusion formulation trained on instruction--source--target
triplets~\cite{wang2023audit}. MMEDIT expands the operation set to event,
attribute, and temporal transformations through audio-language-model
conditioning~\cite{tao2025mmedit}. AudioWeave jointly models text-to-audio
generation and multiple editing tasks through joint condition modeling
and progressive training~\cite{dong2026audioweave}.

Domain-specific systems reveal distinct preservation requirements.
AuK unifies speech generation with content, paralinguistic, acoustic,
enhancement, and separation tasks~\cite{ma2026auk}. For music, AURA combines
dialogue history and reference audio to support conversational editing
with content-preserving conditioning~\cite{trinh2026aura}. UNISON addresses
mixed speech-and-sound generation and scene-level editing~\cite{li2026unison},
while AnyEdit edits speech and singing in real recordings while retaining
surrounding noise, reverberation, and background music~\cite{zhang2026anyedit}.

Evaluation must therefore consider both instruction execution and
consistency of non-target content. MMAE provides rubric-based assessment
across speech, sound, music, and their mixtures~\cite{ma2026mmae}.
SkyAudio-V1 studies these requirements with a task-aware tokenizer and
a shared audio MoT pathway for understanding, generation, and editing.
SkyAudio-EditBench complements existing evaluations by organizing
cross-domain and mixed-scene editing around single- and multi-audio
inputs, with distinct roles for edit sources and conditioning references.

\section{Model Design}
\subsection{Task-Aware Continuous Audio Tokenizer}
\label{sec:audio_tokenizer}

We develop a continuous audio tokenizer with a shared audio encoder and
three task-specific decoders: a semantic decoder for audio understanding,
a generative decoder for latent distribution modeling, and a reconstruction
decoder for waveform recovery. These decoders jointly supervise
complementary aspects of the learned representation, encouraging semantic
informativeness, generative tractability, and acoustic fidelity. The
tokenizer builds on the Transformer Resampling Blocks of
SAME-L~\cite{parker2026same}, with additional Transformer blocks for
deeper contextual interactions.
The tokenizer is trained on speech, music, sound effects, and complex
recordings containing multiple interacting sources.

\begin{figure*}[t]
    \centering
    \includegraphics[width=\textwidth]{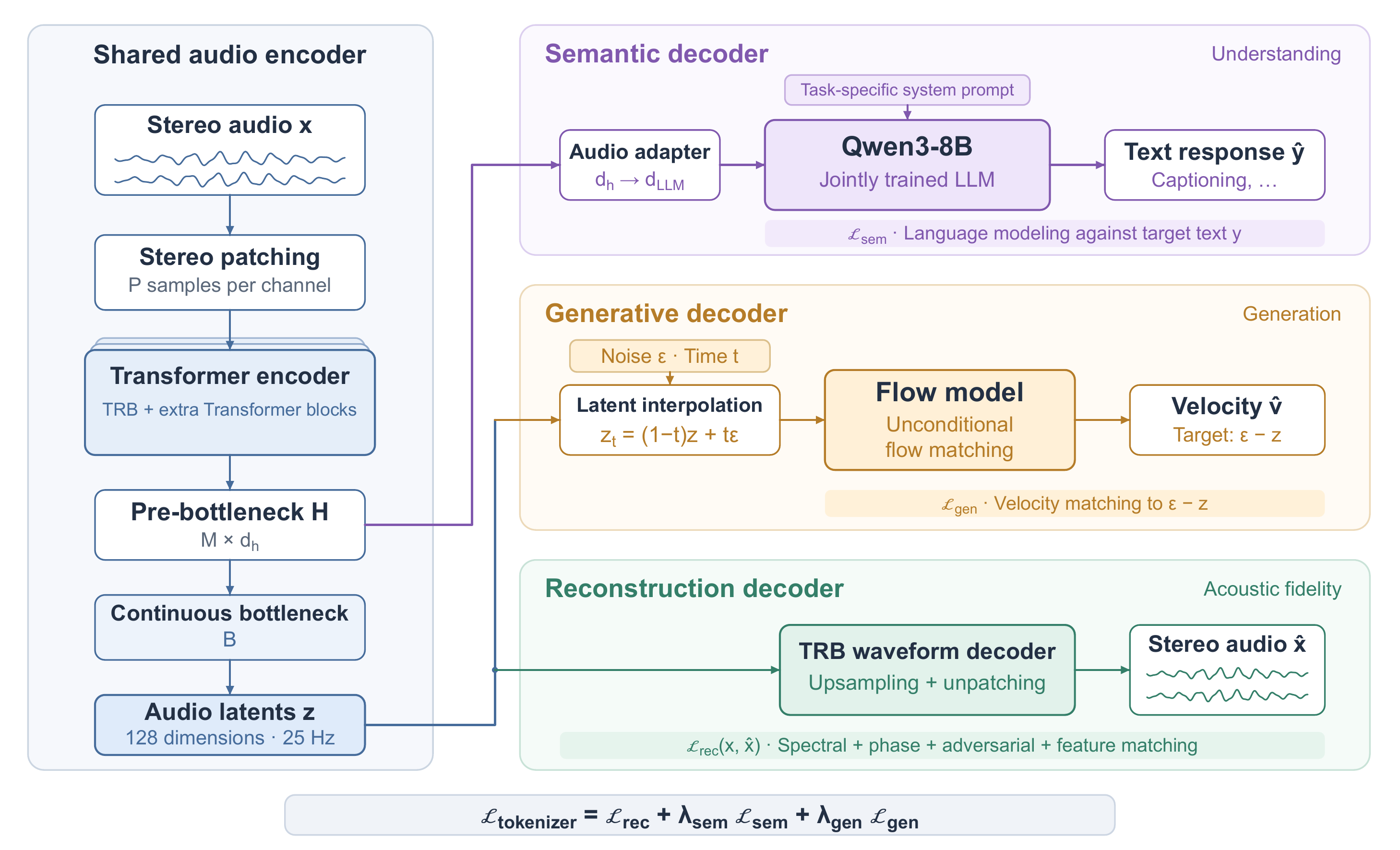}
    \caption{Overview of the task-aware continuous audio tokenizer.
    The shared encoder builds on the TRBs of SAME~\cite{parker2026same}.
    Pre-bottleneck features $\mathbf{H}$ feed a jointly trained
    Qwen3-8B semantic decoder~\cite{qwen2025qwen3} through an audio adapter,
    following the audio--text integration scheme of
    Qwen3-Omni~\cite{xu2025qwen3omni}. The bottleneck produces
    128-dimensional continuous latents at 25 Hz for waveform
    reconstruction and auxiliary unconditional flow matching.
    Task-specific system prompts specify the understanding task, and
    the three decoder objectives jointly supervise the shared encoder.}
    \label{fig:audio_tokenizer}
\end{figure*}

Figure~\ref{fig:audio_tokenizer} summarizes the tokenizer architecture.
The semantic decoder reads pre-bottleneck features, while the generative
and reconstruction decoders use the continuous bottleneck representation.

\paragraph{Shared encoder and continuous bottleneck.}
Let $\mathbf{x}\in\mathbb{R}^{2\times T}$ denote a stereo waveform sampled
at $f_s$, with duration $\tau=T/f_s$. We first partition each channel into
non-overlapping patches of $P$ samples and concatenate the two channels
within each patch:
\begin{equation}
    \mathbf{p}=\operatorname{Patch}_{P}(\mathbf{x})
    \in\mathbb{R}^{K\times 2P},
    \qquad K=\lceil T/P\rceil,
\end{equation}
where padding is applied when necessary. This reversible operation changes
the temporal resolution without discarding waveform samples.

Temporal resampling is performed using Transformer Resampling Blocks (TRBs).
A downsampling TRB interleaves its input embeddings with learnable output
slots, processes the resulting sequence with a stack of self-attention
layers, and retains the output slots as the resampled sequence. An
upsampling TRB reverses the ratio of input and output slots. We augment
this TRB-based backbone with additional Transformer blocks to allow more
contextual processing beyond the resampling backbone.

We distinguish the features immediately preceding the bottleneck from the
final compressed representation:
\begin{equation}
    \mathbf{H}=E_{\phi}(\mathbf{p})
        \in\mathbb{R}^{M\times d_h},
    \qquad
    \mathbf{z}=B_{\eta}(\mathbf{H})
        \in\mathbb{R}^{N\times 128}.
    \label{eq:tokenizer_encoding}
\end{equation}
Here $E_{\phi}$ denotes the augmented encoder and $B_{\eta}$ denotes the
continuous bottleneck. The overall temporal compression is configured to
produce tokens at \textbf{25 Hz}, such that $N\approx25\tau$. Each token
therefore represents approximately 40 ms of audio and contains 128
continuous values. The semantic decoder operates on $\mathbf{H}$,
whereas the reconstruction and generative decoders are trained using
$\mathbf{z}$. This routing exposes the shared encoder to all three
training tasks while preserving a compact continuous interface for
waveform reconstruction and latent generation.

\paragraph{Semantic decoder for audio understanding.}
The semantic decoder $D^{\mathrm{sem}}_{\omega}$ is initialized from
Qwen3-8B~\cite{qwen2025qwen3} and operates on $\mathbf{H}$ immediately
before the bottleneck. A learnable adapter maps these audio features to
the language model's embedding dimension:
\begin{equation}
    \mathbf{A}=A_{\psi}(\mathbf{H})
    \in\mathbb{R}^{M\times d_{\mathrm{LLM}}}.
\end{equation}
Following the audio--text integration scheme of
Qwen3-Omni~\cite{xu2025qwen3omni}, these continuous embeddings are inserted
at the audio positions of the language model's input sequence. We adopt
shared-axis rotary position indexing for audio and text, corresponding
to the audio--text case of its time-aligned multimodal RoPE. With no
visual inputs in this branch, the shared position indices reduce to
one-dimensional rotary indexing along the sequence.

Each understanding task $k$ has a dedicated system prompt $s_k$ specifying
the required output. Audio captioning forms the primary semantic task,
while additional audio understanding tasks share the same audio-to-text
interface. Given an optional user instruction $u$ and target response
$\mathbf{y}=(y_1,\ldots,y_L)$, the semantic objective is
\begin{equation}
    \mathcal{L}_{\mathrm{sem}}
    =-\mathbb{E}_{(\mathbf{x},k,u,\mathbf{y})}
    \left[
        \frac{1}{L}\sum_{j=1}^{L}
        \log p_{\omega}\!\left(
            y_j\mid s_k,u,\mathbf{A},\mathbf{y}_{<j}
        \right)
    \right].
    \label{eq:tokenizer_semantic}
\end{equation}
The audio encoder, adapter, and all Qwen3-8B parameters are jointly
optimized. This objective supervises the shared encoder through the
pre-bottleneck features, while reconstruction and flow matching operate
on the compressed latent representation. Language modeling provides the
semantic training signal without additional semantic regression or
contrastive alignment objectives.

\paragraph{Generative decoder for latent modeling.}
The auxiliary generative decoder $D^{\mathrm{gen}}_{\xi}$ is implemented
as an unconditional flow-matching model. It learns a velocity field over
the bottleneck latent space, providing a generative training signal to
the shared encoder. Following the data-to-noise convention, we construct
\begin{equation}
    \mathbf{z}_t=(1-t)\mathbf{z}+t\boldsymbol{\epsilon},
    \qquad
    \boldsymbol{\epsilon}\sim
        \mathcal{N}(\mathbf{0},\sigma_{\epsilon}^{2}\mathbf{I}),
    \quad t\sim p(t),
\end{equation}
where $\sigma_{\epsilon}$ denotes the noise scale. The generative decoder
receives $\mathbf{z}_t$ and $t$ and predicts the interpolation velocity:
\begin{equation}
    \mathcal{L}_{\mathrm{gen}}
    =\mathbb{E}_{\mathbf{x},t,\boldsymbol{\epsilon}}
    \left[
        \frac{1}{128N}
        \left\|
            D^{\mathrm{gen}}_{\xi}(\mathbf{z}_t,t)
            -(\boldsymbol{\epsilon}-\mathbf{z})
        \right\|_{F}^{2}
    \right].
    \label{eq:tokenizer_flow}
\end{equation}
This decoder receives no text or task conditioning. Its loss is
jointly optimized with the tokenizer, allowing gradients to reach the
encoder through $\mathbf{z}$ and encouraging a representation amenable
to flow-based generation. An exponential-moving-average update is used
for stabilization during joint training. We omit the KL regularization
term and instead use this explicit generative objective alongside
reconstruction and semantic supervision.

\paragraph{Reconstruction decoder for acoustic fidelity.}
The reconstruction decoder $D^{\mathrm{rec}}_{\theta}$ maps the compressed
latent sequence back to a stereo waveform:
\begin{equation}
    \hat{\mathbf{x}}=D^{\mathrm{rec}}_{\theta}(\mathbf{z}).
\end{equation}
It uses upsampling TRBs followed by inverse patching. We train this decoder
with a SAME-style objective combining multi-resolution spectral and
phase-aware losses. At STFT resolution $r$, the terms
$\mathcal{L}_{\mathrm{SC}}^{(r)}$,
$\mathcal{L}_{\mathrm{LM}}^{(r)}$, and
$\mathcal{L}_{\mathrm{phase}}^{(r)}$ measure spectral contrast, adaptive
log-magnitude discrepancy, and phase-sensitive reconstruction error,
respectively. The spectral objective is
\begin{equation}
    \mathcal{L}_{\mathrm{spec}}
    =\sum_{r\in\mathcal{R}}\left(
        \lambda_{\mathrm{sc}}\mathcal{L}_{\mathrm{SC}}^{(r)}
        +\lambda_{\mathrm{lm}}\mathcal{L}_{\mathrm{LM}}^{(r)}
        +\lambda_{\mathrm{ph}}\mathcal{L}_{\mathrm{phase}}^{(r)}
    \right).
\end{equation}
We additionally use an adversarial generator loss
$\mathcal{L}_{\mathrm{adv}}^{G}$ and a discriminator feature-matching loss
$\mathcal{L}_{\mathrm{feat}}$, giving
\begin{equation}
    \mathcal{L}_{\mathrm{rec}}
    =\mathcal{L}_{\mathrm{spec}}
    +\lambda_{\mathrm{adv}}\mathcal{L}_{\mathrm{adv}}^{G}
    +\lambda_{\mathrm{feat}}\mathcal{L}_{\mathrm{feat}}.
    \label{eq:tokenizer_acoustic}
\end{equation}
The phase term includes instantaneous-frequency, group-delay, and complex
spectral discrepancies, following SAME~\cite{parker2026same}. Discriminators
are optimized using their corresponding discriminator objective.

\paragraph{Overall objective.}
The shared encoder, continuous bottleneck, and three task-specific decoders
are jointly trained with
\begin{equation}
    \mathcal{L}_{\mathrm{tokenizer}}
    =\mathcal{L}_{\mathrm{rec}}
    +\lambda_{\mathrm{sem}}\mathcal{L}_{\mathrm{sem}}
    +\lambda_{\mathrm{gen}}\mathcal{L}_{\mathrm{gen}}.
    \label{eq:tokenizer_total}
\end{equation}
The three objectives encourage acoustic fidelity, task-relevant semantics,
and latent generative tractability, respectively.

\subsection{Unified Audio Modeling with Transfusion}
\label{sec:transfusion}

\begin{figure*}[t]
    \centering
    \includegraphics[width=\textwidth]{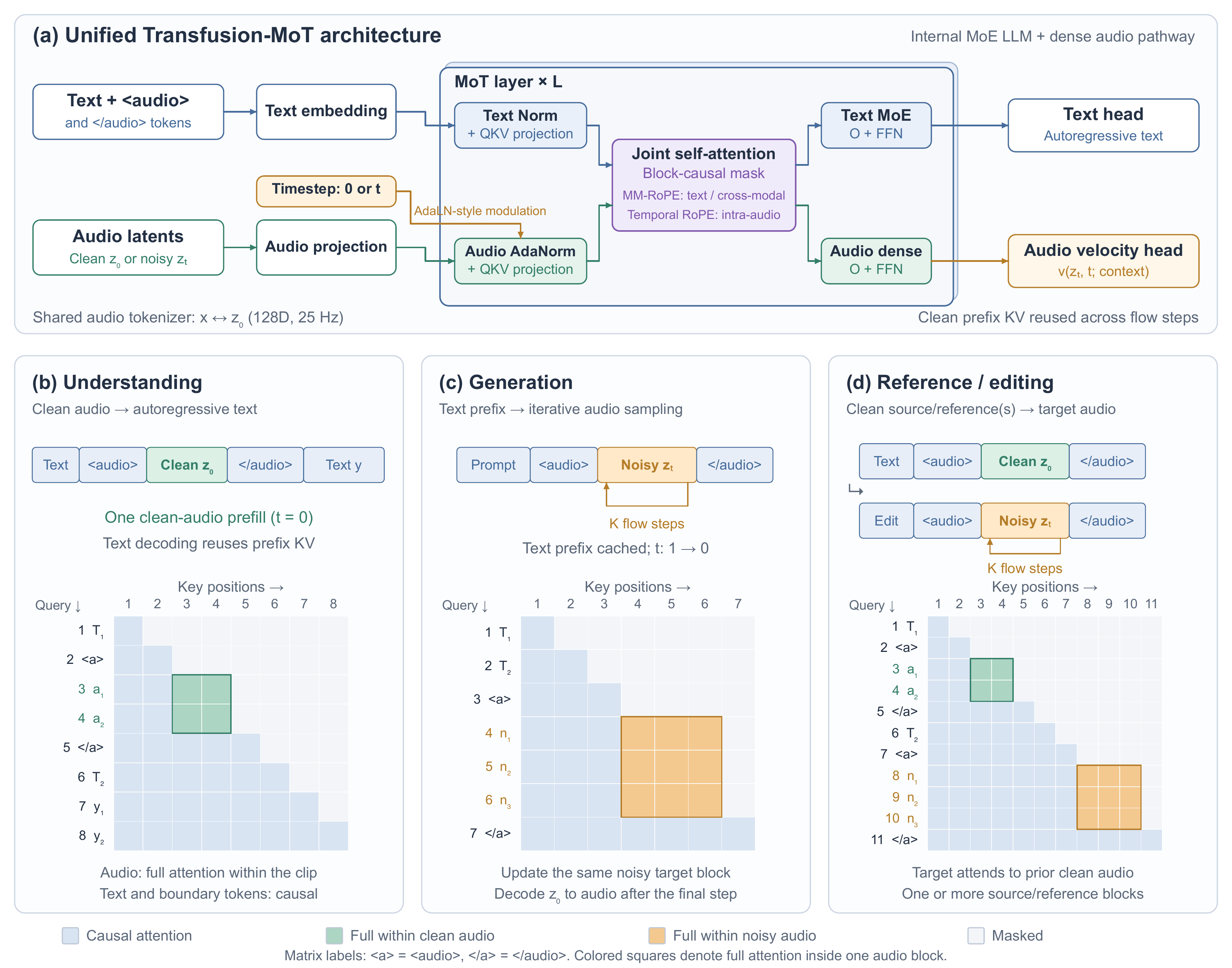}
    \caption{Unified Transfusion--MoT architecture and task configurations.
    (a) The pretrained text MoE and the dense audio pathway interact through
    joint self-attention, with timestep-conditioned adaptive normalization
    in the audio pathway. Two parallel rotary encodings represent
    sequence-level multimodal positions and audio-local temporal positions.
    (b--d) Understanding uses clean audio and autoregressive text decoding;
    generation iteratively updates a noisy audio target; reference and
    editing tasks additionally condition on clean audio inputs.
    Each mask is causal globally and bidirectional within each individual
    continuous audio block. Boundary tokens remain causal. Green and orange
    squares mark clean and noisy audio blocks, respectively; grey cells are
    masked. Matrix lengths are illustrative.}
    \label{fig:transfusion_overview}
\end{figure*}

We unify audio understanding, generation, and editing within a
Transfusion-based architecture~\cite{zhou2024transfusion}, as illustrated
in Figure~\ref{fig:transfusion_overview}. Starting from an internal
pretrained mixture-of-experts (MoE) language model, we introduce a
dedicated dense audio pathway following the Mixture-of-Transformers
(MoT) design~\cite{liang2024mot}. Text tokens retain the MoE pathway,
while audio tokens use modality-specific attention projections,
normalization, and dense feed-forward parameters. Both pathways
interact through joint self-attention. The same audio tokenizer and
dense audio parameters serve all three task types.

\paragraph{Unified sequence and attention.}
The tokenizer encodes an input waveform into clean continuous latents
$\mathbf{z}_0$; noisy latents $\mathbf{z}_t$ are constructed directly in
latent space. A shared audio input projection accepts either form.
Each audio sequence is enclosed by the discrete boundary tokens
\texttt{<audio>} and \texttt{</audio>}, which are processed by the text
pathway. We use causal attention across the joint sequence and
bidirectional attention within each individual audio latent block,
following the block-causal pattern also used by
Qwen-Image 2.1~\cite{qwen2026image21}. For query position $i$ and key
position $j$, the additive attention mask is
\begin{equation}
    M_{ij}=\begin{cases}
        0, & j\leq i\ \text{or}\ (b_i=b_j\geq0),\\
        -\infty, & \text{otherwise},
    \end{cases}
    \label{eq:transfusion_mask}
\end{equation}
where $b_i$ identifies an audio latent block, and $b_i=-1$ for text and
boundary tokens. Consequently, later audio blocks can attend to
earlier conditioning audio, while earlier blocks cannot access future
targets. Two parallel rotary positional encodings serve complementary
roles: multimodal RoPE represents text positions and cross-modal
sequence organization, while one-dimensional temporal RoPE represents
positions within audio for intra-audio interactions.

\paragraph{Timestep conditioning and audio generation.}
The audio pathway incorporates the flow timestep through adaptive
normalization (AdaLN-style modulation)~\cite{peebles2023dit}. At layer $\ell$, its general form is
\begin{equation}
    \operatorname{AdaNorm}_{\ell}(\mathbf{h}_i,t_i)
    =\bigl(1+\gamma_{\ell}(e(t_i))\bigr)
      \odot\operatorname{Norm}_{\ell}(\mathbf{h}_i)
      +\beta_{\ell}(e(t_i)),
\end{equation}
where $e$ is a timestep embedding. Clean conditioning audio uses
$t_i=0$, and target audio uses the sampled timestep $t_i=t$. Text
conditioning receives no target-timestep modulation. Together with
the block-causal mask, this keeps conditioning-prefix activations
fixed and permits their keys and values to be cached across generation
steps.

For generation, we train a conditional flow model using
\begin{equation}
    \begin{aligned}
        \mathbf{z}_t
        &=(1-t)\mathbf{z}_0+t\boldsymbol{\epsilon},\\
        \mathcal{L}_{\mathrm{flow}}
        &=\mathbb{E}\!\left[
            \left\|v_{\Theta}(\mathbf{z}_t,t;\mathcal{C})
            -(\boldsymbol{\epsilon}-\mathbf{z}_0)\right\|_F^2
        \right].
    \end{aligned}
    \label{eq:transfusion_flow}
\end{equation}
where $\boldsymbol{\epsilon}\sim\mathcal{N}(\mathbf{0},\mathbf{I})$ and
$\mathcal{C}$ denotes the preceding text and optional clean audio.
At inference, multi-step integration from $t=1$ to $t=0$ transforms
Gaussian noise into an audio latent sequence, which the tokenizer's
reconstruction decoder converts to a waveform. Successive flow steps
update the same target block in place.

\paragraph{Task configurations and training.}
Figure~\ref{fig:transfusion_overview}(b--d) shows the three sequence
formats and their masks. Understanding pre-fills interleaved text and
clean audio once, then generates text using cached prefix keys and
values. Generation places a noisy target after the text prompt;
reference-conditioned generation and editing additionally include
clean source or reference audio in the prefix. All configurations
are jointly trained with $\mathcal{L}_{\mathrm{LM}}+
\lambda_{\mathrm{flow}}\mathcal{L}_{\mathrm{flow}}$, applying next-token
cross-entropy to supervised text positions and flow matching to target
audio positions.

\providecommand{\datafill}[1]{\emph{[Fill: #1]}}

\section{Data Construction}
\label{sec:data_construction}

We construct audio understanding, generation, and reference/editing
supervision from a source-audio pool spanning approximately five million
hours. The collection covers speech, music, sound effects, and recordings
in which these elements coexist. Recordings can contribute to multiple
tasks through different annotations or paired transformations. We describe the three data
interfaces below, with stage-specific task mixtures presented in
Section~\ref{sec:training_strategy}.

\subsection{Audio Understanding Data}
\label{sec:data_understanding}

We organize audio-to-text (A2T) supervision into six task families.
\emph{Transcription and lyrics} recover spoken and sung linguistic
content, including timestamped transcription where available.
\emph{Speech and speaker attributes} cover language, speaker
characteristics, emotion, synthetic-speech detection, and speaker or
overlap information. \emph{Sound-event and scene perception} includes
event recognition, temporal localization, acoustic-scene classification,
and nonverbal vocal events. \emph{Music analysis} covers instruments,
genre, pitch and tempo, mood, and musical structure. \emph{Question
answering and semantic analysis} includes responses to spoken
instructions, content questions, summarization, information extraction,
and reasoning. Finally, \emph{audio description} provides natural-language
descriptions of speech, music, and acoustic scenes. All tasks use a
text-response interface, with prompts specifying the requested
information and output format.

Table~\ref{tab:a2t_data_composition} summarizes the task composition of
the pre-training A2T collection. Transcription and Audio description supply most of the
linguistic supervision, while the other families extend coverage to
acoustic attributes, music, scene perception, and instruction following.
These proportions are measured by annotated task instances, separately
from the audio-hour mixtures used to schedule model training.

\begin{table}[tbp]
    \centering
    \small
    \setlength{\tabcolsep}{6pt}
    \begin{tabularx}{\columnwidth}{@{}Xr@{}}
        \toprule
        Task family & Share (\%) \\
        \midrule
        Transcription and lyrics & 31.20 \\
        Speech and speaker attributes & 3.96 \\
        Sound-event and scene perception & 3.02 \\
        Music analysis & 1.74 \\
        Question answering and semantic analysis & 1.91 \\
        Audio description & 58.17 \\
        \midrule
        Total & 100.00 \\
        \bottomrule
    \end{tabularx}
    \caption{Task-instance composition of the A2T pre-training collection.
    Each inventory label is assigned to one task family. Percentages
    are computed over annotated instances, rather than audio hours or
    stage-specific sampling weights.}
    \label{tab:a2t_data_composition}
\end{table}

\subsection{Audio Generation Data}
\label{sec:data_generation}

\begin{figure}[t]
    \centering
    \includegraphics[width=\linewidth]{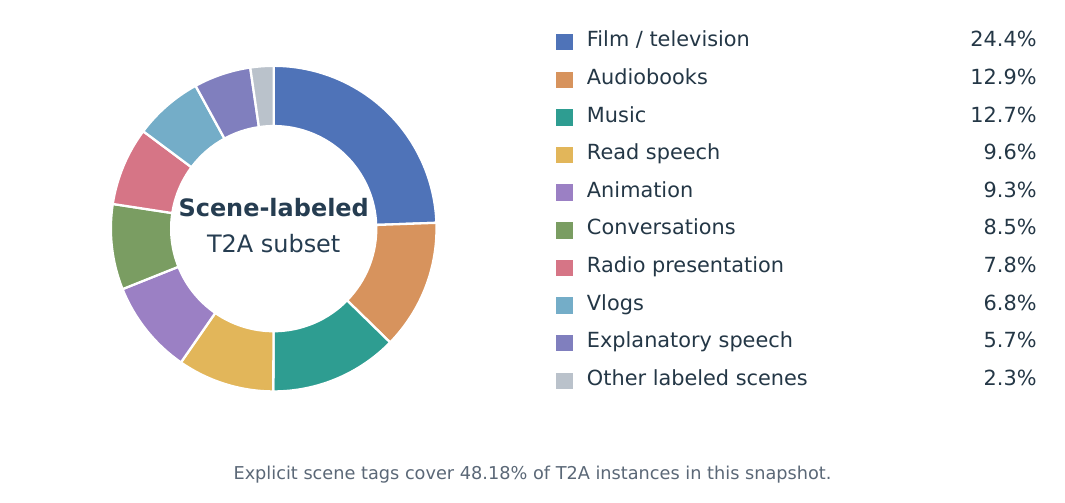}
    \caption{Scene composition of explicitly scene-labeled T2A instances
    in the analyzed data snapshot. This subset covers 48.18\% of T2A
    instances in that snapshot. Proportions are normalized within the
    labeled subset and computed by instance count. Other labeled scenes
    include children's narration, news, traditional storytelling, sound
    effects, audio drama, and comic dialogue. Recordings without explicit
    scene tags are excluded from this figure.}
    \label{fig:data_scenes}
\end{figure}

\paragraph{Acoustic domains and scenes.}
The text-to-audio (T2A) collection includes standalone speech, vocal and
instrumental music, sound effects, ambience, and mixed acoustic scenes.
Speech recordings span read speech, audiobooks, conversations, radio
presentation, news, explanatory speech, and vlogs. Film, television,
animation, and audio-video recordings provide additional scenes with
dialogue, background music, and environmental events. This diversity
exposes the model to both individual sound sources and their temporal
and acoustic relationships within a complete recording.
Figure~\ref{fig:data_scenes} summarizes the available scene annotations;
these contextual labels describe recording scenarios rather than a
partition into speech, music, and sound domains.

\paragraph{Multilingual and dialect coverage.}
The speech collection supports generation in over 400 languages and
26 Chinese dialects. English and Mandarin constitute the largest
language groups, complemented by Japanese, Spanish, Korean, Russian,
French, German, and a broad multilingual tail. Regional speech resources
include Cantonese, Sichuanese, and Wu varieties, extending coverage
beyond standard Mandarin. Language and dialect annotations combine
source metadata with automatic language identification; uncertain
automatic labels remain unspecified. Audio-language annotations are
maintained separately from the language used to write a caption.

\paragraph{Caption construction and quality selection.}
We use domain-specialized captioners for speech and music, together
with visually guided captioning for audio-video scenes. Speech
descriptions capture linguistic content, speaker characteristics, and
delivery, while music descriptions capture instrumentation, style,
rhythm, vocals, and structure. Scene descriptions express the audible
components and their relationships, including background sounds and
music. Visual context assists annotation during data preparation;
generation is conditioned on the resulting text. Timestamped and
speaker-aware descriptions are incorporated where available. We assess
recording quality with domain-specific criteria and filter malformed
annotations, including leaked annotation prompts. High-quality examples
are selected for the final fine-tuning collection described in
Section~\ref{sec:supervised_finetuning}.

\subsection{Reference-Conditioned Generation and Editing Data}
\label{sec:data_editing}

Audio-conditioned examples distinguish three roles: a \emph{source}
provides content to edit, a \emph{reference} specifies a requested
property or acoustic entity, and a \emph{target} is the desired output
used for supervision. Instructions are paired with the applicable source
and reference clips and the target waveform. This format accommodates
source-only editing, reference-conditioned creation, and edits guided
by additional references. Single- and multi-audio inputs can therefore
share the same construction framework. We organize the task inventory
into five families.

\paragraph{Signal-level and acoustic transformations.}
Parameterized signal processing constructs changes to spectrum,
bandwidth, loudness, dynamics, distortion, reverberation, and spatial
properties. Room-response convolution and binaural rendering extend
these transformations to acoustic environments and source positions.
Processing affects either the complete recording or a selected
component; component edits add the processing residual back to the
original mixture. Restoration examples pair a synthetically degraded
input with the saved recording before degradation, providing a known
reconstruction target.

\paragraph{Sound-scene entities and attributes.}
We use controlled mixing and selected separated tracks to construct
event, sound-effect, and ambience edits. Adding a known component
produces an insertion pair, while the corresponding mixture and saved
base recording provide removal supervision. Extraction targets retain
the selected component on its original timeline. Replacement pairs
share a base scene and insertion position while changing the selected
component. Gain, repetition, and matched material recordings support
intensity, density, and material changes. Reference-conditioned
insertion and replacement use separate exemplars of the requested sound
class rather than the exact component mixed into the target.

\paragraph{Music.}
Source separation provides vocal and instrumental components, with
energy-based screening to select usable stems. These components form
the basis for remixing and stem-level edits. Melody and lyric alignment
provide additional structure for instrument resynthesis, vocal
replacement, and lyric editing; reference clips can specify a desired
vocal identity. Detailed retained operations and their
construction settings are listed in the appendix.

\paragraph{Speech.}
Transcripts and speaker segments support speaker-selective and
content-level edits. Waveform operations create deletion, extraction,
insertion, and segment-replacement pairs; reversing selected deletion
pairs also yields insertion examples with real recordings as targets.
Speech synthesis and editing provide additional supervision for speaker
changes, content rewriting, paralinguistic changes, and multilingual
dubbing. Reference-conditioned variants use separate utterances to
identify a speaker or specify another requested attribute, with
source-overlap checks for retrieved references. For mixed recordings,
the background is retained or updated according to the requested edit
and its effect on the timeline.

\paragraph{Temporal and structural manipulation.}
This family covers duration, pauses, segment ordering, and larger
musical or conversational units. We construct paired examples for
dialogue-turn and sound-event reordering. Transcripts and speaker
segments identify two non-overlapping utterances whose waveform spans
are exchanged while retaining the intervening audio and total duration.
For sound events, we concatenate three to six excerpts from real
recordings into a source sequence and swap two excerpts to form the
target. Short fades are applied at splice boundaries. Source and target
timelines, transcripts, and event descriptions ground instructions that
identify the spans to exchange without additional reference audio.

\paragraph{Instructions and validation.}
Editing instructions and source/target descriptions are derived from
the recorded operation, selected component, and intended change.
Construction records retain relevant provenance, timing, mixing, and
transformation parameters. Task-specific checks assess transcript and
language consistency, speaker identity, reference overlap, and boundary
artifacts where applicable. These checks target the requested change
while limiting unintended changes to other content.

\providecommand{\trainingfill}[1]{\emph{[#1]}}

\section{Training Strategy}
\label{sec:training_strategy}

We train the unified Transfusion model through a three-stage curriculum:
pre-training (PT), continued pre-training (CPT), and supervised fine-tuning
(SFT). The curriculum first establishes text-controlled generation on
short recordings, then expands audio-conditioned task coverage and
training duration, and finally refines performance with high-quality
supervision. All stages use the unified text and audio objectives
described in Section~\ref{sec:transfusion}. We group training examples into
text-to-audio (T2A), audio-to-audio (A2A), and audio-to-text (A2T) tasks.
A2A includes reference-conditioned generation and instruction-guided
editing, while A2T provides audio understanding supervision.

\paragraph{Data accounting.}
Corpus sizes are computed from the training manifests, counting each
sample ID once per stage. Audio hours are measured using the target
waveform for T2A and A2A examples and the input waveform for A2T
examples. Task-mixture proportions specify the stage-specific
allocation of audio hours to T2A, A2A, and A2T. For multi-audio A2A
examples, only the target duration is counted. Samples reused across
stages are counted separately in each stage.

\subsection{Pre-training}
\label{sec:pretraining}

Pre-training is dominated by a T2A corpus comprising over 5 million
hours of audio. We supplement this corpus with A2A and A2T supervision,
each accounting for approximately 5\% of the training mixture by audio
hours. Training recordings are predominantly shorter than 30 seconds,
with 99.25\% of training audio hours in this duration
range; the remaining recordings span 30--260 seconds in the PT training manifest.
This stage focuses on broad acoustic generation and the alignment
between textual instructions and generated audio. The smaller A2A and
A2T components introduce audio conditioning and textual output from
the beginning of training, exposing the model to all three task
interfaces within a generation-focused curriculum.

\subsection{Continued Pre-training}
\label{sec:continued_pretraining}

After pre-training, we continue training the model with
over 0.5 million hours of audio, where this figure refers to
audio newly introduced during CPT relative to PT.
We increase the
proportions of A2A and A2T data to at least 20\% each, measured by audio
hours, and introduce longer recordings of up to 5 minutes. The hour-weighted sampling allocation across duration ranges is
80.2561\% (<30s), 1.7523\% (30-60s),
6.2032\% (60-120s), 5.7807\% (120-180s),
6.0073\% (180-300s), and 0.0004\% (>300s).
The increased
A2A supervision emphasizes the use of source and reference audio for
generation and editing, while the larger A2T component provides further
audio understanding supervision. Extending the training-duration range
targets long-range temporal coherence and the modeling of longer
acoustic scenes. This stage jointly develops reference-conditioned
editing, audio understanding, and long-form audio modeling.

\subsection{Supervised Fine-tuning}
\label{sec:supervised_finetuning}

After continued pre-training, we fine-tune the model on approximately
0.5 million hours of high-quality data selected across speech, music,
sound effects, and complex acoustic scenes. The curated corpus includes
T2A examples together with high-quality A2A and A2T supervision, covering
generation, reference-conditioned editing, and understanding. Data are
selected using held-out ID exclusion, caption and latent validation, and domain-specific quality filters, with acceptance rules specified by a two-second minimum duration, speaker similarity $\geq 0.8$ on designated reference lists, top ratings for both music quality and musicality, and source-specific speech criteria. The hour-weighted sampling allocation across duration ranges is
64.2251\% (<30s), 2.2320\% (30-60s),
12.0014\% (60-120s), 11.7774\% (120-180s),
9.7634\% (180--300s), and 0.0007\% (>300s).
SFT focuses
on perceptual quality, text--audio consistency, and instruction following
across the supported domains and task types.

\paragraph{Optimization and implementation.}
Table~\ref{tab:training_configuration} summarizes the stage-specific
training settings. Effective global batch sizes are measured in
packs per optimizer update, including gradient
accumulation. Optimizer hyperparameters are momentum 0.95 with Nesterov and five Newton--Schulz iterations for Muon, $\beta = (0.9, 0.95)$ and $\varepsilon = 10^{-6}$ for AdamW, and zero weight decay for both. Learning-rate schedules use linear warmup followed by cosine decay in PT (floor $10^{-5}$, reaching $10^{-4}$ at step 22,500), cosine decay to $10^{-5}$ followed by a plateau in CPT, and cosine decay to $10^{-5}$ in SFT; parameter-group learning-rate
multipliers are 1 for all groups.

The tokenizer encoder and reconstruction decoder are
frozen in all three stages. The text MoE backbone,
dense audio pathway, and audio input/output projections follow
the same policy throughout, with the text MoE frozen and the dense audio pathway and audio input/output projections trainable.
Flow timesteps are sampled uniformly from $(0,1)$ in PT and from
logit-normal distributions in CPT and SFT, with a timestep shift
parameter of 1 throughout. The language-modeling and flow
losses are normalized using separate batch means over supervised text tokens and valid target-audio latent elements, respectively, with flow-loss
weights given in Table~\ref{tab:training_configuration}. Training uses
BF16 forward computation with FP32 gradient reduction and
global L2 gradient clipping at 0.1.

\begin{table*}[t]
    \centering
    \small
    \setlength{\tabcolsep}{5pt}
    \begin{tabular}{p{0.23\textwidth}p{0.22\textwidth}p{0.22\textwidth}p{0.22\textwidth}}
        \hline
        Setting & PT & CPT & SFT \\
        \hline
        T2A / A2A / A2T (\%)
            & $\approx 90 / 5 / 5$
            & 60 / 20 / 20
            & 70 / 15 / 15 \\
        Optimizer
            & Muon + AdamW
            & Muon + AdamW
            & Muon + AdamW \\
        Peak learning rate
            & $2 \times 10^{-4}$
            & $1 \times 10^{-4}$
            & $5 \times 10^{-5}$ \\
        Learning-rate schedule
            & Linear warmup, then cosine decay
            & Cosine decay, then hold
            & Cosine decay \\
        Warmup updates
            & 200
            & 0
            & 0 \\
        Effective global batch
            & 512 packs
            & 512 packs
            & 512 packs \\
        Optimizer updates
            & 22,500
            & 31,000
            & 16,000 \\
        Flow-loss weight $\lambda_{\mathrm{flow}}$
            & 1.0
            & 1.0
            & 1.0 \\
        \hline
    \end{tabular}
    \caption{Training configuration for the three-stage curriculum.
    Task-mixture shares are measured by audio hours, and batch sizes
    use the unit specified in the text. The PT mixture is approximately
    90\% T2A, 5\% A2A, and 5\% A2T; CPT assigns at least 20\% each to
    A2A and A2T.}
    \label{tab:training_configuration}
\end{table*}

\section{Evaluation}
\label{sec:evaluation}

We evaluate SkyAudio-V1 on audio understanding, audio generation, and audio editing. We organize results by capability and acoustic domain. For each comparison, we specify the benchmark release, evaluated
subset, input conditions, and scoring implementation. A dash denotes an unavailable result, while
\evalNA{} denotes a metric that does not apply to the stated task.
Published reference scores retain their original evaluation settings.


\subsection{Audio Understanding}
\label{sec:eval_understanding}

We evaluate audio-to-text capabilities across four groups: general audio
understanding, speech recognition, music understanding, and
audio-conditioned interaction.
All tasks in this subsection use audio inputs and textual outputs.

\paragraph{Benchmarks and metrics.}
AIR-Bench Foundation~\cite{yang2024airbench} tests acoustic perception across speech, sound, and music on 25 source subsets in the test split. We use EvalScope's released Foundation adapter and scoring implementation and report sample-weighted accuracy over 24,672 evaluated items, with 11 overlong items skipped. MMSU~\cite{wang2025mmsu} probes fine-grained spoken-language perception and reasoning through 47 tasks. We use its released 5,000-item train split as the evaluation set, following the authors' official multiple-choice prompt format, answer extraction rules, and evaluation script. MMAU-Pro~\cite{kumar2025mmaupro} covers closed-set and open-ended perception, reasoning, and instruction following across speech, sound, music, and their combinations. We adopt its official comprehensive evaluator, which uses NV-Embed-v2 for closed-set answer matching, Qwen2.5-7B-Instruct for open-ended judging, and rule-based checks for audio instruction following, and report the overall weighted performance. These three benchmarks form the General Audio Understanding group.

Speech recognition uses the English (\texttt{en\_us}, 647 test utterances) and Mandarin (\texttt{cmn\_hans\_cn}, 945 test utterances) subsets of FLEURS~\cite{conneau2022fleurs}, together with the 87- and 90-item \texttt{test\_clean} and \texttt{test\_other} evaluation sets from \texttt{lmms-lab/Librispeech-concat}~\cite{panayotov2015librispeech}. For these datasets, we use EvalScope's released ASR adapters and text-normalization routines and report mean per-sample WER. KeSpeech~\cite{tang2021kespeech} uses its 19,719-item test set and the released UltraEval-Audio \texttt{kespeech-asr-zh} scorer. We report its character error rate (CER), which the scorer stores in a field named \texttt{wer(\%)}.

MuChoMusic~\cite{weck2024muchomusic} evaluates musical knowledge and reasoning on a 1,187-item test split. We follow the authors' official question-and-option format, answer extraction procedure, and accuracy scorer. MUSE~\cite{carone2025muse} evaluates music perception and auditory relational reasoning through instrument identification, melodic contour, oddball detection, rhythm matching, transposition, chord quality, key modulation, chord progression matching, syncopation, and meter identification. We adopt its official Qwen2.5-Omni runner protocol in \texttt{SYSINST} mode with seed 1, including its few-shot examples, task prompts, and answer parsers. The evaluation covers 20 items per task and uses accuracy over all 200 trials, with task-level accuracy also recorded. These benchmarks form the Music Understanding group.

URO-Bench~\cite{yan2025urobench} and VoiceBench~\cite{chen2024voicebench} evaluate responses to spoken instructions using their released task-specific evaluators. For URO-Bench, we apply the official aggregation code to the 33 scored subsets with textual responses, taking the arithmetic mean of their scores; subsets requiring audio generation or unsupported multi-turn inputs are excluded. For VoiceBench, we use the released subtask scorers and compute an unofficial macro-average over six equally weighted categories: MCQ, Reasoning, Instruction, Safety, OpenQA, and ReferenceQA. Subsets within a category are also weighted equally. Open-ended 1--5 scores are mapped to 0--100 by $(s-1)/4\times100$ before averaging; this overall score differs from the official leaderboard aggregate.

For URO-Bench and VoiceBench, we use Qwen3.6-27B as the judge in place of the GPT-4o-mini default in the released code, based on a calibration comparison showing close agreement with the official judge. Using the same judge model and settings for all evaluated models provides a consistent and fair basis for comparison. We retain the benchmarks' task-specific judging prompts and sample three judgments per response with temperature 0.5, top-$p$ 0.95, and a maximum of 1,024 generated tokens per judgment. The judge receives the instruction transcript and candidate response, together with reference answers when required by the task. URO-Bench averages the three judgments and applies its official task-specific score conversion, including multiplication by 20 for 1--5 ratings. VoiceBench averages open-ended ratings and uses majority voting over the three Yes/No judgments for reference-based QA. These judge settings are separate from the response-generation settings below.

\paragraph{Baselines and evaluation protocol.}
We compare SkyAudio-V1 with Qwen3-Omni-Instruct~\cite{xu2025qwen3omni}, Qwen3.8-Omni-Flash~\cite{qwen2026qwen38omni}, Gemini 3.5 Flash, and Gemini 3.8 Flash. For all evaluated models, we set the response-generation temperature to 0, the maximum generation length to 128k tokens (\texttt{max\_tokens=131072}), and disable thinking mode. We self-host Qwen3-Omni-Instruct and access Qwen3.8-Omni-Flash, Gemini 3.5 Flash, and Gemini 3.8 Flash through their providers' official APIs. Benchmark-specific input formats and scoring procedures are as described above.

\begin{table*}[t]
    \centering
    \caption{Audio understanding results under shared benchmark
    configurations. All inputs are audio and all outputs are text.
    Accuracy and recognition errors are reported as percentages;
    interaction scores retain their benchmark-specific aggregation.
    Higher is better for accuracy and interaction scores, while lower
    is better for recognition errors. FLEURS error definitions and
    interaction-score configurations are specified in
    Section~\ref{sec:eval_understanding}.}
    \label{tab:a2t_results}
    \small
    \setlength{\tabcolsep}{5pt}
    \renewcommand{\arraystretch}{1.12}
    \begin{tabular*}{\textwidth}{
        @{\extracolsep{\fill}}llrrrr>{\columncolor{evalblue}}r@{}
    }
        \toprule
        Benchmark & Metric
        & \evalhead{Qwen3-Omni}{Instruct}
        & \evalhead{Qwen3.8-Omni}{Flash}
        & \evalhead{Gemini 3.5}{Flash}
        & \evalhead{Gemini 3.8}{Flash}
        & \evalhead{\textbf{SkyAudio}}{\textbf{V1}} \\
        \midrule
        \evalgroup{7}{General Audio Understanding}
        AIR-Bench Foundation & Acc. (\%) $\uparrow$
            & \underline{70.52} & \textbf{76.34} & 68.15 & 56.58 & 69.45 \\
        MMSU & Acc. (\%) $\uparrow$
            & 71.82 & \underline{82.36} & 74.46 & \textbf{84.18} & 76.20 \\
        MMAU-Pro & Weighted perf. (\%) $\uparrow$
            & 59.16 & \underline{70.02} & 63.07 & 65.21 & \textbf{74.67} \\
        \evalgroup{7}{Speech Recognition}
        FLEURS-en & WER (\%) $\downarrow$
            & \textbf{3.15} & \underline{3.46} & 41.74 & 12.74 & 3.84 \\
        FLEURS-zh & WER (\%) $\downarrow$
            & \textbf{4.83} & \underline{5.71} & 8.23 & 11.15 & 5.72 \\
        LibriSpeech-clean & WER (\%) $\downarrow$
            & \underline{1.09} & \textbf{1.08} & 1.29 & 1.31 & 1.65 \\
        LibriSpeech-other & WER (\%) $\downarrow$
            & 2.31 & \underline{2.23} & \textbf{1.60} & 7.80 & 3.29 \\
        KeSpeech & CER (\%) $\downarrow$
            & \underline{12.05} & \textbf{4.71} & 70.93 & 71.86 & 13.78 \\
        \evalgroup{7}{Music Understanding}
        MuChoMusic & Acc. (\%) $\uparrow$
            & 77.17 & \textbf{82.56} & 64.79 & 78.1 & \underline{79.61} \\
        MUSE & Acc. (\%) $\uparrow$
            & 60.0 & \textbf{85.5} & 60.0 & 57.5 & \underline{66.5} \\
        \evalgroup{7}{Audio Interaction}
        URO-Bench & Final $\uparrow$
            & 88.44 & \underline{92.05} & 87.92 & \textbf{92.78} & 84.45 \\
        VoiceBench & Overall $\uparrow$
            & 83.52 & 86.96 & \underline{88.78} & \textbf{94.13} & 80.66 \\
        \bottomrule
    \end{tabular*}
\end{table*}

\paragraph{Results.}
Table~\ref{tab:a2t_results} shows that SkyAudio-V1 performs competitively across several audio understanding tasks, while its relative performance varies by benchmark. On AIR-Bench Foundation, it achieves 69.45\%, slightly below Qwen3-Omni-Instruct (70.52\%) but above Gemini 3.5 Flash (68.15\%) and Gemini 3.8 Flash (56.58\%). On MMSU, SkyAudio-V1 scores 76.20\%, surpassing Qwen3-Omni-Instruct and Gemini 3.5 Flash, although it trails Qwen3.8-Omni-Flash and Gemini 3.8 Flash. Its strongest result in this group is on MMAU-Pro, where it achieves 74.67\%, outperforming all four baselines.

On music understanding, SkyAudio-V1 reaches 79.61\% on MuChoMusic, higher than Qwen3-Omni-Instruct, Gemini 3.5 Flash, and Gemini 3.8 Flash, but below Qwen3.8-Omni-Flash. It also achieves 66.5\% on MUSE, outperforming Qwen3-Omni-Instruct and both Gemini models, while remaining below Qwen3.8-Omni-Flash's 85.5\%.

Speech recognition results are mixed. On FLEURS-en, SkyAudio-V1's WER of 3.84\% is higher than those of both Qwen models, but lower than those of Gemini 3.5 and 3.8 Flash. On FLEURS-zh, its 5.72\% WER is close to Qwen3.8-Omni-Flash's 5.71\% and lower than both Gemini models, though higher than Qwen3-Omni-Instruct's 4.83\%. On LibriSpeech-clean, SkyAudio-V1 trails all four baselines; on LibriSpeech-other, its WER of 3.29\% is lower than Gemini 3.8 Flash's 7.80\%, but higher than the other three models. Its KeSpeech CER of 13.78\% is also higher than those of both Qwen models, while remaining substantially lower than the Gemini results.

On the audio interaction benchmarks, SkyAudio-V1 scores 84.45 on URO-Bench and 80.66 on VoiceBench, below all four baselines on both tasks. Overall, these results show a clear strength on MMAU-Pro and competitive performance on selected general audio and music benchmarks, alongside room to improve speech recognition consistency and responses to spoken instructions.

\begingroup
\raggedbottom
\captionsetup[table]{justification=raggedright,singlelinecheck=false}
\subsection{Audio Generation}
\label{sec:eval_generation}

We evaluate generation from text across speech, music, environmental sounds, and mixtures of these sources. In voice cloning, the model synthesizes the target text in the voice of a speaker specified by a reference recording. In the tables, bold and underlined values denote the best and second-best distinct results among models evaluated under comparable conditions.

\subsubsection{Speech Synthesis}
We evaluate the speech synthesis capability of our model in four different aspects: text-only synthesis, voice clone, style instrution following, and long-form narration and dialogue.

\paragraph{Text-only synthesis.}
We evaluate SkyAudio-V1 following the OpenTTS leaderboard protocol~\cite{bezzam2026opentts}. Our main evaluation focus is on Seed-TTS split~\cite{anastassiou2024seedtts}.
For text-only synthesis, we first compare our model with several commercial APIs on Seed-TTS. we evaluate ElevenLabs v4 and its low-latency variant, v4 Turbo~\cite{eleven2026v4}; Cartesia Sonic 3.6~\cite{t2asonic36}; Speechify Simba 3.5~\cite{t2asimba35}; Qwen 3.0 Plus~\cite{t2aqwenaudio30} and Qwen 3.1 Plus~\cite{t2aqwenaudio31}; Gemini 3.8 Flash TTS~\cite{t2agemini38}; and Seed TTS 3.0. We also include Seed Audio 1.5~\cite{seed2026audio15}, a broader audio generation system that can produce speech together with music and sound effects. 
The model-specific prompt templates used for SkyAudio-V1 in these
OpenTTS evaluations are provided in
Appendix~\ref{app:opentts_prompts}. 

Following the leaderboard protocol, transcription error is measured using Qwen3-ASR-1.7B~\cite{shi2026qwen3asr} with a language hint. ASR output and target text are normalized by language, each utterance's edit count is capped at its reference length, and errors are pooled within each language before computing multilingual averages. Character units are used for Mandarin, Japanese, Korean, Thai, and Persian, while word units are used for the other scored languages. 

The OpenTTS Seed-TTS track reports English word error rate (WER) and Mandarin character error rate (CER), together with their arithmetic mean. This bilingual mean gives equal weight to the two unrounded error rates on the standard splits. The hard Mandarin split is scored separately. 

Evaluation results are shown in Table~\ref{tab:t2a-seed}. SkyAudio-V1 achieves a bilingual mean error of 0.560\%, below the best commercial result of 0.62\% from Seed Audio 1.5. It also improves on the best commercial score in each language, with an English WER of 0.66\% against 0.70\% for Cartesia Sonic 3.6 and a Mandarin CER of 0.46\% against 0.52\% for both Seed TTS 3.0 and Seed Audio 1.5. On the hard Mandarin split, SkyAudio-V1's CER rises to 7.90\%, compared with 3.48\% for ElevenLabs v4, the strongest commercial system on that split.

\begin{table}[!tbp]
\centering\small
\setlength{\tabcolsep}{4pt}
\caption{Text-only synthesis on OpenTTS Seed-TTS against commercial speech APIs.}
\label{tab:t2a-seed}
\begin{tabularx}{\linewidth}{@{}Lrrrr@{}}
\toprule
Model & \makecell[r]{EN\\WER (\%) \(\downarrow\)} & \makecell[r]{ZH\\CER (\%) \(\downarrow\)} & \makecell[r]{Avg.\\error (\%) \(\downarrow\)} & ZH-hard CER (\%) \(\downarrow\) \\
\midrule
ElevenLabs v4 Turbo & 0.75 & 0.62 & 0.68 & \underline{3.77} \\
ElevenLabs v4 & 0.77 & 0.62 & 0.70 & \textbf{3.48} \\
Cartesia Sonic 3.6 & \underline{0.70} & 0.71 & 0.70 & 5.86 \\
Qwen 3.1 Plus & 0.78 & 0.66 & 0.72 & 7.66 \\
Qwen 3.0 Plus & 0.85 & 0.67 & 0.76 & 8.65 \\
Speechify Simba 3.5 & 0.88 & 0.65 & 0.76 & 7.62 \\
Gemini 3.8 Flash TTS & 0.80 & 0.91 & 0.86 & 9.09 \\
Seed TTS 3.0 & 0.88 & \underline{0.52} & 0.70 & 7.96 \\
Seed Audio 1.5 & 0.73 & \underline{0.52} & \underline{0.62} & 7.49 \\
\midrule
\evaloursrow\evalours{} & \textbf{0.66} & \textbf{0.46} & \textbf{0.56} & 7.90 \\
\bottomrule
\end{tabularx}
\end{table}

We next compare SkyAudio-V1 with open-weight systems on the same Seed-TTS split. Baselines under comparison include OmniVoice~\cite{zhu2026omnivoice}, AuK and AuK-Flash~\cite{ma2026auk}, CosyVoice 3~\cite{du2025cosyvoice3}, Audio8-TTS~\cite{t2aar261014776}, Fish Audio S2-Pro~\cite{fish2026s2}, and the custom-voice and base variants of Qwen3-TTS~\cite{qwen2025qwen3}. Further comparisons include IndexTTS-2.5~\cite{t2aar260103888}, ZONOS3-Mini~\cite{t2aar261116525}, MOSS-TTS~\cite{t2aar260318090}, VoxCPM2~\cite{t2aar260606928}, VibeVoice~\cite{t2aar250819205}, and GibbsTTS~\cite{t2aar260509386}, as well as broader speech and audio models such as Qwen3-Omni~\cite{xu2025qwen3omni}, LFM3-Audio~\cite{t2aar261200514}, and SeamlessM4T v2~\cite{t2aar231205187}.

Evaluation results are presented in Table~\ref{tab:t2a-text-only}. Our model still has the lowest bilingual mean error at 0.56\%, followed by the second-best model --- Ming-3.0-TTS-0.5B at 0.64\%.
 
\begin{table}[!tbp]
\centering\small
\setlength{\tabcolsep}{4pt}
\caption{Text-only synthesis on OpenTTS Seed-TTS.}
\label{tab:t2a-text-only}
\begin{tabularx}{\linewidth}{@{}Lrrr@{}}
\toprule
Model & \makecell[r]{EN WER (\%) \(\downarrow\)} & \makecell[r]{ZH CER (\%) \(\downarrow\)} & \makecell[r]{Avg. error (\%) \(\downarrow\)} \\
\midrule
Ming-\allowbreak{}3.0-\allowbreak{}TTS-\allowbreak{}0.5B & \underline{0.72} & 0.56 & \underline{0.64} \\
OmniVoice & 0.75 & 0.57 & 0.66 \\
AuK & 0.88 & \underline{0.47} & 0.68 \\
AuK-\allowbreak{}Flash & 0.82 & 0.54 & 0.68 \\
Fun-\allowbreak{}CosyVoice3-\allowbreak{}0.5B (RL) & 0.88 & 0.50 & 0.69 \\
Kokoro-\allowbreak{}82M & 0.76 & 0.71 & 0.74 \\
Audio8-\allowbreak{}TTS-\allowbreak{}Realistic 0.6B & 0.81 & 0.68 & 0.75 \\
Fish Audio S2-\allowbreak{}Pro & 0.78 & 0.74 & 0.76 \\
Qwen3-\allowbreak{}TTS-\allowbreak{}12Hz-\allowbreak{}1.7B-\allowbreak{}CustomVoice & 0.94 & 0.85 & 0.90 \\
Higgs TTS 3 (4B) & 1.30 & 0.52 & 0.91 \\
Higgs TTS 2 (3B Base) & 1.07 & 0.79 & 0.93 \\
Magpie TTS Multilingual 357M & 0.79 & 1.15 & 0.97 \\
Breeze-\allowbreak{}TTS-\allowbreak{}2 & 1.09 & 0.87 & 0.98 \\
IndexTTS-\allowbreak{}2.5 & 1.16 & 0.91 & 1.04 \\
Fish Audio Drama 3 & 1.08 & 1.19 & 1.14 \\
ZONOS3-\allowbreak{}Mini & 1.16 & 1.14 & 1.15 \\
Qwen3-\allowbreak{}Omni-\allowbreak{}30B-\allowbreak{}A3B-\allowbreak{}Instruct & 1.80 & 0.79 & 1.30 \\
LFM3-\allowbreak{}Audio-\allowbreak{}2B & 0.77 & 1.94 & 1.36 \\
MOSS-\allowbreak{}TTS & 2.00 & 0.73 & 1.37 \\
VoxCPM2 & 2.95 & 0.72 & 1.84 \\
SeamlessM4T v2 Large & 1.26 & 5.65 & 3.46 \\
VibeVoice-\allowbreak{}1.5B & 5.28 & 2.53 & 3.91 \\
\midrule
\evaloursrow\evalours{} & \textbf{0.66} & \textbf{0.46} & \textbf{0.56} \\
\bottomrule
\end{tabularx}
\end{table}
 
\paragraph{Voice clone. }
Voice clone requires a speaker reference audio generating target audio. We perform the voice clone evaluation on both OpenTTS Seed-TTS and CV3-Eval~\cite{du2025cosyvoice3}. Metrics used are explained as follows. For Seed-TTS evaluation, in addition to WER and CER, speaker similarity is computed between reference and output embeddings using a WavLM-large~\cite{t2aar211013900} speaker verifier with an ECAPA-TDNN~\cite{t2aar200507143} head. We report SIM on the leaderboard's scale, which multiplies cosine similarity by 100. CV3-Eval track contains 500 items in each of nine languages and reports transcription error averaged across languages, together with mean speaker similarity for voice cloning.

Baselines and evaluation results are listed in Table~\ref{tab:t2a-cloning}. With a speaker reference, SkyAudio-V1 achieves the lowest mean transcription error and the highest mean speaker similarity on each track (Table~\ref{tab:t2a-cloning}). On Seed-TTS, its mean error is 0.57\% and its mean SIM is 79.75. VoxCPM2 scores higher on Mandarin SIM (82.67 versus 80.82), while SkyAudio-V1 leads on English SIM (78.67). On CV3-Eval, its mean transcription error is 2.199\% for text-only synthesis and 2.319\% for voice cloning, with a mean SIM of 80.623 for voice cloning.

\begin{table}[!tbp]
\centering\footnotesize
\setlength{\tabcolsep}{2.4pt}
\caption{Voice cloning on the OpenTTS Seed-TTS and CV3-Eval tracks.}
\label{tab:t2a-cloning}
\begin{tabularx}{\linewidth}{@{}Lrrrrrrrr@{}}
\toprule
 & \multicolumn{6}{c}{Seed-TTS} & \multicolumn{2}{c}{CV3-Eval} \\
\cmidrule(lr){2-7}\cmidrule(lr){8-9}
Model & \makecell[r]{EN WER\\(\%) \(\downarrow\)} & \makecell[r]{ZH CER\\(\%) \(\downarrow\)} & \makecell[r]{Avg. error\\(\%) \(\downarrow\)} & \makecell[r]{EN SIM\\\(\uparrow\)} & \makecell[r]{ZH SIM\\\(\uparrow\)} & \makecell[r]{Avg. SIM\\\(\uparrow\)} & \makecell[r]{Avg. error\\(\%) \(\downarrow\)} & \makecell[r]{Avg. SIM\\\(\uparrow\)} \\
\midrule
Ming-\allowbreak{}3.0-\allowbreak{}TTS-\allowbreak{}0.5B & 0.96 & 0.51 & 0.74 & 68.29 & 74.18 & 71.24 & \evalmissing{} & \evalmissing{} \\
OmniVoice & 0.98 & 0.53 & 0.76 & 73.92 & 77.68 & 75.80 & \underline{3.00} & 74.50 \\
AuK & 0.90 & \underline{0.46} & 0.68 & \underline{77.15} & 79.35 & \underline{78.25} & \evalmissing{} & \evalmissing{} \\
AuK-\allowbreak{}Flash & 0.80 & 0.51 & 0.66 & 75.71 & 79.36 & 77.54 & \evalmissing{} & \evalmissing{} \\
Fun-\allowbreak{}CosyVoice3-\allowbreak{}0.5B (RL) & 1.01 & 0.48 & 0.75 & 67.98 & 77.70 & 72.84 & 8.05 & 72.25 \\
Audio8-\allowbreak{}TTS-\allowbreak{}Realistic 0.6B & 0.90 & 0.65 & 0.78 & 66.41 & 73.06 & 69.74 & 3.67 & 68.16 \\
Fish Audio S2-\allowbreak{}Pro & 1.00 & 0.62 & 0.81 & 65.09 & 73.43 & 69.26 & 3.47 & 67.47 \\
Higgs TTS 3 (4B) & \underline{0.71} & \textbf{0.45} & \underline{0.58} & 67.41 & 73.41 & 70.41 & 3.25 & 68.67 \\
Higgs TTS 2 (3B Base) & 1.17 & 1.55 & 1.36 & 68.85 & 74.10 & 71.48 & \evalmissing{} & \evalmissing{} \\
Breeze-\allowbreak{}TTS-\allowbreak{}2 & 1.36 & 0.75 & 1.06 & 68.73 & 74.82 & 71.78 & \evalmissing{} & \evalmissing{} \\
IndexTTS-\allowbreak{}2.5 & 1.18 & 0.86 & 1.02 & 59.24 & 72.81 & 66.03 & \evalmissing{} & \evalmissing{} \\
Fish Audio Drama 3 & 1.73 & 0.62 & 1.18 & 64.21 & 71.10 & 67.66 & 5.42 & 66.86 \\
ZONOS3-\allowbreak{}Mini & 0.94 & 0.82 & 0.88 & 66.12 & 70.22 & 68.17 & 3.83 & 70.34 \\
MOSS-\allowbreak{}TTS & 1.32 & 0.79 & 1.06 & 68.21 & 74.33 & 71.27 & 4.54 & 70.16 \\
VoxCPM2 & 0.97 & 1.35 & 1.16 & 72.72 & \textbf{82.67} & 77.70 & 4.22 & \underline{74.69} \\
VibeVoice-\allowbreak{}1.5B & 3.89 & 1.88 & 2.89 & 57.95 & 67.69 & 62.82 & \evalmissing{} & \evalmissing{} \\
GibbsTTS & 0.92 & 0.76 & 0.84 & 72.86 & 77.25 & 75.06 & \evalmissing{} & \evalmissing{} \\
Qwen3-\allowbreak{}TTS-\allowbreak{}12Hz-\allowbreak{}1.7B-\allowbreak{}Base & 0.77 & 0.66 & 0.72 & 71.70 & 76.86 & 74.28 & 3.42 & 72.60 \\
Chatterbox Multilingual & \evalmissing{} & \evalmissing{} & \evalmissing{} & \evalmissing{} & \evalmissing{} & \evalmissing{} & 5.87 & 66.40 \\
\midrule
\evaloursrow\evalours{} & \textbf{0.68} & \underline{0.46} & \textbf{0.57} & \textbf{78.67} & \underline{80.82} & \textbf{79.75} & \textbf{2.32} & \textbf{80.62} \\
\bottomrule
\end{tabularx}
\end{table}

The appendix reports additional OpenTTS text-only synthesis and voice-cloning results on MiniMax~\cite{t2aar250507916} (Table~\ref{tab:t2a-minimax}) and Neyshekar~\cite{t2aneyshekar} (Table~\ref{tab:t2a-neyshekar}). We also evaluate Cantonese voice cloning on WSYue-TTS-eval~\cite{li2025wenetspeechyue} (Table~\ref{tab:t2a-yue}) and Sichuanese voice cloning on WSC-Eval-TTS~\cite{dai2025wenetspeechchuan} (Table~\ref{tab:t2a-chuan}).

\paragraph{Style instruction following.}
InstructTTSEval~\cite{huang2025instructttseval} contains 1,000 English and 1,000 Mandarin base examples. Each has target text and three alternative ways to request a speaking style, yielding 6,000 generation tasks. Acoustic-Parameter Specification (APS) names vocal attributes explicitly, Descriptive-Style Directive (DSD) describes the intended delivery in natural language, and Role-Play (RP) gives the speaker a role to enact.

For each output, we average the audio channels, resample to 16 kHz and give Qwen3-Omni~\cite{xu2025qwen3omni} the full recording and the original instruction. The judge returns one pass or fail decision based on the requested attributes, which can include pitch, rate, accent, emotion or intonation. Within each language and instruction type, the pass rate is the percentage of valid decisions that pass. Coverage is the fraction of trials with valid decisions. Strict success counts failures as unsuccessful trials. The average excluding RP uses the APS and DSD groups. Each instruction-type column weights the two languages equally, and the overall average weights all six language-by-instruction groups equally. We compare instruction following with FireRedTTS3-Instruct~\cite{shen2026fireredtts3}, the voice-design variant of Qwen3-TTS, and AuK. Comparison results are shown in Table~\ref{tab:t2a-style}.

SkyAudio-V1 achieves the highest pass rate for explicit acoustic instructions (98.97\%) and ties AuK on descriptive style instructions (98.72\%). Its role-play pass rate is 84.79\%, compared with 88.38\% for AuK. This gap accounts for most of the difference in their overall averages (94.16\% and 95.03\%).

\begin{table}[!tbp]
\centering\footnotesize
\setlength{\tabcolsep}{2.4pt}
\caption{Style instruction following on InstructTTS-eval.}
\label{tab:t2a-style}
\begin{tabularx}{\linewidth}{@{}Lrrrrrrr@{}}
\toprule
Model & \makecell[r]{APS\\(\%) \(\uparrow\)} & \makecell[r]{DSD\\(\%) \(\uparrow\)} & \makecell[r]{RP\\(\%) \(\uparrow\)} & \makecell[r]{Avg\\(\%) \(\uparrow\)} & \makecell[r]{Avg. excl. RP\\(\%) \(\uparrow\)} & \makecell[r]{Coverage\\(\%) \(\uparrow\)} & \makecell[r]{Strict success\\(\%) \(\uparrow\)} \\
\midrule
FireRedTTS3-\allowbreak{}Instruct & \underline{98.19} & 98.32 & \underline{85.07} & 93.86 & 98.26 & 95.52 & 89.78 \\
Qwen3-\allowbreak{}TTS-\allowbreak{}12Hz-\allowbreak{}1.7B-\allowbreak{}VD & 98.00 & \underline{98.34} & 82.62 & 92.99 & 98.17 & 95.55 & 88.97 \\
AuK & 98.01 & \textbf{98.72} & \textbf{88.38} & \textbf{95.03} & \underline{98.36} & \underline{96.07} & \textbf{91.33} \\
\midrule
\evaloursrow\evalours{} & \textbf{98.97} & \textbf{98.72} & 84.79 & \underline{94.16} & \textbf{98.85} & \textbf{96.37} & \underline{90.85} \\
\bottomrule
\end{tabularx}
\end{table}

\paragraph{Long-form narration and dialogue.}
SwanBench-Speech~\cite{pan2026swanbench} covers narration and dialogue across 17 scenarios. The public text release contains 1,059 scripts, comprising 431 single-speaker passages, 527 two-speaker dialogues and 101 dialogues for three or four speakers. We evaluate our model and other baselines in tasks of single-speaker narration and two-speaker dialogue.

In the single-speaker task, the generator receives sentence-level timing cues. The single-speaker comparison includes IndexTTS2~\cite{t2aar250621619} and FishSpeech-1.5~\cite{t2aar241101156} alongside CosyVoice 3, VibeVoice, and commercial speech services. Timbre is mean pairwise cosine similarity between WavLM speaker embeddings from 3 s windows. Reverb measures how much the speech-to-reverberation modulation energy ratio (SRMR)~\cite{t2asrmr} changes across windows. Fidelity is the PESQ~\cite{t2apesq} estimate from SQUIM~\cite{t2asquim}. SpeechJudge-GRM~\cite{t2aar251107931} scores prosody. For content accuracy, voice activity detection and FunASR-Nano~\cite{t2aar250912508} supply the transcript. We divide total edits by total reference length, using characters for Mandarin and words for English. SwanBench reports both as fractions, so a value of 0.05 means five edits per hundred reference units. SwanTale~\cite{t2aar260802023} reports a pooled language result under a separate protocol and is included for context.

The two-speaker SwanBench task uses 527 public scripts, with 253 in Mandarin and 274 in English. For Mandarin dialogue, we retain each speaker's lines and the order of turns in the prompt. When computing timbre consistency, we first match windows by speaker so that an intentional change of voice at a turn boundary does not count as drift. Table~\ref{tab:t2a-swan} reports the same acoustic and content metrics for SwanBench-Speech narration and two-speaker dialogue, with systems ranked within each task. Table~\ref{tab:t2a-longtts} reports English and Mandarin long-text reading accuracy on Long-TTS-Eval~\cite{wang2025mgmomni}. The dialogue baselines include SoulX-Podcast~\cite{t2aar251023541}, FireRedTTS-2~\cite{t2aar250902020}, MOSS-TTSD~\cite{t2aar260319739}, ZipVoice-Dialog~\cite{t2aar250709318}, and MoonCast~\cite{t2aar250314345}.

SkyAudio-V1 has the lowest reported English WER on both narration (0.0430) and two-speaker dialogue (0.0472). Mandarin CER is 0.0454 on narration and 0.0623 on dialogue, while timbre consistency is similar (0.922 and 0.920). SkyAudio-V1 scores 2.423 on Reverb for single-speaker narration and 2.676 for two-speaker dialogue, indicating greater variation in SRMR across voiced windows within the dialogue recordings. The two tasks use different scripts, so the observed differences in Reverb and CER cannot be attributed solely to speaker changes.

\begin{table}[!tbp]
\centering\footnotesize
\setlength{\tabcolsep}{2.4pt}
\caption{Single-speaker narration and two-speaker dialogue on SwanBench-Speech.}
\label{tab:t2a-swan}
\begin{tabularx}{\linewidth}{@{}Lrrrrrrrrrrrr@{}}
\toprule
 & \multicolumn{6}{c}{Single-speaker narration} & \multicolumn{6}{c}{Two-speaker dialogue} \\
\cmidrule(lr){2-7}\cmidrule(lr){8-13}
Model & \makecell[r]{Timbre\\\(\uparrow\)} & \makecell[r]{Reverb\\\(\downarrow\)} & \makecell[r]{Fidelity\\\(\uparrow\)} & \makecell[r]{CER\\\(\downarrow\)} & \makecell[r]{WER\\\(\downarrow\)} & \makecell[r]{Prosody\\\(\uparrow\)} & \makecell[r]{Timbre\\\(\uparrow\)} & \makecell[r]{Reverb\\\(\downarrow\)} & \makecell[r]{Fidelity\\\(\uparrow\)} & \makecell[r]{CER\\\(\downarrow\)} & \makecell[r]{WER\\\(\downarrow\)} & \makecell[r]{Prosody\\\(\uparrow\)} \\
\midrule
Human recording & 0.96 & 1.91 & 3.62 & 0.07 & 0.07 & 4.04 & 0.95 & 2.73 & 2.94 & 0.05 & 0.14 & 3.95 \\
ElevenLabs Multilingual v2 & \textbf{0.96} & 3.05 & \underline{4.02} & 0.10 & 0.12 & 3.50 & \underline{0.93} & 4.43 & 3.48 & 0.13 & 0.11 & 3.67 \\
Gemini-\allowbreak{}2.5-\allowbreak{}Pro-\allowbreak{}Preview-\allowbreak{}TTS & 0.91 & \underline{1.44} & 3.16 & 0.06 & 0.17 & \underline{3.91} & 0.92 & 3.17 & 3.01 & 0.09 & \underline{0.09} & \textbf{4.06} \\
MiniMax speech-\allowbreak{}02-\allowbreak{}hd & 0.93 & \textbf{1.38} & 3.82 & \textbf{0.03} & 0.12 & \textbf{3.95} & \evalmissing{} & \evalmissing{} & \evalmissing{} & \evalmissing{} & \evalmissing{} & \evalmissing{} \\
SeedTTS-\allowbreak{}2 & 0.94 & 1.95 & 3.88 & 0.11 & 0.19 & 3.74 & \evalmissing{} & \evalmissing{} & \evalmissing{} & \evalmissing{} & \evalmissing{} & \evalmissing{} \\
OpenAI tts-\allowbreak{}1-\allowbreak{}hd & 0.92 & 1.74 & 2.68 & \underline{0.04} & 0.12 & \underline{3.91} & \evalmissing{} & \evalmissing{} & \evalmissing{} & \evalmissing{} & \evalmissing{} & \evalmissing{} \\
CosyVoice3 & 0.94 & 2.26 & 3.83 & \textbf{0.03} & 0.14 & 3.31 & \evalmissing{} & \evalmissing{} & \evalmissing{} & \evalmissing{} & \evalmissing{} & \evalmissing{} \\
IndexTTS2 & 0.94 & 1.72 & 2.77 & \textbf{0.03} & 0.14 & 3.64 & \evalmissing{} & \evalmissing{} & \evalmissing{} & \evalmissing{} & \evalmissing{} & \evalmissing{} \\
FishSpeech-\allowbreak{}1.5 & 0.93 & 1.79 & \textbf{4.10} & \underline{0.04} & \underline{0.11} & 3.80 & \evalmissing{} & \evalmissing{} & \evalmissing{} & \evalmissing{} & \evalmissing{} & \evalmissing{} \\
VibeVoice & 0.93 & 2.15 & 3.82 & 0.05 & \underline{0.11} & 3.90 & 0.91 & 3.59 & 3.35 & 0.11 & 0.13 & 3.57 \\
SwanTale & \underline{0.95} & 1.83 & 3.95 & 0.09 & \evalmissing{} & 3.75 & \textbf{0.94} & 3.21 & 3.73 & 0.12 & \evalmissing{} & 3.92 \\
SeedTTS-\allowbreak{}Podcast & \evalmissing{} & \evalmissing{} & \evalmissing{} & \evalmissing{} & \evalmissing{} & \evalmissing{} & 0.91 & \underline{2.85} & \underline{3.89} & \textbf{0.06} & 0.11 & 3.93 \\
SoulX-\allowbreak{}Podcast & \evalmissing{} & \evalmissing{} & \evalmissing{} & \evalmissing{} & \evalmissing{} & \evalmissing{} & \underline{0.93} & 3.51 & \textbf{3.96} & \textbf{0.06} & \underline{0.09} & \underline{4.01} \\
FireRedTTS-\allowbreak{}2 & \evalmissing{} & \evalmissing{} & \evalmissing{} & \evalmissing{} & \evalmissing{} & \evalmissing{} & \underline{0.93} & 3.48 & 2.62 & 0.08 & 0.13 & 3.24 \\
MOSS-\allowbreak{}TTSD & \evalmissing{} & \evalmissing{} & \evalmissing{} & \evalmissing{} & \evalmissing{} & \evalmissing{} & 0.91 & 3.55 & 2.89 & 0.15 & 0.24 & 2.79 \\
ZipVoice-\allowbreak{}Dialog & \evalmissing{} & \evalmissing{} & \evalmissing{} & \evalmissing{} & \evalmissing{} & \evalmissing{} & 0.91 & 3.53 & 2.66 & \underline{0.07} & 0.11 & 3.67 \\
MoonCast & \evalmissing{} & \evalmissing{} & \evalmissing{} & \evalmissing{} & \evalmissing{} & \evalmissing{} & 0.90 & 3.06 & 2.62 & 0.31 & 0.13 & 3.16 \\
\midrule
\evaloursrow\evalours{} & 0.92 & 2.42 & 3.31 & 0.05 & \textbf{0.04} & 3.50 & 0.92 & \textbf{2.68} & 3.27 & \textbf{0.06} & \textbf{0.05} & 3.45 \\
\bottomrule
\end{tabularx}
\end{table}

\FloatBarrier
\subsubsection{Music Generation}
WildSongBench~\cite{t2aar260933757} provides full lyrics and a style description for each of 192 songs. For SkyAudio-V1, we enable the prompt enhancer and generate one candidate per prompt with a song-specific target duration of 78--300 s. The published comparison uses the September 12, 2026 release. YuE2 selects between two candidates by phoneme error rate. The published candidate-level phoneme error uses the lowest of four ASR runs. The candidate budgets therefore matter when interpreting the differences between systems. Alongside the commercial song generators, we compare HeartMuLa~\cite{heartmula2026heartmula}, Muse~\cite{t2amuse}, ACE-Step 1.5~\cite{gong2026acestep15}, DiffRhythm 2~\cite{t2aar251022950}, the original YuE~\cite{t2aar250308638}, and SongBloom~\cite{t2aar250607634} on the same benchmark.

SongBench Avg~\cite{wu2026songbench} averages seven dimensions, and SongEval Avg~\cite{yao2025songeval} averages five. SB Musicality and SE Musicality give the musicality dimension from each evaluator. AudioBox PQ~\cite{tjandra2025audioboxaesthetics} measures production quality. MuLan~\cite{t2aar220812415} and AllMusicCaps~\cite{t2aar260825244} assess how well the audio matches the text, and the Qwen3-Omni judge (Q3O) evaluates control by the prompt. Phoneme error rate (PER) measures errors in the sung words against the reference phoneme sequence. It is reported as a percentage and is the only column in which a lower score is preferred. Table~\ref{tab:t2a-heartbeats} reports song aesthetics on HeartBeats~\cite{heartmula2026heartmula}.

SkyAudio-V1 ranks second on AudioBox production quality (8.3605), behind LeVo 2~\cite{t2aar260630642} (8.3966). Mureka 9 leads on SongBench average (6.9377 versus 6.2416 for SkyAudio-V1), and YuE2 leads on Q3O prompt control (4.6819 versus 4.5830). SkyAudio-V1 has a phoneme error rate of 13.7024\%, compared with 5.80\% for Suno v4.5.

\begin{table}[!tbp]
\centering\footnotesize
\setlength{\tabcolsep}{2.4pt}
\caption{Full-song generation on WildSongBench.}
\label{tab:t2a-wildsong}
\begin{tabularx}{\linewidth}{@{}Lrrrrrrrrr@{}}
\toprule
Model & \makecell[r]{SB\\Avg. \(\uparrow\)} & \makecell[r]{SB\\Mus. \(\uparrow\)} & \makecell[r]{SE\\Avg. \(\uparrow\)} & \makecell[r]{SE\\Mus. \(\uparrow\)} & \makecell[r]{AudioBox\\PQ \(\uparrow\)} & \makecell[r]{MuLan\\\(\uparrow\)} & \makecell[r]{AllMusic\\Caps \(\uparrow\)} & \makecell[r]{Q3O\\\(\uparrow\)} & \makecell[r]{PER (\%)\\\(\downarrow\)} \\
\midrule
Mureka 9 & \textbf{6.94} & \textbf{6.05} & \underline{4.41} & \underline{4.36} & 8.02 & 0.44 & 0.41 & \underline{4.64} & 11.69 \\
Suno v5 & \underline{6.87} & \underline{5.99} & 4.36 & 4.31 & 8.17 & \textbf{0.54} & \textbf{0.44} & 4.59 & 8.10 \\
YuE2 & 6.73 & 5.91 & 4.26 & 4.22 & 8.26 & \underline{0.51} & 0.41 & \textbf{4.68} & 8.44 \\
Suno v5.5 & 6.72 & 5.81 & 4.22 & 4.15 & 8.20 & \underline{0.51} & 0.39 & 4.59 & \underline{5.96} \\
Suno v4.5 & 6.70 & 5.83 & 4.37 & 4.32 & 8.25 & 0.50 & 0.39 & 4.41 & \textbf{5.80} \\
Suno v6 & 6.56 & 5.66 & 4.31 & 4.26 & 8.13 & 0.49 & \underline{0.43} & 4.63 & 7.58 \\
Suno v6 Wild & 6.42 & 5.56 & 4.22 & 4.17 & 8.18 & 0.50 & \underline{0.43} & 4.59 & 7.45 \\
LeVo 2 & 6.32 & 5.46 & 4.02 & 3.98 & \textbf{8.40} & 0.35 & 0.27 & 3.95 & 26.12 \\
MiniMax Music 2.6 & 6.32 & 5.44 & 4.10 & 4.06 & 8.17 & 0.43 & 0.37 & 4.57 & 24.55 \\
MiniMax Music 3 & 6.28 & 5.35 & 4.10 & 4.04 & 8.28 & 0.39 & 0.36 & 4.44 & 6.27 \\
HeartMuLa & 6.25 & 5.50 & \textbf{4.55} & \textbf{4.53} & 8.29 & 0.38 & 0.28 & 3.49 & 10.71 \\
Muse & 6.03 & 5.17 & 3.79 & 3.74 & 8.05 & 0.39 & 0.35 & 4.40 & 33.42 \\
ACE-\allowbreak{}Step 1.5 & 6.01 & 5.16 & 3.85 & 3.81 & 8.05 & 0.44 & 0.39 & 4.58 & 7.46 \\
DiffRhythm 2 & 5.24 & 4.48 & 3.52 & 3.47 & 7.98 & 0.38 & 0.33 & 4.09 & 18.41 \\
YuE 1 & 4.92 & 4.08 & 3.22 & 3.15 & 7.87 & 0.26 & 0.29 & 3.73 & 36.38 \\
SongBloom & 4.24 & 3.45 & 3.21 & 3.20 & 8.15 & 0.27 & 0.19 & 3.03 & 19.19 \\
\midrule
\evaloursrow\evalours{} & 6.24 & 5.30 & 4.06 & 4.02 & \underline{8.36} & 0.46 & 0.36 & 4.58 & 13.70 \\
\bottomrule
\end{tabularx}
\end{table}

MusicCaps~\cite{agostinelli2023musiclm} describes instrumentation, genre, rhythm, vocals and mood in English. We use the caption field for the 2,858 AudioSet~\cite{t2aaudioset} evaluation entries among 5,521 public metadata records. Reference audio is available for 2,797 entries. CLAP~\cite{t2aar221106687}, Inception Score (IS)~\cite{t2aar160603498} and AudioBox use scorable generated clips. The two distribution distances and both KL scores use the same item IDs with available references. The comparison covers MusicGen Medium~\cite{t2aar230605284}, Stable Audio 3 Small Music~\cite{evans2026stableaudio3}, and Audio-Omni~\cite{tian2026audioomni}.

We mix channels to mono and measure caption alignment with the music-specific encoder laion/larger\_clap\_music. CLAP is the mean cosine between normalized caption and audio embeddings. Audio is resampled to 48 kHz, center-cropped to 10 s or repeat-padded if shorter. Text is limited to 77 tokens. For distribution scoring, Fréchet Audio Distance (FAD)~\cite{kilgour2018fad} compares means and covariances of 128-dimensional VGGish~\cite{t2aar160909430} window features from generated and real clips. FD applies the same calculation to 2,048-dimensional PANNs CNN14~\cite{t2aar191210211} features. Both use 16 kHz waveforms with the DC offset removed and zero-padding for clips shorter than 2 s. Lower distances indicate more similar feature distributions.

For each matched caption, KL compares the reference and generated CNN14 class predictions, in that order, then averages across pairs. Table~\ref{tab:t2a-musiccaps} reports both softmax and sigmoid KL divergence on MusicCaps. IS rewards confident predictions for individual generations and diverse predictions across the set. We shuffle with seed 2020 and report the mean and standard deviation across ten groups. AudioBox evaluates 10 s windows at 16 kHz. We weight windows by duration within each clip, then average across clips for enjoyment (CE), usefulness (CU), complexity (PC) and production quality (PQ).

SkyAudio-V1 gives the closest match to the reference distribution in both feature spaces (FAD 1.8911 and FD 14.1435). Its CLAP score is 0.0009, the lowest of the four systems, whose scores range only up to 0.0047. Distributional similarity therefore provides stronger evidence here than caption alignment.

\begin{table}[!tbp]
\centering\footnotesize
\setlength{\tabcolsep}{2.4pt}
\caption{Music generation on MusicCaps.}
\label{tab:t2a-musiccaps}
\begin{tabularx}{\linewidth}{@{}Lrrrrrrrrrr@{}}
\toprule
 & \multicolumn{1}{c}{Align.} & \multicolumn{5}{c}{Distribution} & \multicolumn{4}{c}{AudioBox aesthetics} \\
\cmidrule(lr){2-2}\cmidrule(lr){3-7}\cmidrule(lr){8-11}
Model & \makecell[r]{CLAP ($10^{-3}$)\\\(\uparrow\)} & \makecell[r]{FAD\\\(\downarrow\)} & \makecell[r]{FD\\\(\downarrow\)} & \makecell[r]{KL\\softmax \(\downarrow\)} & \makecell[r]{KL\\sigmoid \(\downarrow\)} & \makecell[r]{IS\\\(\uparrow\)} & \makecell[r]{CE\\\(\uparrow\)} & \makecell[r]{CU\\\(\uparrow\)} & PC & \makecell[r]{PQ\\\(\uparrow\)} \\
\midrule
MusicGen Medium & \underline{4.20} & 5.47 & 24.61 & 1.36 & 4.67 & 1.97 \(\pm\) 0.06 & \textbf{6.79} & \underline{7.39} & 5.35 & \underline{7.33} \\
Stable Audio 3 Small Music & \textbf{4.70} & 3.29 & 21.13 & 1.22 & 4.38 & 2.28 \(\pm\) 0.12 & \underline{6.73} & \textbf{7.63} & 4.97 & \textbf{7.68} \\
Audio-\allowbreak{}Omni & 3.70 & \underline{2.33} & \underline{15.84} & \underline{1.21} & \underline{4.06} & \textbf{2.87 \(\pm\) 0.13} & 6.05 & 6.68 & 4.73 & 6.75 \\
\midrule
\evaloursrow\evalours{} & 0.90 & \textbf{1.89} & \textbf{14.14} & \textbf{1.17} & \textbf{4.00} & \underline{2.57 \(\pm\) 0.10} & 6.47 & 6.95 & 5.38 & 7.10 \\
\bottomrule
\end{tabularx}
\end{table}

\FloatBarrier
\subsubsection{Environmental Sound Generation}
AudioCaps v1~\cite{kim2019audiocaps} tests open-domain sound generation on environmental sounds, actions and equipment. Its 4,875 English captions describe 975 distinct test clips. We group captions by YouTube ID and start time, then choose the caption with the smallest AudioCaps ID as both the generation prompt and the alignment target. This gives each clip one prompt. Reference audio is available for 964 clips.

We score caption alignment with LAION's unfused HTSAT CLAP encoder, averaging the cosine similarity between each generated clip and its selected caption. As in MusicCaps, FAD and FD compare generated and real feature distributions, using VGGish and CNN14 respectively. The two KL columns compare CNN14 class predictions within matched pairs. Only the 964 reference-available IDs are eligible for these four measures. IS summarizes confidence and diversity across scorable generations, and AudioBox measures their enjoyment, usefulness, complexity and production quality with the same window and clip averaging as on MusicCaps (Table~\ref{tab:t2a-musiccaps}). For caption alignment, AudioCaps (Table~\ref{tab:t2a-audiocaps}) uses a different CLAP encoder. Table~\ref{tab:t2a-tta} reports TTA-Bench~\cite{wang2025ttabench} results for prompt accuracy, generalization to rare events, and robustness to changes in wording.

SkyAudio-V1 leads the production-quality scores at 6.4361, followed by Stable Audio 3 Small SFX at 6.2180. TangoFlux~\cite{t2aar241221037} scores higher on caption alignment (0.7001 versus 0.5162), and Make-An-Audio-2~\cite{t2aar230518474} has lower FAD (1.1443 versus 4.1732). Table~\ref{tab:t2a-clotho} reports environmental sound generation on Clotho v2.1~\cite{drossos2020clotho}.

\begin{table}[!tbp]
\centering\footnotesize
\setlength{\tabcolsep}{2.4pt}
\caption{Environmental sound generation on AudioCaps.}
\label{tab:t2a-audiocaps}
\begin{tabularx}{\linewidth}{@{}Lrrrrrrrrrr@{}}
\toprule
 & \multicolumn{1}{c}{Align.} & \multicolumn{5}{c}{Distribution} & \multicolumn{4}{c}{AudioBox aesthetics} \\
\cmidrule(lr){2-2}\cmidrule(lr){3-7}\cmidrule(lr){8-11}
Model & \makecell[r]{CLAP\\\(\uparrow\)} & \makecell[r]{FAD\\\(\downarrow\)} & \makecell[r]{FD\\\(\downarrow\)} & \makecell[r]{KL\\softmax \(\downarrow\)} & \makecell[r]{KL\\sigmoid \(\downarrow\)} & \makecell[r]{IS\\\(\uparrow\)} & \makecell[r]{CE\\\(\uparrow\)} & \makecell[r]{CU\\\(\uparrow\)} & PC & \makecell[r]{PQ\\\(\uparrow\)} \\
\midrule
Stable Audio 3 Small SFX & 0.36 & 8.44 & 33.20 & 2.32 & 6.38 & 9.83 \(\pm\) 1.01 & 3.31 & \underline{5.52} & 2.58 & \underline{6.22} \\
TangoFlux & \textbf{0.70} & \underline{2.30} & \underline{19.15} & \textbf{1.19} & \textbf{2.93} & \textbf{13.18 \(\pm\) 0.95} & \underline{3.70} & 5.10 & 3.30 & 5.88 \\
Make-\allowbreak{}An-\allowbreak{}Audio-\allowbreak{}2 & \underline{0.64} & \textbf{1.14} & \textbf{14.55} & \underline{1.29} & \underline{3.32} & \underline{10.33 \(\pm\) 0.78} & 3.49 & 4.96 & 3.08 & 5.63 \\
\midrule
\evaloursrow\evalours{} & 0.52 & 4.17 & 28.03 & 1.86 & 4.96 & 7.31 \(\pm\) 0.68 & \textbf{3.89} & \textbf{5.60} & 3.11 & \textbf{6.44} \\
\bottomrule
\end{tabularx}
\end{table}

\FloatBarrier
\subsubsection{Mixed-Scene Generation}
MECAT~\cite{niu2025mecat} was introduced as an audio-understanding benchmark with 19,873 ten-second recordings. The Dasheng AudioGen generation protocol~\cite{mei2026dashengaudiogen} selects 11,722 items, restricting spoken material to English. The three-position labels identify speech (S), music (M) and sound effects (A), with zero marking an absent component. The split contains 3,838 speech-only, 2,593 music-only and 848 effects-only items. The mixtures comprise 2,620 speech--music, 1,341 speech--effects, 199 music--effects and 283 three-component scenes. We compare Dasheng AudioGen and MiDashengLM-Gen~\cite{sun2026midashenglmgen} with specialist generators evaluated on the individual components.

For the FAD evaluation, each original structured caption conditions a 10 s generation. The Expert-Pipeline baseline synthesizes components separately with Qwen3-TTS, MusicGen-large and TangoFlux, then mixes them. Each column compares the distributions of real and generated VGGish features within one scene type using FAD. Lower scores indicate closer distributions. The two smallest mixtures have only 199 and 283 examples, respectively, on which to estimate those distributions. On MECAT, Table~\ref{tab:t2a-mecat} reports FAD for all seven scene types, and Table~\ref{tab:t2a-mecat-speech} reports transcription error and speech naturalness for the four that contain dialogue.

SkyAudio-V1 has lower FAD than the Expert-Pipeline cascade in six of seven scene types, including speech with music (2.52 versus 9.55), music with effects (5.45 versus 5.55), and scenes with all three components (2.86 versus 6.38). The cascade retains an advantage for effects alone (7.35 versus 10.26).

\begin{table}[!tbp]
\centering\footnotesize
\setlength{\tabcolsep}{2.4pt}
\caption{FAD by scene type on MECAT.}
\label{tab:t2a-mecat}
\begin{tabularx}{\linewidth}{@{}Lrrrrrrr@{}}
\toprule
Model & S00 \(\downarrow\) & 0M0 \(\downarrow\) & 00A \(\downarrow\) & SM0 \(\downarrow\) & S0A \(\downarrow\) & 0MA \(\downarrow\) & SMA \(\downarrow\) \\
\midrule
TangoFlux (sound-\allowbreak{}effects specialist) & 10.54 & 5.04 & 15.68 & 11.57 & 10.92 & 9.71 & 11.40 \\
MusicGen (music specialist) & 26.74 & 4.53 & 43.68 & 19.83 & 30.38 & 13.06 & 20.18 \\
Qwen3-\allowbreak{}TTS (speech specialist) & 8.75 & 21.68 & 51.42 & 10.20 & 19.62 & 23.17 & 16.53 \\
Expert-\allowbreak{}Pipeline (cascade) & 8.46 & 3.93 & 7.35 & 9.55 & 7.10 & 5.55 & 6.38 \\
Dasheng AudioGen & 1.76 & \textbf{1.68} & \textbf{4.07} & \underline{1.70} & \underline{1.75} & \textbf{3.25} & \underline{2.17} \\
MiDashengLM-\allowbreak{}Gen & \textbf{0.87} & 1.97 & \underline{6.05} & \textbf{0.98} & \textbf{1.54} & \underline{4.23} & \textbf{1.88} \\
\midrule
\evaloursrow\evalours{} & \underline{1.56} & \underline{1.90} & 10.26 & 2.52 & 2.05 & 5.45 & 2.86 \\
\bottomrule
\end{tabularx}
\end{table}

MMAG~\cite{zheng2026mmag} selects 10 s clips from the AudioCaps, VGGSound~\cite{t2aar200414368} and MECAT test sets. Each contains at least two content types. Spoken clips contain a single English speaker. For text-conditioned generation on MMAG (Table~\ref{tab:t2a-mmag}), we expand each of the 3,974 scene descriptions before generating the audio. The MMAG voice-cloning evaluation adds a speaker reference for 691 scenes (Table~\ref{tab:t2a-mmag-voice}). The MMAG timestamp evaluation tests when speech and effects occur in 1,828 scenes (Table~\ref{tab:t2a-mmag-time}). The baselines include AuDirector~\cite{t2aar260511866} for audio storytelling, the joint audio-video generators LTX-2~\cite{t2aar260103233}, Ovi~\cite{t2aar251001284}, and MOVA~\cite{t2aar260208794}, and two sizes of Ming-Omni-TTS~\cite{yan2025minguniaudio}.

We compute FD from the VGGish embeddings of the generated and reference recordings. The published baselines do not specify the embedding model used for FD in MMAG text-conditioned generation (Table~\ref{tab:t2a-mmag}) and MMAG voice cloning (Table~\ref{tab:t2a-mmag-voice}). CNN14 class predictions give KL divergence and IS. AudioBox PQ estimates production quality, UTMOSv2~\cite{t2aar240909305} predicts speech naturalness, and CLAP compares the audio with the original description.

Whisper-large-v3~\cite{t2aar221204356} transcribes clips with dialogue. WER is capped at one for each utterance before averaging. AnyAudio-Judge (AAJ)~\cite{li2026anyaudiojudge} measures adherence to the description by averaging the judge probabilities for yes/no checks within each prompt and then across prompts.

SkyAudio-V1 has the lowest reported WER (0.0238) and an AAJ score of 0.8386. Its production-quality score is 7.1724. Ming-Omni-TTS-0.5B receives a higher predicted speech-naturalness score (3.43 versus 2.9282), illustrating the distinction between intelligible dialogue and natural-sounding speech.

\begin{table}[!tbp]
\centering\footnotesize
\setlength{\tabcolsep}{2.4pt}
\caption{Text-conditioned generation on MMAG.}
\label{tab:t2a-mmag}
\begin{tabularx}{\linewidth}{@{}Lrrrrrrrr@{}}
\toprule
Model & FD \(\downarrow\) & KL \(\downarrow\) & IS \(\uparrow\) & PQ \(\uparrow\) & WER \(\downarrow\) & UTMOSv2 \(\uparrow\) & CLAP \(\uparrow\) & AAJ \(\uparrow\) \\
\midrule
AuDirector (agent cascade) & 5.19 & 1.60 & 2.62 & 6.71 & 0.08 & 2.68 & \textbf{0.34} & 0.76 \\
LTX-\allowbreak{}2 (audio-\allowbreak{}visual) & 2.89 & 1.31 & 2.90 & \underline{7.22} & 0.04 & 2.90 & \textbf{0.34} & 0.76 \\
Ovi (audio-\allowbreak{}visual) & 3.91 & 1.50 & 2.06 & 6.05 & 0.13 & 2.25 & 0.30 & 0.74 \\
MOVA (audio-\allowbreak{}visual) & 4.38 & 1.28 & 2.59 & 6.74 & 0.15 & 2.69 & 0.31 & 0.78 \\
Dasheng-\allowbreak{}AudioGen-\allowbreak{}Base & \textbf{1.78} & \textbf{0.87} & \textbf{3.17} & 6.67 & 0.11 & 2.77 & \textbf{0.34} & \underline{0.80} \\
Dasheng-\allowbreak{}AudioGen-\allowbreak{}Fine (structured input) & \underline{1.79} & \underline{0.89} & \underline{3.11} & 6.79 & 0.11 & 2.76 & \underline{0.33} & \underline{0.80} \\
Ming-\allowbreak{}Omni-\allowbreak{}TTS-\allowbreak{}0.5B & 8.72 & 2.80 & 1.56 & \textbf{7.35} & \underline{0.03} & \textbf{3.43} & 0.26 & 0.65 \\
Ming-\allowbreak{}Omni-\allowbreak{}TTS-\allowbreak{}16.8B-\allowbreak{}A3B & 7.98 & 2.46 & 1.65 & 7.14 & \underline{0.03} & \underline{3.33} & 0.27 & 0.67 \\
\midrule
\evaloursrow\evalours{} & 2.48 & 0.97 & 2.74 & 7.17 & \textbf{0.02} & 2.93 & \underline{0.33} & \textbf{0.84} \\
\bottomrule
\end{tabularx}
\end{table}

\paragraph{Discussion.}
SkyAudio-V1, a unified audio generation model, matches or surpasses specialized systems across multiple text-to-audio tasks. On the standard English and Mandarin splits of Seed-TTS, it outperforms every closed-source speech API evaluated in both languages, with a bilingual mean error of 0.560\%. On both OpenTTS Seed-TTS and CV3-Eval, it achieves the lowest mean transcription error in text-only synthesis and voice cloning, while also attaining the highest mean speaker similarity in cloning. SkyAudio-V1 also controls how a line is delivered. On InstructTTS-eval, it leads on explicit acoustic instructions (98.97\% pass rate) and ties AuK for first on descriptive style instructions (98.72\%). In music generation, SkyAudio-V1 most closely matches the MusicCaps reference recordings in both acoustic feature spaces, and on HeartBeats it earns the highest predicted production quality for both English and Mandarin songs. For environmental sounds, SkyAudio-V1 leads AudioCaps on predicted enjoyment, usefulness, and production quality. In mixed scenes, it achieves the lowest dialogue transcription error and the highest prompt-adherence score across all three MMAG tasks, including scenes with a reference voice or explicit timing cues. Its lead is less consistent for lyric accuracy and the timing of individual sound effects.

\FloatBarrier
\endgroup

\begingroup
\raggedbottom
\captionsetup[table]{justification=raggedright,singlelinecheck=false}
\setlength{\intextsep}{8pt plus 1pt minus 1pt}
\subsection{Audio Editing}
\label{sec:eval_editing}

We evaluate whether an editor makes the requested change and how much of the surrounding audio it preserves. The domain-specific tests measure individual properties, including word accuracy outside an edit, the magnitude of a requested gain change, and the fidelity of an extracted instrument. Bold and underlined entries indicate the best and second-best distinct values among the models ranked for each metric. Ties share a mark.

\subsubsection{Sound-Event Editing}
The in-house tests use 389 deletion cases, 93 background replacements, and 200 reference-free additions (Table~\ref{tab:event_details}). Feature distance (FD) and log-spectral distance (LSD) measure agreement with the target audio, while CLAP~\cite{elizalde2022clap} measures alignment with the target description. SkyAudio-V1 has the lowest FD and LSD and the highest CLAP among reported results for both deletion and background replacement. On addition, it again has the lowest distances (15.876 FD and 1.261 LSD), but its CLAP score of 0.277 ties UNISON D24 and trails UNISON D20 at 0.291.

\begin{table}[!htb]
\centering\small
\setlength{\tabcolsep}{3pt}
\caption{Sound-event editing on the three in-house test sets.}
\label{tab:event_details}
\begin{tabularx}{\linewidth}{@{}Lrrrrrrrrr@{}}
\toprule
 & \multicolumn{3}{c}{Deletion} & \multicolumn{3}{c}{Background replacement} & \multicolumn{3}{c}{Sound event addition} \\
\cmidrule(lr){2-4}\cmidrule(lr){5-7}\cmidrule(lr){8-10}
Model & FD $\downarrow$ & LSD $\downarrow$ & CLAP $\uparrow$ & FD $\downarrow$ & LSD $\downarrow$ & CLAP $\uparrow$ & FD $\downarrow$ & LSD $\downarrow$ & CLAP $\uparrow$ \\
\midrule
UNISON D24~\cite{li2026unison} & 14.050 & 3.031 & 0.174 & \underline{26.096} & 2.785 & \underline{0.222} & 22.902 & 2.620 & \underline{0.277} \\
UNISON D20 & \underline{12.348} & 3.089 & 0.168 & 29.206 & 2.912 & 0.164 & \underline{18.585} & 2.320 & \textbf{0.291} \\
Audio-Omni~\cite{tian2026audioomni} & 20.082 & 2.931 & \underline{0.211} & --- & --- & --- & 32.082 & \underline{2.139} & 0.235 \\
MMEdit~\cite{tao2025mmedit} & 15.546 & 3.162 & 0.163 & 51.604 & 2.762 & 0.089 & 19.187 & 2.751 & 0.237 \\
ZETA / DDPM-Friendly~\cite{manor2024zeta,huberman2023editfriendly} & 31.877 & \underline{2.911} & 0.179 & 35.357 & 2.704 & 0.212 & 28.494 & 2.852 & 0.212 \\
SDEdit~\cite{meng2021sdedit} & 40.723 & 3.036 & 0.137 & 56.042 & 2.824 & 0.174 & 42.164 & 2.968 & 0.165 \\
SteerSound~\cite{fu2026steersound} & 25.859 & 3.754 & 0.124 & 65.653 & \underline{2.611} & 0.187 & 86.718 & 2.821 & $-0.054$ \\
\evaloursrow\evalours{} & \textbf{6.886} & \textbf{1.334} & \textbf{0.239} & \textbf{16.758} & \textbf{1.636} & \textbf{0.298} & \textbf{15.876} & \textbf{1.261} & \underline{0.277} \\
\bottomrule
\end{tabularx}
\end{table}

\subsubsection{Speech Editing}

\paragraph{Speech-content insertion, deletion, and replacement.}
Seven systems edit the same 537 in-house examples using the edit-region and preservation metrics from doteBench~\cite{wang2026dotettsedit}. Table~\ref{tab:speech_details} reports recognition errors separately for edited and unedited words. SkyAudio-V1 has the lowest error in both regions for insertion (161 cases) and deletion (176 cases). Its edited-region error is 8.82\% on insertion and 14.59\% on deletion, compared with 16.95\% and 39.30\% for dots.tts.edit. On replacement (200 cases), SkyAudio-V1 has the lowest error outside the edit (3.01\%), followed by dots.tts.edit (3.12\%). Within the replacement region, dots.tts.edit has the lowest error (3.74\%), followed by MiMo-Audio-Instruct (5.53\%) and SkyAudio-V1 (6.18\%).

\begin{table}[!tbp]
\centering\small
\setlength{\tabcolsep}{4pt}
\caption{Speech content editing results for insertion, deletion, and replacement.}
\label{tab:speech_details}
\begin{tabularx}{\linewidth}{@{}Lrrrrrr@{}}
\toprule
 & \multicolumn{2}{c}{Recognition error} & \multicolumn{2}{c}{WDTW deviation} & & \\
\cmidrule(lr){2-3}\cmidrule(lr){4-5}
Model & Edited (\%) $\downarrow$ & Unedited (\%) $\downarrow$ & Duration (\%) $\downarrow$ & F0 (st) $\downarrow$ & SpkSim $\uparrow$ & UTMOS $\uparrow$ \\
\midrule
\multicolumn{7}{@{}l}{\textit{Insertion (161 cases)}} \\
FireRedTTS3-Instruct~\cite{shen2026fireredtts3} & 78.39 & 25.90 & 23.28 & 3.37 & 0.826 & 3.01 \\
AuK~\cite{ma2026auk} & 76.57 & 37.16 & 33.68 & 4.28 & 0.797 & 2.73 \\
Ming-UniAudio~\cite{yan2025minguniaudio} & 74.81 & 34.85 & 23.94 & 3.48 & 0.720 & 2.67 \\
Step-Audio-EditX~\cite{yan2025stepaudioeditx} & 53.03 & 13.55 & 19.06 & 3.76 & 0.724 & \textbf{3.51} \\
MiMo-Audio-Instruct~\cite{xiaomi2025mimoaudio} & 25.73 & 20.96 & 19.97 & 4.58 & 0.601 & 2.71 \\
dots.tts.edit & \underline{16.95} & \underline{12.20} & \underline{10.57} & \underline{2.16} & \underline{0.867} & 3.10 \\
\evaloursrow\evalours{} & \textbf{8.82} & \textbf{8.70} & \textbf{6.06} & \textbf{1.03} & \textbf{0.901} & \underline{3.30} \\
\midrule
\multicolumn{7}{@{}l}{\textit{Deletion (176 cases)}} \\
FireRedTTS3-Instruct & 250.25 & 17.90 & 19.43 & 2.57 & \underline{0.839} & 2.94 \\
AuK & 68.66 & 63.88 & 49.48 & 5.54 & 0.449 & 3.07 \\
Ming-UniAudio & 203.48 & 19.70 & 16.34 & 2.51 & 0.777 & 2.91 \\
Step-Audio-EditX & 367.33 & 15.96 & 23.67 & 3.49 & 0.728 & \textbf{3.46} \\
MiMo-Audio-Instruct & 46.60 & 24.83 & 22.02 & 4.83 & 0.563 & 2.75 \\
dots.tts.edit & \underline{39.30} & \underline{15.78} & \underline{11.49} & \underline{2.11} & 0.820 & 3.12 \\
\evaloursrow\evalours{} & \textbf{14.59} & \textbf{9.97} & \textbf{6.82} & \textbf{0.97} & \textbf{0.892} & \underline{3.24} \\
\midrule
\multicolumn{7}{@{}l}{\textit{Replacement (200 cases)}} \\
FireRedTTS3-Instruct & 12.92 & 3.73 & 8.35 & 1.58 & 0.847 & 3.03 \\
AuK & 41.60 & 9.90 & 8.71 & \underline{1.51} & \underline{0.873} & 2.79 \\
Ming-UniAudio & 76.89 & 6.89 & 11.75 & 2.19 & 0.818 & 2.80 \\
Step-Audio-EditX & 33.20 & 4.40 & 8.07 & 2.70 & 0.819 & \textbf{3.46} \\
MiMo-Audio-Instruct & \underline{5.53} & 5.58 & 13.99 & 4.39 & 0.700 & 2.85 \\
dots.tts.edit & \textbf{3.74} & \underline{3.12} & \underline{7.51} & 1.75 & \textbf{0.887} & \underline{3.20} \\
\evaloursrow\evalours{} & 6.18 & \textbf{3.01} & \textbf{5.47} & \textbf{1.32} & 0.854 & 3.14 \\
\bottomrule
\end{tabularx}
\end{table}

\paragraph{Prosody, speaker identity, and naturalness after a word edit.}
On words outside the edit, WDTW-Dur compares word durations using dynamic time warping~\cite{lv2026ast,wang2026dotettsedit}, while WDTW-F0 measures pitch deviations on aligned words~\cite{wang2026dotettsedit}. SkyAudio-V1 has the smallest deviations for all three operations. On replacement, its duration error is 5.47\% and its F0 deviation is 1.32 semitones, compared with 7.51\% and 1.75 semitones for dots.tts.edit. SkyAudio-V1 has the highest speaker similarity on insertion (0.901) and deletion (0.892). On replacement, dots.tts.edit leads at 0.887, compared with 0.854 for SkyAudio-V1. Step-Audio-EditX has the highest predicted naturalness (UTMOS~\cite{saeki2022utmos}) on all three operations.

\paragraph{Speed, pitch, and volume control.}
Ming Acoustic~\cite{yan2025minguniaudio} tests 300 examples across Mandarin and English. Table~\ref{tab:ming_details} weights the two languages equally, using character error rate for Mandarin and word error rate for English. On speed edits, SkyAudio-V1 has the lowest relative duration error (RDE), 0.385\%, followed by FireRedAudio~\cite{shen2026fireredaudio} at 3.310\%. On volume edits, SkyAudio-V1 has the highest speaker similarity (0.974) and the lowest recognition error (1.430\%), yet its relative amplitude error (RAE) is 26.595\%, compared with 3.065\% for FireRedAudio. On pitch edits, SkyAudio-V1 has the lowest recognition error (2.080\%). AuK and AuK-Flash~\cite{ma2026auk} tie for the highest speaker similarity (0.5550), compared with 0.4435 for SkyAudio-V1.

\begin{table}[!tbp]
\centering\small
\setlength{\tabcolsep}{3pt}
\caption{Speed, pitch, and volume editing on Ming Acoustic.}
\label{tab:ming_details}
\begin{tabularx}{\linewidth}{@{}Lrrrrrrrr@{}}
\toprule
 & \multicolumn{3}{c}{Speed} & \multicolumn{2}{c}{Pitch} & \multicolumn{3}{c}{Volume} \\
\cmidrule(lr){2-4}\cmidrule(lr){5-6}\cmidrule(lr){7-9}
Model & \makecell[r]{WER/CER\\(\%) $\downarrow$} & SIM $\uparrow$ & \makecell[r]{RDE\\(\%) $\downarrow$} & \makecell[r]{WER/CER\\(\%) $\downarrow$} & SIM $\uparrow$ & \makecell[r]{WER/CER\\(\%) $\downarrow$} & SIM $\uparrow$ & \makecell[r]{RAE\\(\%) $\downarrow$} \\
\midrule
Ming-UniAudio-Edit & 11.705 & 0.6150 & 6.140 & 10.410 & 0.3000 & 1.530 & 0.830 & 13.300 \\
AuK-Flash & 4.130 & \textbf{0.7900} & 11.265 & 3.805 & \textbf{0.5550} & 2.345 & \underline{0.965} & 21.580 \\
AuK & 3.760 & 0.7700 & 11.265 & 2.870 & \textbf{0.5550} & 1.625 & 0.955 & 29.145 \\
FireRedTTS3-Instruct & \underline{3.510} & 0.7550 & 4.320 & 2.640 & 0.4750 & 1.475 & 0.910 & \underline{4.010} \\
FireRedAudio & \textbf{3.215} & 0.7500 & \underline{3.310} & \underline{2.520} & \underline{0.4800} & \underline{1.450} & 0.935 & \textbf{3.065} \\
\evaloursrow\evalours{} & 3.890 & \underline{0.7880} & \textbf{0.385} & \textbf{2.080} & 0.4435 & \textbf{1.430} & \textbf{0.974} & 26.595 \\
\bottomrule
\end{tabularx}
\end{table}

\paragraph{Emotion editing.}
doteBench~\cite{wang2026dotettsedit} evaluates whether an edit conveys the requested emotion and preserves speech outside the edited region (Table~\ref{tab:emotion_details}). The judge recognizes the requested emotion in 29.34\% of SkyAudio-V1 target segments, second to dots.tts.edit at 37.98\%. SkyAudio-V1 also ranks second in speaker similarity (0.815), pitch preservation (1.80 semitones of F0 deviation), and predicted naturalness (3.27 UTMOS). Its transcription error is the highest among the editors at 10.93\%, compared with 3.19\% for dots.tts.edit and 2.46\% for Step-Audio-EditX.

\begin{table}[tbp]
\centering\small
\setlength{\tabcolsep}{5pt}
\caption{Emotion editing on doteBench.}
\label{tab:emotion_details}
\begin{tabularx}{\linewidth}{@{}Lrrrrrr@{}}
\toprule
Model & \makecell[r]{Emotion Acc.\\(\%) $\uparrow$} & \makecell[r]{WER/CER\\(\%) $\downarrow$} & \makecell[r]{WDTW duration\\(\%) $\downarrow$} & \makecell[r]{WDTW F0\\(st) $\downarrow$} & SpkSim $\uparrow$ & UTMOS $\uparrow$ \\
\midrule
\multicolumn{7}{@{}l}{\textit{Reference conditions (descriptive only)}} \\
Identity & 20.43 & 2.76 & 0.00 & 0.00 & 1.000 & 3.07 \\
Data pipeline & 36.78 & 3.14 & 3.19 & 0.74 & 0.870 & 2.77 \\
\midrule
AuK & 27.40 & 5.62 & 9.87 & 4.84 & 0.728 & 3.18 \\
Step-Audio-EditX & 23.08 & \textbf{2.46} & 11.28 & 3.58 & 0.701 & \textbf{3.54} \\
Ming-UniAudio & 25.72 & 6.82 & 12.73 & 6.68 & 0.325 & 2.86 \\
MiMo-Audio-Instruct & 23.08 & 4.59 & 13.49 & 4.88 & 0.644 & 2.95 \\
FireRedTTS3-Instruct & 20.43 & 3.70 & \textbf{5.65} & \textbf{1.55} & \textbf{0.906} & 2.92 \\
dots.tts.edit & \textbf{37.98} & \underline{3.19} & \underline{6.96} & 2.09 & 0.657 & 3.00 \\
\evaloursrow\evalours{} & \underline{29.34} & 10.93 & 7.27 & \underline{1.80} & \underline{0.815} & \underline{3.27} \\
\bottomrule
\end{tabularx}
\end{table}

\paragraph{Speech enhancement and environment transfer.}
SpeechEditBench~\cite{zhang2026speecheditbench} tests 200 enhancement and 300 environment-transfer cases. The target criterion measures whether the acoustic change succeeds, and preservation requires a transcription error rate of at most 10\%. SkyAudio-V1 passes the target criterion on 49.20\% of cases and preservation on 89.20\%. Both pass on 44.80\% (Table~\ref{tab:signal_details}). Thus 4.40\% of all cases reach the target but fail preservation, whereas 44.40\% preserve the words but miss the acoustic target. SkyAudio-V1 has the highest joint and target success rates among the ranked editors. Qwen3-Omni ranks second in joint success (37.80\%), while Ming-UniAudio leads on preservation (91.40\%). DeepFilterNet + DSP achieves 68.20\% joint success and is reported separately as a specialist reference. The SkyAudio-V1 evaluation uses a 1.6-second response window for RT60 estimation and in-house background prompts.

\begin{table}[!htb]
\centering\small
\setlength{\tabcolsep}{5pt}
\caption{Acoustic editing success rates on SpeechEditBench.}
\label{tab:signal_details}
\begin{tabularx}{\linewidth}{@{}l*{3}{>{\raggedleft\arraybackslash}X}@{}}
\toprule
Model & Joint (\%) $\uparrow$ & Target (\%) $\uparrow$ & Preservation (\%) $\uparrow$ \\
\midrule
\multicolumn{4}{@{}l}{\textit{Specialist reference (unranked)}} \\
DeepFilterNet + DSP~\cite{schroeter2023deepfilternet} & 68.20 & 73.20 & --- \\
\midrule
Ming-UniAudio & 25.85 & 29.66 & \textbf{91.40} \\
Step-Audio-EditX & 22.89 & 40.96 & 48.80 \\
Qwen3-Omni~\cite{xu2025qwen3omni} & \underline{37.80} & 42.00 & --- \\
Kimi-Audio~\cite{kimiteam2025kimiaudio} & 8.25 & 38.23 & --- \\
MiMo-Audio-Base & 4.44 & 43.35 & --- \\
MiMo-Audio-Instruct & 0.80 & \underline{45.69} & --- \\
Gemini-Live~\cite{google2026geminilive} & 36.69 & 41.53 & --- \\
GPT-Realtime~\cite{openai2026gptrealtime} & 27.60 & 43.60 & --- \\
dots.tts.edit & 31.80 & 37.20 & --- \\
AuK & 37.07 & --- & --- \\
AuK-Flash & 30.26 & --- & --- \\
\evaloursrow\evalours{} & \textbf{44.80} & \textbf{49.20} & \underline{89.20} \\
\bottomrule
\end{tabularx}
\end{table}

\subsubsection{Music Editing}

\paragraph{Instrument-stem editing.}
The in-house stem test uses a fixed set of 125 clips for each of four operations (Table~\ref{tab:stem_details}). We compare M2UGen~\cite{liu2023m2ugen}, Instruct-MusicGen~\cite{zhang2024instructmusicgen}, and AURA~\cite{trinh2026aura} with MusicMagus~\cite{zhang2024musicmagus}, SDEdit~\cite{meng2021sdedit}, and the DDPM-Friendly~\cite{huberman2023editfriendly,manor2024zeta} and DDIM~\cite{song2020ddim} inversion baselines. The evaluation includes structural similarity (SSIM)~\cite{wang2004ssim}, a Demucs-based measure~\cite{defossez2019demucs}, and scale-invariant signal-to-distortion ratio (SI-SDR)~\cite{leroux2018sisdr}.

\begin{table}[!htb]
\centering\small
\setlength{\tabcolsep}{3pt}
\caption{Instrument-stem editing by operation. }
\label{tab:stem_details}
\begin{tabularx}{\linewidth}{@{}Lrrrrrrr@{}}
\toprule
Model & FAD $\downarrow$ & CLAP $\uparrow$ & KL $\downarrow$ & SSIM $\uparrow$ & P-Demucs $\uparrow$ & SI-SDR (dB) $\uparrow$ & SDRi (dB)$\uparrow$ \\
\midrule
\multicolumn{8}{@{}l}{\textit{Addition}} \\
M2UGen & 5.646 & \textbf{0.324} & 1.429 & 0.066 & 0.821 & \evalNA{} & \evalNA{} \\
Instruct-MusicGen & \underline{3.729} & 0.242 & \underline{0.705} & 0.295 & \underline{0.893} & \evalNA{} & \evalNA{} \\
AURA & 3.957 & 0.187 & 0.954 & \underline{0.404} & 0.393 & \evalNA{} & \evalNA{} \\
DDPM-Friendly & 6.478 & \underline{0.323} & 1.620 & 0.256 & 0.607 & \evalNA{} & \evalNA{} \\
MusicMagus & 15.575 & 0.128 & 2.385 & 0.156 & 0.643 & \evalNA{} & \evalNA{} \\
SDEdit & 9.434 & 0.304 & 2.039 & 0.126 & 0.679 & \evalNA{} & \evalNA{} \\
DDIM Inversion & 10.900 & 0.231 & 1.825 & 0.113 & 0.607 & \evalNA{} & \evalNA{} \\
\evaloursrow\evalours{} & \textbf{0.807} & 0.245 & \textbf{0.243} & \textbf{0.551} & \textbf{0.964} & \evalNA{} & \evalNA{} \\
\midrule
\multicolumn{8}{@{}l}{\textit{Removal}} \\
M2UGen & 5.386 & \underline{0.309} & 1.474 & 0.075 & 0.519 & $-44.164$ & $-52.957$ \\
Instruct-MusicGen & 3.951 & 0.286 & 0.803 & 0.343 & 0.567 & \underline{$-6.973$} & \underline{$-15.812$} \\
AURA & \underline{3.326} & 0.243 & 0.857 & \underline{0.395} & \underline{0.900} & $-16.947$ & $-25.786$ \\
DDPM-Friendly & 4.158 & 0.239 & \underline{0.760} & 0.353 & 0.467 & $-33.453$ & $-42.292$ \\
MusicMagus & 13.432 & 0.252 & 1.808 & 0.269 & 0.633 & $-36.888$ & $-45.728$ \\
SDEdit & 8.846 & \textbf{0.315} & 1.660 & 0.150 & 0.600 & $-38.987$ & $-47.826$ \\
DDIM Inversion & 14.748 & 0.280 & 2.260 & 0.085 & 0.800 & $-46.921$ & $-55.761$ \\
\evaloursrow\evalours{} & \textbf{0.495} & 0.192 & \textbf{0.141} & \textbf{0.620} & \textbf{0.933} & \textbf{4.796} & \textbf{\boldmath $-4.044$} \\
\midrule
\multicolumn{8}{@{}l}{\textit{Extraction}} \\
M2UGen & \underline{2.816} & \underline{0.324} & \underline{1.353} & 0.120 & 0.156 & $-47.812$ & $-38.769$ \\
Instruct-MusicGen & 4.769 & 0.285 & 1.802 & 0.183 & 0.031 & \underline{$-25.808$} & \underline{$-16.723$} \\
AURA & 5.572 & 0.253 & 1.691 & 0.197 & \underline{0.625} & $-35.702$ & $-26.617$ \\
DDPM-Friendly & 6.035 & 0.316 & 1.426 & 0.203 & 0.031 & $-40.529$ & $-31.444$ \\
MusicMagus & 6.321 & 0.305 & 1.403 & \underline{0.238} & 0.219 & $-39.091$ & $-30.006$ \\
SDEdit & 7.784 & 0.228 & 2.042 & 0.143 & 0.000 & $-42.650$ & $-33.564$ \\
DDIM Inversion & 10.123 & 0.131 & 2.030 & 0.128 & 0.000 & $-49.694$ & $-40.608$ \\
\evaloursrow\evalours{} & \textbf{1.101} & \textbf{0.447} & \textbf{0.464} & \textbf{0.479} & \textbf{0.875} & \textbf{\boldmath $-8.328$} & \textbf{0.757} \\
\midrule
\multicolumn{8}{@{}l}{\textit{Replacement}} \\
DDPM-Friendly & \underline{2.711} & \underline{0.392} & \underline{1.225} & 0.235 & 0.500 & \underline{$-38.723$} & \underline{$-27.756$} \\
MusicMagus & 3.275 & 0.341 & 1.306 & \underline{0.279} & 0.250 & $-40.419$ & $-29.451$ \\
SDEdit & 3.770 & 0.386 & 1.371 & 0.178 & 0.250 & $-42.355$ & $-31.387$ \\
DDIM Inversion & 6.211 & 0.190 & 1.819 & 0.121 & \underline{0.750} & $-48.320$ & $-37.353$ \\
\evaloursrow\evalours{} & \textbf{0.611} & \textbf{0.461} & \textbf{0.138} & \textbf{0.694} & \textbf{1.000} & \textbf{\boldmath $-0.985$} & \textbf{9.983} \\
\bottomrule
\end{tabularx}
\end{table}

On addition, SkyAudio-V1 attains the lowest Fréchet Audio Distance~\cite{kilgour2018fad} (0.807), while M2UGen has the highest alignment with the target description (CLAP of 0.324 versus 0.245 for SkyAudio-V1). On removal, stem energy changes in the intended direction in 93.3\% of eligible cases, but SDR falls by 4.044~dB relative to the input. SI-SDR and SDRi are inapplicable to addition.

On extraction, SkyAudio-V1 has the highest CLAP (0.447), compared with 0.253 for AURA. Extraction improves SDR by 0.757~dB over the input, with an output SI-SDR of \(-8.328\)~dB. Replacement shows the largest relative gain (9.983~dB SDRi) and the intended direction of energy change on every eligible case.

\paragraph{Mandarin lyric replacement.}
The in-house lyric test scores the delivered mixes at their original duration. It measures phoneme error rate (PER) separately for local and full-sentence edits, alongside voice similarity (SIM), pitch-contour correlation (F0-CORR), and vocal quality (VS), as shown in Table~\ref{tab:lyric_details}. SkyAudio-V1 obtains an overall PER of 0.0959, compared with 0.5568 for YingMusic-Singer-Plus~\cite{hao2026yingmusicsinger} and 0.6132 for Vevo2~\cite{zhang2025vevo2}. Its PER is lower for full sentences (0.0650) than for partial edits (0.0986), whereas both comparison systems have higher error on full sentences. Against YingMusic-Singer-Plus, similarity rises from 0.8059 to 0.9397 and pitch correlation from 0.5983 to 0.8285.

\begin{table}[!tbp]
\centering\small
\setlength{\tabcolsep}{5pt}
\caption{Mandarin lyric replacement on original-duration mixes.}
\label{tab:lyric_details}
\begin{tabularx}{\linewidth}{@{}Lrrrrrr@{}}
\toprule
Model & Partial PER $\downarrow$ & Full-sentence PER $\downarrow$ & Overall PER $\downarrow$ & SIM $\uparrow$ & F0-CORR $\uparrow$ & VS $\uparrow$ \\
\midrule
Vevo2 & 0.6089 & 0.6628 & 0.6132 & 0.5365 & 0.0873 & 1.2456 \\
YingMusic-Singer-Plus & \underline{0.5530} & \underline{0.5996} & \underline{0.5568} & \underline{0.8059} & \underline{0.5983} & \underline{2.2016} \\
\evaloursrow\evalours{} & \textbf{0.0986} & \textbf{0.0650} & \textbf{0.0959} & \textbf{0.9397} & \textbf{0.8285} & \textbf{2.3615} \\
\bottomrule
\end{tabularx}
\end{table}

\FloatBarrier
\subsubsection{MMAE}

\paragraph{Instruction complexity on MMAE.}
MMAE~\cite{ma2026mmae} evaluates instruction following and preservation together across sound, music, and speech. It contains 1,003 single-instruction and 997 multiple-instruction cases. Instruction Following Rate (IFR) and Consistency Rate (CR) average the fraction of rubrics passed per case for the requested change and for preservation, respectively. Exact Match Rate (EMR) counts cases that pass every applicable rubric. On the full set, SkyAudio-V1 reaches 50.61\% IFR, 84.56\% CR, and 10.40\% EMR, compared with 44.86\%, 58.88\%, and 3.05\% for Step-Audio-EditX (Table~\ref{tab:mmae_complexity}). Returning the input gives the highest CR (94.13\%) but satisfies every rubric in only 4.60\% of cases. From single to multiple instructions, SkyAudio-V1's IFR falls from 55.91\% to 45.27\% and EMR from 14.26\% to 6.52\%, while CR decreases from 84.78\% to 84.34\%. Across the three MMAE tables, ranks compare Step-Audio-EditX, Ming-UniAudio, and SkyAudio-V1 on the same 2,000 cases. Identity and Noise are controls. The 801 cases with inputs of at most 10 seconds also have results for MMEdit~\cite{tao2025mmedit}, Audio-Omni~\cite{tian2026audioomni}, and SmartDJ~\cite{lan2026smartdj} with and without its planner.

\begin{table}[!tbp]
\centering\small
\setlength{\tabcolsep}{3pt}
\caption{MMAE rates by instruction complexity. Ranks compare editors evaluated on the full set.}
\label{tab:mmae_complexity}
\begin{tabularx}{\linewidth}{@{}l*{9}{>{\raggedleft\arraybackslash}X}@{}}
\toprule
 & \multicolumn{3}{c}{Single instruction} & \multicolumn{3}{c}{Multiple instructions} & \multicolumn{3}{c}{Overall} \\
\cmidrule(lr){2-4}\cmidrule(lr){5-7}\cmidrule(lr){8-10}
Model & \makecell[r]{IFR\\(\%) $\uparrow$} & \makecell[r]{CR\\(\%) $\uparrow$} & \makecell[r]{EMR\\(\%) $\uparrow$} & \makecell[r]{IFR\\(\%) $\uparrow$} & \makecell[r]{CR\\(\%) $\uparrow$} & \makecell[r]{EMR\\(\%) $\uparrow$} & \makecell[r]{IFR\\(\%) $\uparrow$} & \makecell[r]{CR\\(\%) $\uparrow$} & \makecell[r]{EMR\\(\%) $\uparrow$} \\
\midrule
\multicolumn{10}{@{}l}{\textbf{Short inputs (801 cases)}} \\
MMEdit & 48.39 & 54.27 & 4.86 & 36.94 & 39.86 & 1.90 & 43.12 & 47.64 & 3.50 \\
Audio-Omni & 58.43 & 64.57 & 6.25 & 41.70 & 47.94 & 3.52 & 50.73 & 56.93 & 4.99 \\
SmartDJ (no planner) & 42.52 & 63.91 & 5.56 & 33.12 & 45.43 & 3.52 & 38.20 & 55.41 & 4.62 \\
SmartDJ (with planner) & 47.54 & 55.09 & 3.47 & 36.06 & 40.38 & 2.71 & 42.26 & 48.33 & 3.12 \\
\midrule
\multicolumn{10}{@{}l}{\textbf{Full set (2,000 cases)}} \\
Identity & 23.87 & 96.15 & 2.89 & 30.90 & 92.09 & 6.32 & 27.37 & 94.13 & 4.60 \\
Noise & 35.03 & 15.23 & 0.00 & 29.12 & 16.14 & 0.00 & 32.08 & 15.68 & 0.00 \\
Step-Audio-EditX & \underline{46.64} & \underline{59.06} & 3.99 & \underline{43.06} & \underline{58.69} & \underline{2.11} & \underline{44.86} & \underline{58.88} & 3.05 \\
Ming-UniAudio & 31.74 & 53.83 & \underline{4.59} & 27.90 & 51.57 & 1.81 & 29.82 & 52.71 & \underline{3.20} \\
\evaloursrow\evalours{} & \textbf{55.91} & \textbf{84.78} & \textbf{14.26} & \textbf{45.27} & \textbf{84.34} & \textbf{6.52} & \textbf{50.61} & \textbf{84.56} & \textbf{10.40} \\
\bottomrule
\end{tabularx}
\end{table}

\paragraph{Single-domain cases on MMAE.}
Table~\ref{tab:mmae_single} separates the 424 sound, 426 music, and 426 speech cases in the full set. SkyAudio-V1 attains the highest full-set IFR and EMR in each domain. Sound edits have the highest IFR (57.47\%) and EMR (15.09\%), despite having the lowest CR of the three (82.28\%). Music and speech yield similar CR (84.44\% and 84.75\%), but their EMR falls to 12.68\% and 11.50\%, respectively. On speech, Step-Audio-EditX reaches 77.27\% CR and 4.69\% EMR.

\begin{table}[!tbp]
\centering\small
\setlength{\tabcolsep}{3pt}
\caption{MMAE rates on single-domain cases. Ranks compare editors evaluated on the full set.}
\label{tab:mmae_single}
\begin{tabularx}{\linewidth}{@{}l*{9}{>{\raggedleft\arraybackslash}X}@{}}
\toprule
 & \multicolumn{3}{c}{Sound} & \multicolumn{3}{c}{Music} & \multicolumn{3}{c}{Speech} \\
\cmidrule(lr){2-4}\cmidrule(lr){5-7}\cmidrule(lr){8-10}
Model & \makecell[r]{IFR\\(\%) $\uparrow$} & \makecell[r]{CR\\(\%) $\uparrow$} & \makecell[r]{EMR\\(\%) $\uparrow$} & \makecell[r]{IFR\\(\%) $\uparrow$} & \makecell[r]{CR\\(\%) $\uparrow$} & \makecell[r]{EMR\\(\%) $\uparrow$} & \makecell[r]{IFR\\(\%) $\uparrow$} & \makecell[r]{CR\\(\%) $\uparrow$} & \makecell[r]{EMR\\(\%) $\uparrow$} \\
\midrule
\multicolumn{10}{@{}l}{\textbf{Short inputs (801 cases)}} \\
MMEdit & 53.07 & 54.22 & 4.88 & 41.85 & 47.19 & 3.94 & 30.52 & 35.40 & 0.99 \\
Audio-Omni & 56.58 & 56.02 & 7.72 & 56.97 & 52.55 & 5.51 & 43.14 & 68.29 & 1.98 \\
SmartDJ (no planner) & 48.12 & 64.45 & 6.50 & 38.50 & 56.88 & 7.09 & 28.03 & 56.22 & 2.97 \\
SmartDJ (with planner) & 51.74 & 53.19 & 4.88 & 46.17 & 46.06 & 2.36 & 32.17 & 43.00 & 0.99 \\
\midrule
\multicolumn{10}{@{}l}{\textbf{Full set (2,000 cases)}} \\
Identity & 30.40 & 94.44 & 6.37 & 25.59 & 94.42 & 4.93 & 31.24 & 92.59 & 3.99 \\
Noise & 40.78 & 20.25 & 0.00 & 31.45 & 13.89 & 0.00 & 20.90 & 14.72 & 0.00 \\
Step-Audio-EditX & \underline{46.51} & \underline{51.38} & \underline{3.07} & \underline{42.75} & \underline{47.84} & \underline{1.88} & \underline{43.52} & \underline{77.27} & 4.69 \\
Ming-UniAudio & 28.77 & 47.88 & 2.12 & 28.97 & 34.71 & 0.94 & 34.13 & 76.01 & \underline{7.04} \\
\evaloursrow\evalours{} & \textbf{57.47} & \textbf{82.28} & \textbf{15.09} & \textbf{51.14} & \textbf{84.44} & \textbf{12.68} & \textbf{49.61} & \textbf{84.75} & \textbf{11.50} \\
\bottomrule
\end{tabularx}
\end{table}

\paragraph{Mixed-domain cases on MMAE.}
The full set includes 179 sound--music, 195 sound--speech, 175 music--speech, and 175 cases combining sound, music, and speech (Table~\ref{tab:mmae_mixed}). SkyAudio-V1 meets all rubrics in 9.23\% of sound--speech cases, compared with 5.14\% for music--speech, 4.00\% for the sound--music--speech combination, and 3.91\% for sound--music. The last two rates each represent seven successful cases. On music--speech, Step-Audio-EditX has a higher instruction following rate (48.66\% versus 45.84\% IFR), while SkyAudio-V1 has a higher consistency rate (90.28\% versus 65.98\% CR) and attains a higher EMR (5.14\% versus 4.00\%).

\begin{table}[!tbp]
\centering\small
\setlength{\tabcolsep}{3pt}
\caption{MMAE rates on mixed-domain cases. Ranks compare editors evaluated on the full set.}
\label{tab:mmae_mixed}
\begin{tabularx}{\linewidth}{@{}l*{12}{>{\raggedleft\arraybackslash}X}@{}}
\toprule
 & \multicolumn{3}{c}{Sound + Music} & \multicolumn{3}{c}{Sound + Speech} & \multicolumn{3}{c}{Music + Speech} & \multicolumn{3}{c}{Sound + Music + Speech} \\
\cmidrule(lr){2-4}\cmidrule(lr){5-7}\cmidrule(lr){8-10}\cmidrule(lr){11-13}
Model & \makecell[r]{IFR\\(\%) $\uparrow$} & \makecell[r]{CR\\(\%) $\uparrow$} & \makecell[r]{EMR\\(\%) $\uparrow$} & \makecell[r]{IFR\\(\%) $\uparrow$} & \makecell[r]{CR\\(\%) $\uparrow$} & \makecell[r]{EMR\\(\%) $\uparrow$} & \makecell[r]{IFR\\(\%) $\uparrow$} & \makecell[r]{CR\\(\%) $\uparrow$} & \makecell[r]{EMR\\(\%) $\uparrow$} & \makecell[r]{IFR\\(\%) $\uparrow$} & \makecell[r]{CR\\(\%) $\uparrow$} & \makecell[r]{EMR\\(\%) $\uparrow$} \\
\midrule
\multicolumn{13}{@{}l}{\textbf{Short inputs (801 cases)}} \\
MMEdit & 49.29 & 48.04 & 4.92 & 46.15 & 53.25 & 5.08 & 44.04 & 60.24 & 3.85 & 36.84 & 46.25 & 1.85 \\
Audio-Omni & 57.32 & 43.41 & 3.28 & 43.68 & 54.47 & 8.47 & 46.19 & 52.47 & 3.85 & 42.37 & 50.97 & 1.85 \\
SmartDJ (no planner) & 42.40 & 55.77 & 1.64 & 33.99 & 44.28 & 3.39 & 33.27 & 39.05 & 1.92 & 34.82 & 35.34 & 3.70 \\
SmartDJ (with planner) & 48.72 & 63.67 & 8.20 & 38.30 & 39.00 & 5.08 & 37.05 & 46.09 & 0.00 & 29.61 & 46.57 & 0.00 \\
\midrule
\multicolumn{13}{@{}l}{\textbf{Full set (2,000 cases)}} \\
Identity & 21.16 & 94.79 & 2.23 & 28.11 & 96.15 & 7.69 & 25.82 & 95.71 & 2.86 & 22.08 & 91.92 & 1.71 \\
Noise & 34.09 & 18.14 & 0.00 & 39.03 & 12.42 & 0.00 & 32.15 & 11.88 & 0.00 & 29.97 & 16.18 & 0.00 \\
Step-Audio-EditX & \underline{41.30} & \underline{44.61} & \underline{0.00} & \underline{48.79} & \underline{66.61} & 5.13 & \textbf{48.66} & \underline{65.98} & \underline{4.00} & \textbf{44.73} & \underline{58.47} & 1.71 \\
Ming-UniAudio & 27.57 & 34.94 & \underline{0.00} & 29.23 & 65.84 & \underline{6.15} & 29.84 & 57.37 & 2.29 & 26.93 & 51.02 & \underline{2.86} \\
\evaloursrow\evalours{} & \textbf{48.18} & \textbf{83.16} & \textbf{3.91} & \textbf{49.69} & \textbf{85.57} & \textbf{9.23} & \underline{45.84} & \textbf{90.28} & \textbf{5.14} & \underline{43.43} & \textbf{84.56} & \textbf{4.00} \\
\bottomrule
\end{tabularx}
\end{table}

\subsubsection{SkyAudio-EditBench: Benchmark Design}
\label{sec:eval_skyaudio_editbench}

We introduce \textbf{SkyAudio-EditBench}, a benchmark for instruction-guided audio editing across speech, music, environmental sound, and their mixtures. It comprises \textbf{74 editing tasks and 2,220 requests}, with 30 requests per task. Each request pairs one source recording with a text instruction. An instruction may apply to the entire recording or identify a particular speaker, sound, or time interval. We organize the tasks by five edit targets describing what changes in the recording and eight task families describing the editing capability involved.

\paragraph{Relation to existing benchmarks.}
Table~\ref{tab:editbench_scope} compares benchmarks by the aspect of a recording that an instruction asks the editor to change. The five edit targets distinguish acoustic rendering (\emph{Signal}), the sources present (\emph{Entity}), a property of a retained source (\emph{Attribute}), the words or notes it carries (\emph{Content}), and the temporal arrangement of the material (\emph{Structure}). The final column records whether the benchmark provides audio of the intended output. SpeechEditBench evaluates the requested attribute change separately from preservation of linguistic content~\cite{zhang2026speecheditbench}. SMEBench uses MIDI edits to specify the requested musical changes~\cite{cervera2026smebench}. MMAE uses instruction-specific criteria to assess edit fidelity and context preservation across speech, music, and sound~\cite{ma2026mmae}.

Specialized evaluations resolve distinctions that broad domain labels can hide. In speech, RealEdit and Ming-Freeform-Audio-Edit examine lexical revision~\cite{peng2024voicecraft,yan2025minguniaudio}, while Step-Audio-Edit and ISSE examine expressive delivery~\cite{yan2025stepaudioeditx,chen2025isse}. Other protocols localize edits to transcript spans~\cite{wang2026dotettsedit}, distinguish global timbre from local expression~\cite{zhao2026editwhospeaks}, or evaluate acoustic, semantic, and compound instructions~\cite{huang2024instructspeech,niu2026voxcanvas}. AnyEditBench extends vocal editing to speech and singing in varied acoustic environments~\cite{zhang2026anyedit}. In music, MelodiaEdit tests changes of instrument, genre, and mood~\cite{yang2025melodia}, while Vishe et al. assess preservation of musical context~\cite{vishe2025context}.

For acoustic scenes, prior evaluations cover instruction-guided sound transformations~\cite{wang2023audit}, event reordering~\cite{tao2025mmedit}, stereo placement~\cite{lan2025guidingaudio}, and control of event timing~\cite{ellis2025recomposer}. StoryGen-Eval and AudioEdit evaluate multi-source stories and general audio transformations, respectively~\cite{chen2026audiochat,tian2026audioomni}. Joint audiovisual benchmarks additionally assess synchronization and consistency between sound and image~\cite{lin2025zeroshotav,wen2026avecompass}.

\begin{table}[!tbp]
\centering\small
\captionsetup{justification=raggedright,singlelinecheck=false}
\setlength{\tabcolsep}{3.5pt}
\caption{Benchmark coverage by edit target and availability of paired target audio.}
\label{tab:editbench_scope}
\begin{tabularx}{\linewidth}{@{}Lcccccc@{}}
\toprule
\multirow{2}{*}{Benchmark} & \multicolumn{5}{c}{Audio Edit Targets} & \multirow{2}{*}{\makecell{Paired target\\audio}} \\
\cmidrule(lr){2-6}
 & Signal & Entity & Attribute & Content & Structure & \\
\midrule
SpeechEditBench~\cite{zhang2026speecheditbench} & \checkmark & \checkmark & \checkmark & \checkmark & --- & --- \\
SEmoEditBench~\cite{xie2026semoedit} & --- & --- & \checkmark & --- & --- & \checkmark\textsuperscript{*} \\
LyricEditBench~\cite{hao2026yingmusicsinger} & --- & --- & --- & \checkmark & --- & --- \\
ZoME-Bench~\cite{liu2025medic} & --- & \checkmark & \checkmark & --- & \checkmark & --- \\
SMEBench~\cite{cervera2026smebench} & \checkmark & \checkmark & \checkmark & --- & --- & \checkmark \\
AudioSet-E~\cite{liang2025audiomorphix} & --- & \checkmark & --- & --- & --- & \checkmark \\
MMAE~\cite{ma2026mmae} & \checkmark & \checkmark & \checkmark & \checkmark & \checkmark & --- \\
\evaloursrow\textbf{SkyAudio-EditBench} & \checkmark & \checkmark & \checkmark & \checkmark & \checkmark & \checkmark \\
\bottomrule
\multicolumn{7}{@{}p{\linewidth}@{}}{\footnotesize A checkmark indicates documented coverage. A dash indicates that the cited source does not establish coverage. \textsuperscript{*}Paired target audio is available on designated SEmoEditBench splits.} \\
\end{tabularx}
\end{table}

SkyAudio-EditBench shares many types of audio edits with MMAE~\cite{ma2026mmae}, including source removal, voice modification, and changes to musical arrangements. SkyAudio-EditBench makes the intended edit more precise by specifying which source or time span to change and what should be preserved. For example, a request can identify a speaker, give the start and end times of the utterance to replace, and require the surrounding dialogue to remain intact. Each editing request is also paired with a target recording that demonstrates the intended result. Listening to the source and target together makes it possible to hear both the requested change and the details an editor should preserve, such as the accompaniment beneath an edited vocal.

\paragraph{Taxonomy of edit targets.}
An audio domain tells us what material an editor works with, but recordings in the same domain can require very different changes. A musical instruction may alter the timbre of an instrument, the key of a passage, or its tempo. To compare the same kind of change across domains, Figure~\ref{fig:editbench_targets} groups tasks by the aspect of the recording that the instruction targets. Within each of the five targets, the outer rings identify the object and the individual task.

\textbf{Signal (L1)} covers the acoustic rendering of a scene whose sources and content remain in place. Equalization changes spectral balance, and reverberation or panning changes the perceived space. \textbf{Entity (L2)} covers the sources that make up the scene and their identities. Adding ambience, removing a speaker, and isolating an instrument all change which components are audible. \textbf{Attribute (L3)} describes a property of a retained source. Changing a speaker's accent preserves the utterance and speaker identity; brightening an instrument changes its timbre while preserving the musical part.

\textbf{Content (L4)} denotes the linguistic or musical information carried by a source, including words, lyrics, and musical key. \textbf{Structure (L5)} denotes the temporal arrangement of retained material, including the order of dialogue turns or sound events and the tempo of a passage. The intended change determines the assignment: transposition alters musical content, while a tempo change alters the timing of the same notes.

\begin{figure}[tbp]
\centering
\includegraphics[width=.82\linewidth]{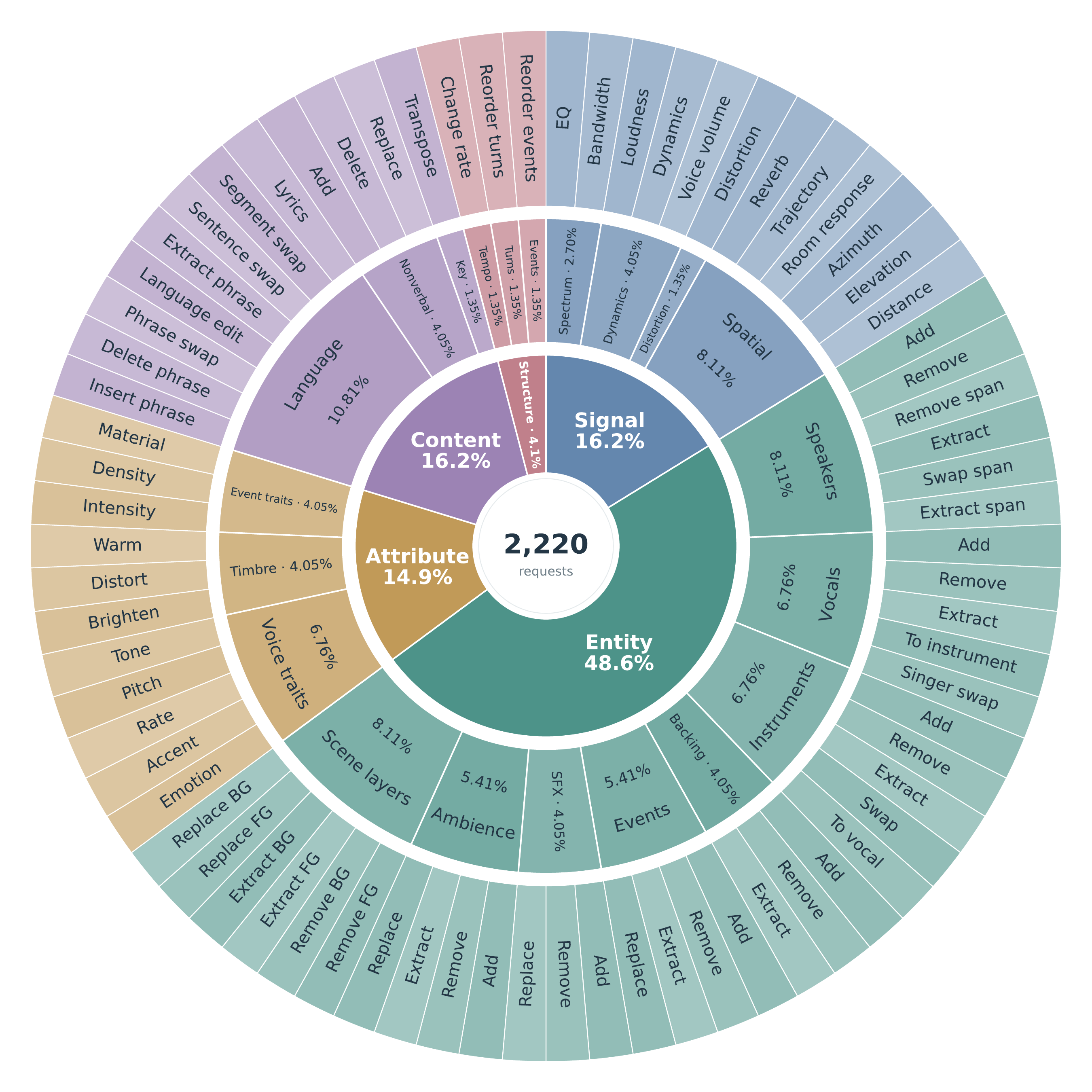}
\captionsetup{justification=raggedright,singlelinecheck=false}
\caption{Distribution by edit target. The inner ring gives the five target levels, the middle ring their object groups, and the outer ring the individual tasks. Sector area represents the share of the 2,220 requests. Each task contributes 30 requests.}
\label{fig:editbench_targets}
\end{figure}

\paragraph{Editing task families.}
A shared edit target can conceal differences in the skills an editor needs. Removing a speaker from dialogue and removing an instrument from a mix both change which entities are audible, but success on one task does not establish success on the other. Figure~\ref{fig:editbench_task_families} therefore groups the same 74 tasks by domain-specific capability. The eight families (E1--E8) allow us to compare performance within sound, speech, and music editing, while Figure~\ref{fig:editbench_targets} allows us to compare changes to entities, attributes, or structure across those domains.

\textbf{Sound and speech.} Sound event editing (E1) covers individual events, effects, ambience, and foreground or background layers. Speech content editing (E2) covers the composition of an utterance or conversation, from words and nonverbal cues to speakers and turns. Speech attribute editing (E3) covers accent, tone of delivery, speaking rate, vocal pitch, and level. Speech emotion editing (E4) isolates changes in expressed affect, allowing emotional control to be assessed separately from accent, rate, and pitch. Speech signal editing (E8) covers spectral, dynamic, and spatial processing, including bandwidth, reverberation, and source position.

\textbf{Music and singing.} Music attribute editing (E5) covers timbre, key, and tempo. These correspond to \emph{Attribute}, \emph{Content}, and \emph{Structure} in Figure~\ref{fig:editbench_targets}, yet all three require modifying a musical passage while retaining its constituent parts. Music stem editing (E6) acts on separable instrument, vocal, and accompaniment tracks. Singing and lyrics editing (E7) targets the sung performance, including the singer's identity, the words sung, and the conversion of an instrumental part into singing. Thus, isolating a vocal track belongs to E6, whereas replacing its lyrics belongs to E7.

\begin{figure}[!htb]
\centering
\includegraphics[width=\linewidth]{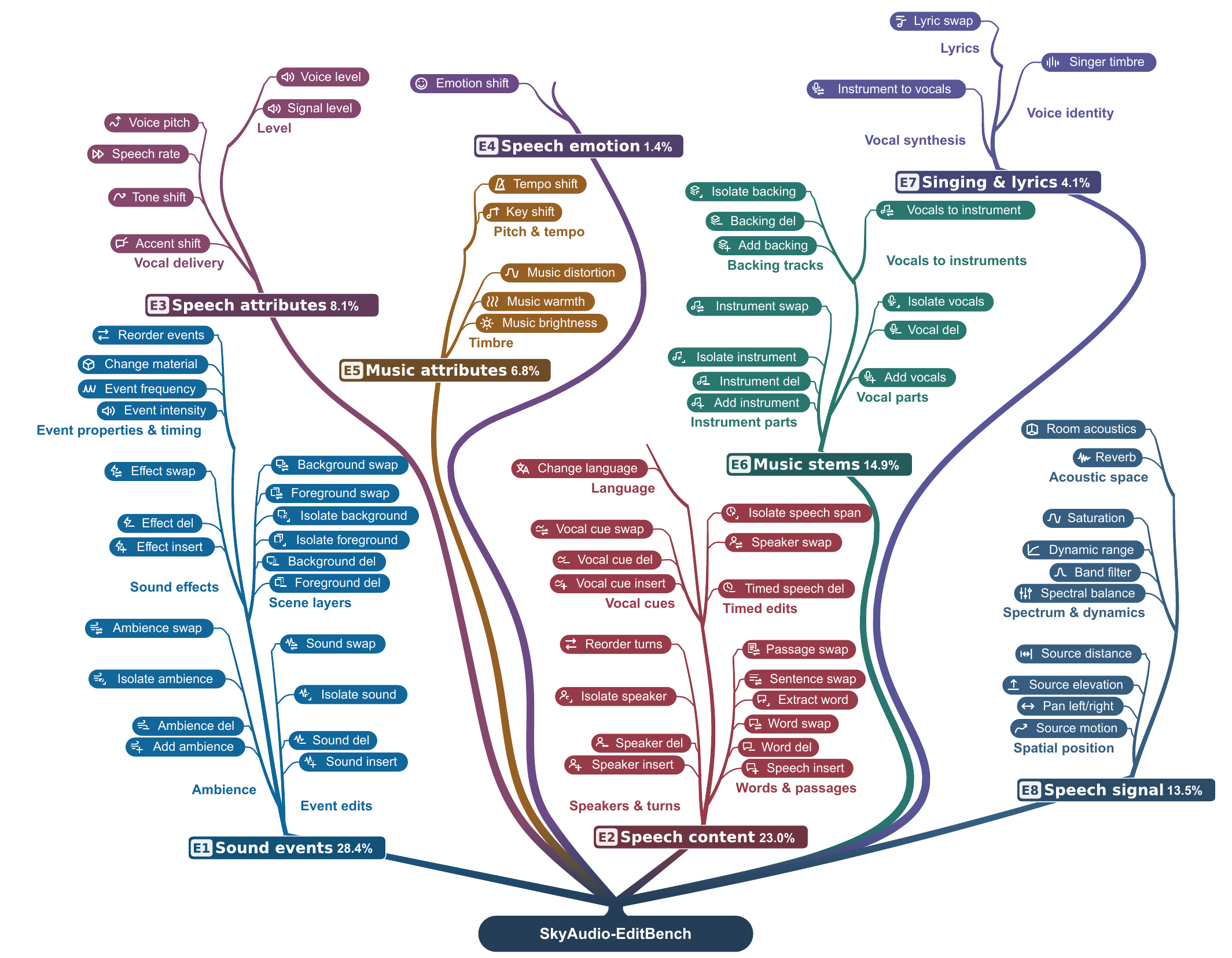}
\captionsetup{justification=raggedright,singlelinecheck=false}
\caption{Domain-specific editing families (E1--E8). Each leaf denotes one task; intermediate branches group related tasks within a family. Percentages on the family labels give the share of the 2,220 requests. Since each task contributes 30 requests, this is also the share of tasks.}
\label{fig:editbench_task_families}
\end{figure}

\subsubsection{SkyAudio-EditBench: Evaluation Results}
\label{sec:editbench_results}
\value{secnumdepth}=4\relax
\hypersetup{bookmarksdepth=4}
\makeatletter
\newcommand{\editbenchresultheading}{\@startsection{paragraph}{4}{\z@}%
  {-1.5ex \@plus -.5ex \@minus -.2ex}{.5ex \@plus .2ex}{\normalsize\bfseries\raggedright}}
\makeatother
\editbenchresultheading{Omni-Based Evaluation}
\label{sec:editbench_omni}

We compare SkyAudio-V1 with six baselines on the full set and with two additional editors on the subsets supported by their respective interfaces.

\textbf{Baselines.} The six full-set baselines were SAO-Instruct~\cite{ungersboeck2025saoinstruct}, SmartDJ~\cite{lan2026smartdj}, Ming-UniAudio-16B-A3B-Edit~\cite{yan2025minguniaudio}, MMEdit~\cite{tao2025mmedit}, Stable Audio 3 Medium~\cite{evans2026stableaudio3} and AuK Base. 

\textbf{Judging protocol.} Qwen3-Omni-30B-A3B-Instruct~\cite{qwen2025omnijudge} evaluates each request in three rounds. The judge listens separately to the edited recording and the source, then compares them against the instruction using task-specific acoustic measurements. It scores instruction following and preservation independently on a 0--5 scale. A request passes when both scores reach 4. 

\noindent\textbf{Overall results.} On the full evaluation set, SkyAudio-V1 passed 2,005 of 2,220 requests (90.32\%), followed by SAO-Instruct (1,662, 74.86\%) and Stable Audio 3 Medium (1,530, 68.92\%). Of the 563 requests on which SkyAudio-V1 and SAO-Instruct received different verdicts, 453 passed only for SkyAudio-V1 and 110 only for SAO-Instruct. The resulting lead is 15.45 percentage points. The gap is larger for instruction following (4.67 versus 3.95) than for preservation (4.82 versus 4.68). The starred rows in Table~\ref{tab:editbench_results} report subset evaluations that match the baseline inference requirements. On the same subsets, SkyAudio-V1 passed 534 of 570 requests evaluated with Step-Audio-EditX (93.68\%) and 95 of 117 evaluated with Audio-Omni (81.20\%).

\begin{table}[!tbp]
\centering\small
\captionsetup{justification=raggedright,singlelinecheck=false}
\caption{Model performance on SkyAudio-EditBench. Higher is better for each metric.}
\label{tab:editbench_results}
\begin{tabularx}{\linewidth}{@{}Lrrr@{}}\toprule
Model & Pass (\%) & Instruction following & Preservation \\ \midrule
Step-Audio-EditX$^{*}$ & \underline{80.53} & \underline{4.29} & \underline{4.75} \\
Audio-Omni$^{*}$ & 62.39 & 3.64 & 3.48 \\
\midrule
SAO-Instruct & 74.86 & 3.95 & 4.68 \\
Stable Audio 3 Medium & 68.92 & 3.72 & 4.09 \\
MMEdit & 62.30 & 3.39 & 3.82 \\
Ming & 62.25 & 3.39 & 3.83 \\
AuK Base & 61.04 & 3.37 & 3.98 \\
SmartDJ & 58.69 & 3.26 & 3.53 \\
\midrule
\evaloursrow\evalours{} & \textbf{90.32} & \textbf{4.67} & \textbf{4.82} \\ 
\bottomrule\end{tabularx}
\par{\raggedright\footnotesize
  \textsuperscript{*}Subset evaluation. On the matched requests.\par}
\end{table}

\noindent\textbf{Results by edit target and task family.} Both groupings cover the same 74 tasks and 2,220 evaluation requests. Figure~\ref{fig:editbench_target_heatmaps} pools tasks across domains by the change requested (Figure~\ref{fig:editbench_targets}). Figure~\ref{fig:editbench_family_heatmaps} groups them by the skills they require within each domain (Figure~\ref{fig:editbench_task_families}). The task breakdown gives the assignments and sample counts. Asterisks mark models evaluated on subsets: Step-Audio-EditX covers 570 requests across five families and Audio-Omni covers 117 sound-event requests. A dash marks a group outside a model's evaluation set.

SkyAudio-V1 leads the full-set models on all five edit targets. Its highest pass rate is on Content (353/360, 98.06\%), followed by Stable Audio 3 Medium on this target (283/360, 78.61\%). Entity accounts for the largest absolute difference from SAO-Instruct: 978 versus 777 passes among 1,080 requests. On Signal, the two models pass 311 and 295 of 360 requests, respectively.

\begin{figure}[!tbp]
\centering
\includegraphics[width=\linewidth]{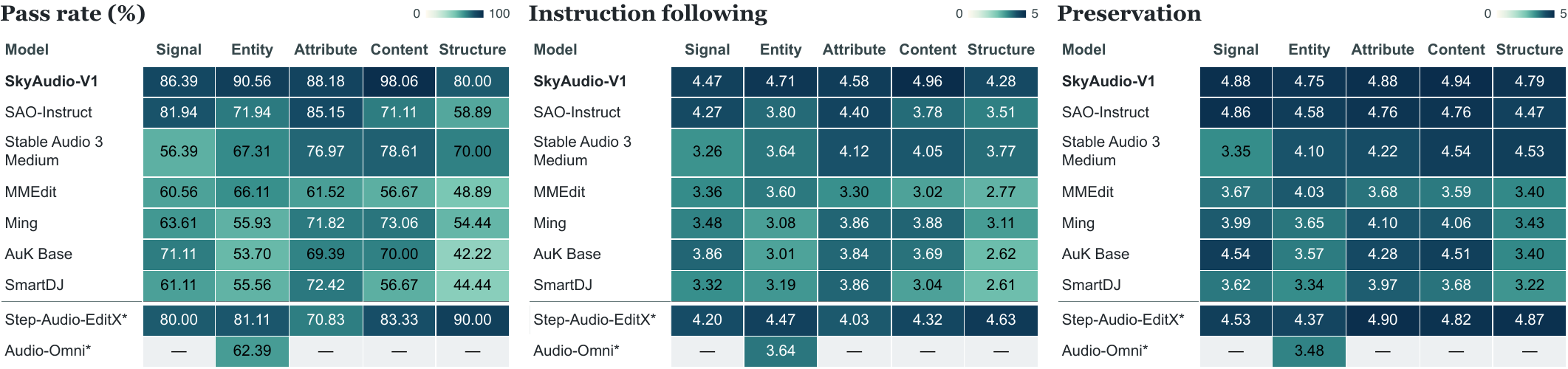}
\captionsetup{justification=raggedright,singlelinecheck=false}
\caption{Model performance by edit target.}
\label{fig:editbench_target_heatmaps}
\end{figure}

SkyAudio-V1 passes 291 of 330 Attribute requests and SAO-Instruct passes 281. Grouping by domain, the two models pass 162 and 148 of 180 speech-attribute requests, respectively, and 148 and 130 of 150 music-attribute requests. These family totals include operations assigned to other edit targets, including voice-level changes under Signal and music tempo changes under Structure.

SkyAudio-V1 has the highest full-set pass rate in seven of eight families. Speech content accounts for 138 of its 343 additional passes over SAO-Instruct (491 versus 353 of 510). Music stems contribute another 84 (310 versus 226 of 330). SAO-Instruct leads on speech emotion, passing 24 of 30 requests compared with 21 for SkyAudio-V1.

\begin{figure}[!tbp]
\centering
\includegraphics[width=\linewidth]{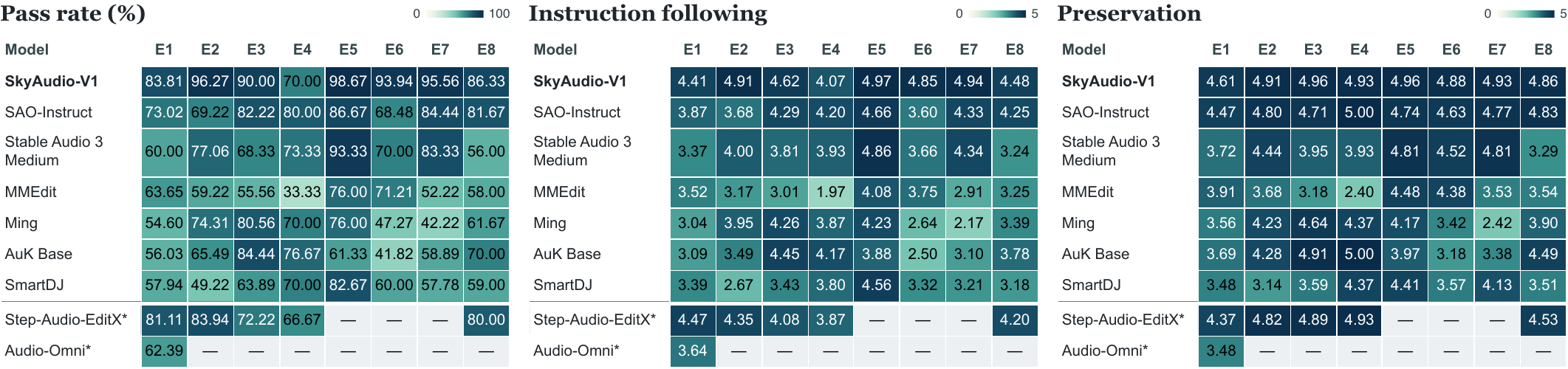}
\captionsetup{justification=raggedright,singlelinecheck=false}
\caption{Model performance by edit family. E1 Sound event \textperiodcentered{} E2 Speech content \textperiodcentered{} E3 Speech attribute \textperiodcentered{} E4 Speech emotion \textperiodcentered{} E5 Music attribute \textperiodcentered{} E6 Music stem \textperiodcentered{} E7 Singing and lyrics \textperiodcentered{} E8 Speech signal.}
\label{fig:editbench_family_heatmaps}
\end{figure}

On the 30 speech-emotion requests supported by Step-Audio-EditX, SkyAudio-V1 passes 21 and EditX passes 20. On the 117 short sound-event clips supported by Audio-Omni, SkyAudio-V1 passes 95 and Audio-Omni passes 73. These 117 clips form a subset of the 630 sound-event requests in the full evaluation.

\noindent\textbf{Task-level results.} Figures~\ref{fig:editbench_scatter_targets} and~\ref{fig:editbench_task_scatter} compare the same tasks against the same eight baselines. The first two panels use matched subsets for Step-Audio-EditX and Audio-Omni. The other six use all 74 evaluated tasks. Points above the diagonal favor SkyAudio-V1. When tasks share a pair of pass rates, circle area represents their number and colored sectors show their composition.

\begin{figure}[!tbp]
\centering\small
\captionsetup{justification=raggedright,singlelinecheck=false}
\includegraphics[width=\linewidth]{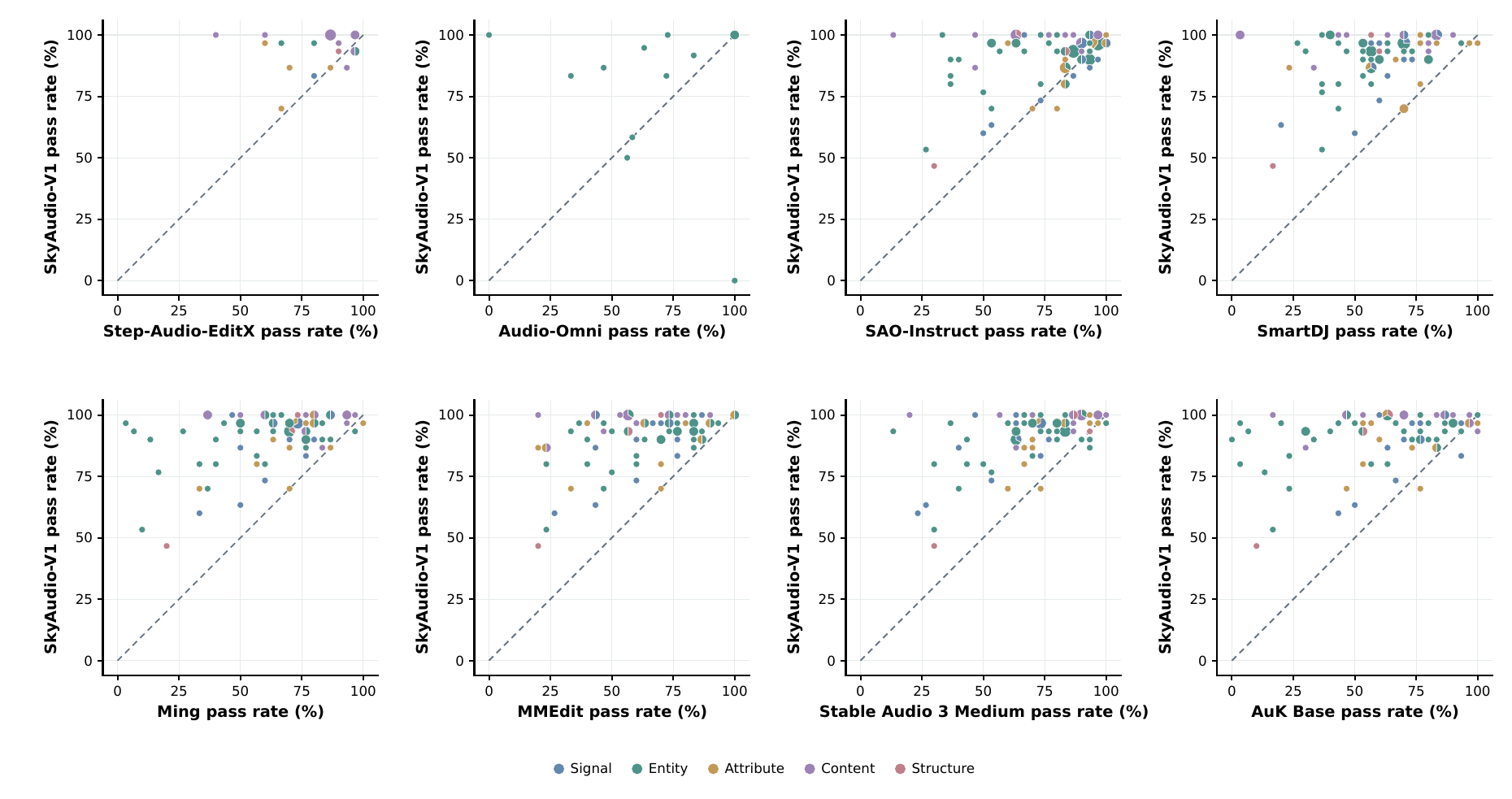}
\caption{Task pass rates by edit target. Colors follow the five edit targets in Figure~\ref{fig:editbench_targets}.}
\label{fig:editbench_scatter_targets}
\end{figure}

\textbf{Structure across task families.} SkyAudio-V1 passes 72 of 90 Structure requests, compared with 53 for SAO-Instruct. The 19 additional passes span all three tasks: 14 versus 9 of 30 for event reordering, 28 versus 25 for dialogue-turn reordering, and 30 versus 19 for music tempo change. Tempo change contributes the largest difference, followed by event reordering.

\begin{figure}[!tbp]
\centering\small
\captionsetup{justification=raggedright,singlelinecheck=false}
\includegraphics[width=\linewidth]{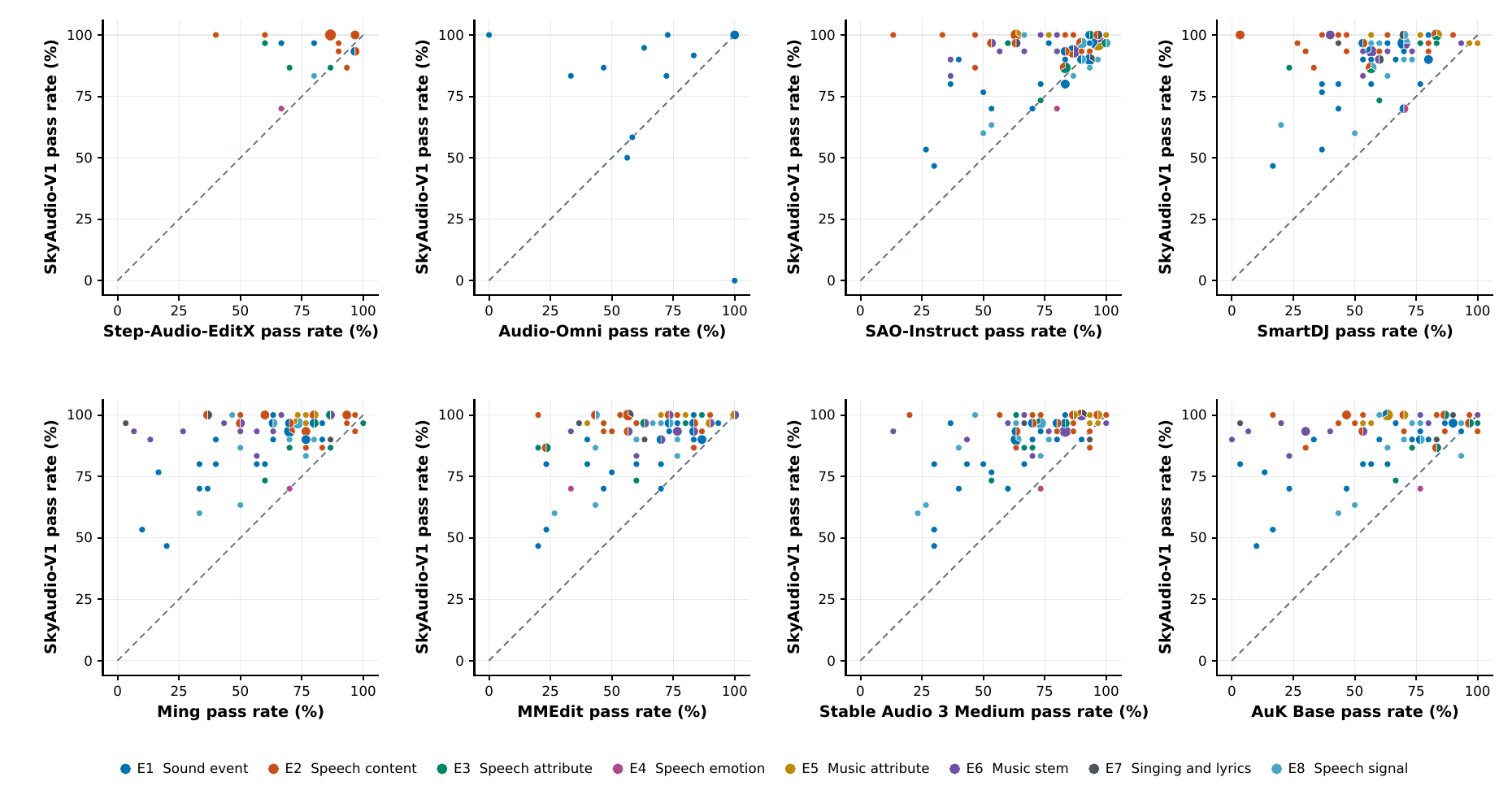}
\caption{Task pass rates by domain-specific task family (E1--E8), using the same axes and tasks as Figure~\ref{fig:editbench_scatter_targets}.}
\label{fig:editbench_task_scatter}
\end{figure}

\textbf{Full-set comparisons.} Across 74 tasks, SkyAudio-V1 leads SAO-Instruct on 52, ties on 11, and trails on 11. It passes 24 versus 11 of 30 background-extraction requests and 26 versus 14 of 30 sentence replacements. On speech-emotion edits, SAO-Instruct passes 24 of 30 requests and SkyAudio-V1 passes 21. SkyAudio-V1 leads SmartDJ and Ming on 70 tasks each, MMEdit on 71, and Stable Audio 3 Medium and AuK Base on 66 each.

\textbf{Adapted comparisons.} On the 570 matched inputs for Step-Audio-EditX, 97 requests pass only for SkyAudio-V1 and 22 only for EditX. SkyAudio-V1 leads on 15 of the 19 tasks, ties on one, and trails on three. The gap is large for phrase insertion (30 versus 12 of 30) and small for nonverbal-event insertion (29 versus 27 of 30). On the 12 Audio-Omni tasks, SkyAudio-V1 leads on seven, ties on three, and trails on two. Appendix~\ref{app:editbench_ranks} gives the rankings for each baseline and both Ming cohorts.

\FloatBarrier

\editbenchresultheading{Task-Specific Quantitative Evaluation}
\label{sec:editbench_quantitative}
The Omni pass rate measures how often an output satisfies both the editing instruction and the preservation criterion. Edits that pass can still differ in how closely they match a requested change. For example, all 30 of the music-tempo edits produced by SkyAudio-V1 passed, yet their mean relative error in beat period was 3.63\%. The pass rate captures the overall judgment of each edit, while the beat-period error measures how closely the spacing between beats follows the intended tempo. We therefore complement the listening evaluation with task-specific measures wherever the edit defines a measurable target, such as the words to be spoken, a pitch shift in semitones, or a change in level.

We evaluate SkyAudio-V1 on the same source-only requests as the listening evaluation. Of the 2,220 requests, 1,306 were selected for quantitative evaluation. Across 45 tasks, 1,301 of these requests yielded at least one valid score under the 17 metrics in Table~\ref{tab:editbench-quant-metrics}. Each model column summarizes its measurable outputs. For WER and CER, we divide total edit distance by the number of words or characters in the full reference transcripts. Acoustic scores are means over examples. Table~\ref{tab:editbench-quant-tasks} gives the task breakdown. 

\begin{table}[!tbp]
\centering\small
\captionsetup{justification=raggedright,singlelinecheck=false}
\caption{Task-specific quantitative results by metric. Arrows indicate the preferred direction.}
\label{tab:editbench-quant-metrics}
\setlength{\tabcolsep}{2.5pt}\resizebox{\linewidth}{!}{\begin{tabular}{@{}l*{8}{c}>{\columncolor{evalblue}}c@{}}\toprule
\textbf{Metric} & \textbf{Ming} & \textbf{\shortstack{SAO-\\Instruct}} & \textbf{\shortstack{Stable Audio\\3 Medium}} & \textbf{SmartDJ} & \textbf{MMEdit} & \textbf{\shortstack{Step-Audio-\\EditX}} & \textbf{\shortstack{Audio-\\Omni}} & \textbf{AuK Base} & \textbf{SkyAudio-V1} \\ \midrule
WER (full transcript) (\%) \(\downarrow\) & 68.99 & 78.44 & 120.29 & 84.23 & 89.37 & \underline{36.47} & \textemdash{} & 74.59 & \textbf{7.94} \\
CER (full transcript) (\%) \(\downarrow\) & 74.87 & 68.33 & 104.94 & 86.33 & 82.91 & \underline{35.11} & \textemdash{} & 67.85 & \textbf{10.19} \\
Relative duration error (\%) \(\downarrow\) & 19.32 & 27.43 & 24.27 & 27.63 & 24.53 & 21.37 & \textemdash{} & \underline{3.86} & \textbf{0.25} \\
Relative beat-period error (\%) \(\downarrow\) & 22.23 & \underline{21.59} & 24.21 & 21.68 & 27.75 & \textemdash{} & \textemdash{} & 25.28 & \textbf{3.63} \\
Framewise pitch error (st) \(\downarrow\) & 5.5728 & 5.3849 & \underline{3.9603} & 6.8734 & 5.4284 & \textemdash{} & \textemdash{} & 3.9983 & \textbf{0.5904} \\
Missed voiced frames (\%) \(\downarrow\) & 24.58 & 14.62 & 11.02 & 41.78 & 47.77 & \textemdash{} & \textemdash{} & \underline{9.99} & \textbf{9.59} \\
Relative amplitude error (\%) \(\downarrow\) & 77.53 & 74.36 & \underline{74.16} & 97.66 & 84.83 & \textemdash{} & \textemdash{} & 119.28 & \textbf{24.87} \\
Band-energy profile error (dB) \(\downarrow\) & 18.67 & \underline{6.56} & 10.42 & 12.48 & 10.01 & \textemdash{} & \textemdash{} & 8.75 & \textbf{4.26} \\
Passband/stopband ratio error (dB) \(\downarrow\) & 16.08 & 10.58 & \underline{10.54} & 18.63 & 11.81 & \textemdash{} & \textemdash{} & 14.46 & \textbf{2.15} \\
Short-time crest-factor error (dB) \(\downarrow\) & 2.64 & \underline{1.37} & 1.98 & 1.59 & 1.77 & \textemdash{} & \textemdash{} & 2.40 & \textbf{0.75} \\
Spectral centroid error (Hz) \(\downarrow\) & 3,142.18 & 2,576.48 & \underline{1,821.48} & 2,354.94 & 3,779.79 & \textemdash{} & \textemdash{} & 2,280.11 & \textbf{190.93} \\
Low-mid energy share error (dB) \(\downarrow\) & 7.71 & \underline{2.39} & 2.63 & 3.24 & 2.49 & \textemdash{} & \textemdash{} & 5.91 & \textbf{0.41} \\
Mid/outer-band ratio error (dB) \(\downarrow\) & 13.55 & \underline{10.77} & 13.71 & 16.52 & 14.63 & \textemdash{} & \textemdash{} & 11.52 & \textbf{1.27} \\
Normalized log-spectral distance (dB) \(\downarrow\) & 21.10 & 16.59 & \underline{16.32} & 18.80 & 19.37 & \textemdash{} & \textemdash{} & 18.23 & \textbf{9.01} \\
Reverberation decay-time error (s) \(\downarrow\) & 1.46 & 2.15 & 2.03 & \underline{1.44} & 1.69 & 2.67 & \textemdash{} & 2.89 & \textbf{0.15} \\
SI-SDR (dB) \(\uparrow\) & \ensuremath{-}41.23 & \underline{\ensuremath{-}6.93} & \ensuremath{-}16.02 & \ensuremath{-}18.02 & \ensuremath{-}8.72 & \ensuremath{-}48.69 & \ensuremath{-}38.64 & \ensuremath{-}29.20 & \textbf{2.59} \\
\bottomrule\end{tabular}}
\end{table}

\textbf{Transcript accuracy.} SkyAudio-V1 and SAO-Instruct were both scored on 250 word-level examples and 227 character-level examples. Their WERs were 7.94 versus 78.44\% and their CERs were 10.19 versus 68.33\%, respectively. These scores measure transcript agreement across the full dialogue, including the speech outside a local edit.

\textbf{Duration and beat timing.} On the 30 music-tempo edits, the relative duration errors of SkyAudio-V1 and SAO-Instruct were 0.04 versus 23.91\%. Their beat-period errors on the same tracks were 3.63 versus 21.59\%. SkyAudio-V1 was given an output duration at inference, so its duration error measures adherence to that constraint. For speech rate, the measurement follows the edited utterance from its first word to its last. Both endpoints could be aligned for 22 shared examples, giving duration errors of 0.36 versus 32.22\%.

\textbf{Pitch, voicing, and level.} For SkyAudio-V1, mean pitch error was 0.3926 semitones on 30 speech edits and 0.7883 on 30 musical transpositions. For the speech edits, 9.59\% of source-voiced frames had no detected output pitch. The two measures distinguish pitch deviations on voiced frames from loss of voicing. Amplitude control also varied by task. SkyAudio-V1 had 30.01\% relative error on 30 speech gain edits and 18.44\% on 24 signal-level edits.

\textbf{Spectral balance, filtering, and dynamics.} On the 24 spectral-balance edits, the mean deviation from the target band-energy profile was 4.26 versus 6.56 dB for SkyAudio-V1 and SAO-Instruct. The difference was larger on the 21 filter edits, where passband-to-stopband ratios differed from the target by 2.15 versus 10.58 dB. On 30 dynamics edits, short-time crest-factor errors were 0.75 versus 1.37 dB. This last measure captures changes in peak level relative to local signal energy.

\textbf{Timbre and saturation.} On 30 music-brightness edits, the mean displacement of the spectral centroid from the target was 190.93 versus 2,576.48 Hz for SkyAudio-V1 and SAO-Instruct. On the warmth and music-distortion tasks, the requested changes were measured through energy ratios in different frequency bands. Errors were 0.41 versus 2.39 dB for warmth and 1.27 versus 10.77 dB for distortion (30 examples each). For the 22 saturation edits, the broader log-spectral distance was 9.01 versus 16.59 dB.

\textbf{Reverberation and echo.} Decay time was measurable on 14 SkyAudio-V1 outputs. On the eight examples also measurable for SAO-Instruct, decay-time errors were 0.14 versus 2.15 s. Echo delay is a narrower diagnostic. The detector returned 375 ms for all three SkyAudio-V1 outputs and no usable delay for any baseline. Its dependence on waveform alignment precludes a model ranking on this row.

\textbf{Extraction and removal.} On 450 shared extraction and removal examples, SI-SDR averaged 2.59 versus \ensuremath{-}6.93 dB for SkyAudio-V1 and SAO-Instruct. On the 30 foreground-extraction examples, the corresponding means were 9.00 versus 1.26 dB. SI-SDR is computed after fitting a single gain. Timing shifts and changes to the retained sound can both lower the score.

\endgroup

\section{Conclusion}

We presented \textbf{SkyAudio-V1}, a unified model for full-scene audio
understanding, generation, and editing across speech, music,
environmental sounds, and their mixtures. SkyAudio-V1 combines a
task-aware continuous audio tokenizer with a Transfusion-based
Mixture-of-Transformers backbone. Tokenizer training integrates acoustic
reconstruction, multitask language supervision, and auxiliary flow
matching, while a staged training curriculum combines understanding,
text-conditioned generation, and audio-conditioned generation and
editing. The framework supports multilingual speech, variable-duration
audio generation, and both single- and multi-audio editing.

Evaluations show strong speech intelligibility and speaker similarity
on selected synthesis benchmarks, together with gains in instruction
following and content preservation on several editing evaluations.
We also introduced \textbf{SkyAudio-EditBench}, comprising 2,220 requests
across 74 editing tasks. Across the full benchmark, SkyAudio-V1 achieves a
90.32\% pass rate under model-based evaluation. Performance remains
uneven across capabilities, with challenges in spoken interaction,
lyric accuracy, and reliable execution of complex edits. Future work
will strengthen these capabilities, validate the contributions of the
tokenizer objectives, and extend quantitative and human evaluation of
reference-guided and long-form editing.

\section{Contributors}
We gratefully acknowledge all contributors for their dedicated efforts.
The following lists recognize participants by their primary contribution roles:

\medskip
\noindent\textbullet\enspace
\textbf{Team Leaders:}
Guibin Chen$^\dagger$ (guibin.chen@kunlun-inc.com),
Xiaoguang Xuan$^\dagger$ (xiaoguang.xuan@kunlun-inc.com)

\medskip
\noindent\textbullet\enspace
\textbf{Contributors:}
Hongwen Sun$^\dagger$, Chengfang Luo$^\dagger$,
Zheng Chen$^\dagger$, Baoxuan Gu$^\dagger$,
Zhengcong Fei$^\dagger$, Hao Zhang, Yiyong Xiao,
Jiacheng Xu, Sheng Chen, Chaojie Wang, Dongai Liu,
Zhiheng Xu, Yuzhe Jin, Yao Peng, Jiangping Yang, Xinghui Li, Mingshan Chang, Yiming Wang, Xiansong Lai, Shiwen Tu, Tuanhui Li, Jingchen Wu, Fenghao Zhu, Peiqi Jiao, Youqiang Zhang, Peng Zhao, Chaofeng Ao, Yuhao Feng, Max W. Y. Lam, Chien-Hung Liu,
Qisheng Lin, Shuai Yuan, Minwei Gu, Yahui Zhou

$^\dagger$ Indicates equally contributing authors.


\newpage
\printbibliography

\newpage

\appendix
\section{Supported Languages and Chinese Dialects}
\label{app:language_coverage}

SkyAudio-V1 supports speech generation in over 400 languages and
26 Chinese dialects. Table~\ref{tab:supported_languages} lists the
supported languages and language varieties, and
Table~\ref{tab:supported_dialects} lists the supported Chinese dialects
and regional varieties. Entries are ordered alphabetically by their
English names, with regional designations retained for Chinese dialects.

\begingroup
\small
\setlength{\tabcolsep}{4pt}
\renewcommand{\arraystretch}{1.12}
\setlength{\LTleft}{0pt}
\setlength{\LTright}{0pt}
\begin{longtable}{@{}>{\raggedright\arraybackslash}p{0.07\linewidth}>{\raggedright\arraybackslash}p{0.90\linewidth}@{}}
\caption{Languages and language varieties supported by SkyAudio-V1 for speech generation.}
\label{tab:supported_languages}\\
\toprule
Initial & Languages \\
\midrule
\endfirsthead
\multicolumn{2}{@{}l}{\tablename~\thetable\ (continued)}\\
\toprule
Initial & Languages \\
\midrule
\endhead
\bottomrule
\endfoot
\textbf{A} &
Abadi;
Abkhaz;
Abron;
Abua;
Afade;
Afrikaans;
Agwagwune;
Akebu;
Alago;
Albanian;
Algerian Arabic;
Algerian Saharan Arabic;
Ambonese Malay;
Amharic;
Anaang;
Angika;
Antankarana Malagasy;
Arabic;
Arb\"{e}resh Albanian;
Armenian;
Ashe;
Askopan;
Assamese;
Asturian;
Awak;
Ayacucho Quechua;
Azerbaijani. \\
\textbf{B} &
Bacama;
Bade;
Bagirmi Fulfulde;
Bago-Kusuntu;
Baharna Arabic;
Balanta-Ganja;
Bangwinji;
Banjar;
Bara Malagasy;
Barok;
Basaa;
Bashkir;
Basque;
Batak Mandailing;
Bayot;
Belarusian;
Bengali;
Betawi;
Bhili;
Bhojpuri;
Bilur;
Bima;
Bodo;
Boghom;
Bokyi;
Bomu;
Bondei;
Borgu Fulfulde;
Bosnian;
Brahui;
Braj;
Breton;
Buduma;
Buginese;
Bukharian;
Bulgarian;
Bundeli;
Bura-Pabir;
Burak;
Burmese. \\
\textbf{C} &
Cacaloxtepec Mixtec;
Cakfem-Mushere;
Campidanese Sardinian;
Cantonese;
Catalan;
Cen;
Central Marghi;
Central Nahuatl;
Central Pame;
Central Pashto;
Central-Eastern Niger Fulfulde;
Chadian Arabic;
Chichicapan Zapotec;
Chiga;
Chimalapa Zoque;
Chimborazo Highland Quichua;
Chinese;
Chitwania Tharu;
Chuvash;
Cibak;
Coastal Konjo;
Croatian;
Cross River Mbembe;
Cuyamecalco Mixtec;
Czech. \\
\textbf{D} &
Dadiya;
Danish;
Dazaga;
Deccani;
Degema;
Dera;
Dghwede;
Dhivehi;
Dhofari Arabic;
Dijim-Bwilim;
Dogri;
Doteli;
Dutch;
Duya;
Dyula. \\
\textbf{E} &
Eastern Bolivian Guarani;
Eastern Egyptian Bedawi Arabic;
Eastern Krahn;
Eastern Mari;
Eastern Yiddish;
Eggon;
Egyptian Arabic;
Ejagham;
Eleme;
Eloyi;
Embu;
English;
Erzya;
Esan;
Esperanto;
Estonian;
Extremaduran. \\
\textbf{F} &
Fante;
Farefare;
Faroese;
Filipino;
Filomena Mata-Coahuitl\'{a}n Totonac;
Finnish;
Fipa;
French;
Futa Jallon Pular. \\
\textbf{G} &
Galician;
Gambian Wolof;
Garhwali;
Gbagyi;
Gbari;
Geji;
Georgian;
German;
Geser-Gorom;
Gheg Albanian;
Glavda;
Goan Konkani;
Goemai;
Gola;
Greek;
Guarani;
Guduf-Gava;
Guerrero Amuzgo;
G\"{u}il\'{a} Zapotec;
Gujarati;
Gulf Arabic;
Gusii;
Gusilay;
Gweno. \\
\textbf{H} &
Hadothi;
Hahon;
Haitian Creole;
Hakha Chin;
Hak\"{o};
Halia;
Hausa;
Hawaiian;
Hebrew;
Herero;
Highland Konjo;
Hijazi Arabic;
Hindi;
Huaxcaleca Nahuatl;
Huba;
Huitepec Mixtec;
Hula;
Hungarian;
Hunjara-Kaina Ke;
Hwana. \\
\textbf{I} &
Icelandic;
Idakho-Isukha-Tiriki;
Idoma;
Igbo;
Igo;
Ikposo;
Ikwerre;
Indonesian;
Interlingua;
Irish;
Isekiri;
Isoko;
Italian;
Ito;
Itza';
Ixtayutla Mixtec;
Izon. \\
\textbf{J} &
Jambi Malay;
Japanese;
Jaunsari;
Javanese;
Jiba;
Jju;
Judeo-Moroccan Arabic;
Juxtlahuaca Mixtec. \\
\textbf{K} &
Kabras;
Kabyle;
Kachi Koli;
Kairak;
Kalabari;
Kalenjin;
Kamo;
Kanauji;
Kanembu;
Kannada;
Karekare;
Kashmiri;
Kathoriya Tharu;
Kazakh;
Keiyo;
Khana;
Khmer;
Kinga;
Kinnauri;
Kinyarwanda;
Kirya-Konzel;
Kochila Tharu;
Kohumono;
Kokborok;
Kol;
Koma;
Konkani;
Konzo;
Korean;
Korwa;
Kota;
Kuanua;
Kui;
Kulung;
Kuot;
Kurmanji Kurdish;
Kushi;
Kwambi;
Kwanyama;
Kyrgyz. \\
\textbf{L} &
Lala-Roba;
Lamang;
Lao;
Larike-Wakasihu;
Latgalian;
Latin;
Latvian;
Levantine Arabic;
Liana-Seti;
Liberian English;
Liberian Kpelle;
Libyan Arabic;
Ligurian;
Lijili;
Lithuanian;
Logooli;
Logudorese Sardinian;
Loloda;
Longuda;
Loxicha Zapotec;
Luganda;
Luo;
Luxembourgish. \\
\textbf{M} &
Maasina Fulfulde;
Maba;
Macedonian;
Mafa;
Maithili;
Malay;
Malayalam;
Mali;
Malinaltepec Me'phaa;
Maltese;
Mandara;
Mandjak;
Manggarai;
Mansoanka;
Maori;
Marathi;
Maria;
Masikoro Malagasy;
Mauritian Creole;
Mazaltepec Zapotec;
Mazatl\'{a}n Mazatec;
Mazatl\'{a}n Mixe;
Mbe;
Mekeo;
Meru;
Mesopotamian Arabic;
Mewari;
Min Nan Chinese;
Mitlatongo Mixtec;
Miya;
Mizo;
Moksha;
Mom Jango;
Mongolian;
Montenegrin;
Moroccan Arabic;
Motu;
Musi. \\
\textbf{N} &
Naba;
Najdi Arabic;
Nalik;
Ndonga;
Neapolitan;
Nepali;
Ngamo;
Ngas;
Ngizim;
Nigerian Basa;
Nigerian Fulfulde;
Nimadi;
Nobiin;
North Mesopotamian Arabic;
North Moluccan Malay;
Northern Betsimisaraka Malagasy;
Northern Hindko;
Northern Pame;
Northern Pashto;
Northern Sotho;
Northern Uzbek;
Norwegian;
Norwegian Nynorsk;
Notsi;
Nyankpa;
Nzanyi. \\
\textbf{O} &
Occitan;
Od;
Odia;
Odual;
Omani Arabic;
\"{O}mie;
Orma;
Oromo;
Ossetian. \\
\textbf{P} &
Pahari-Potwari;
Papuan Malay;
Pashto;
Pero;
Persian;
Petats;
Piedmontese;
Piya-Kwonci;
Plateau Malagasy;
P\"{o}koot;
Polish;
Poqomam;
Portuguese;
Pulaar;
Punjabi. \\
\textbf{Q} &
Qaqet;
Quiotepec Chinantec. \\
\textbf{R} &
Rana Tharu;
Rangi;
Rapoisi;
Ratahan;
Ray\'{o}n Zoque;
Romanian;
Romansh;
Rombo;
Rotokas;
Russian. \\
\textbf{S} &
Sacapulteco;
Saidi Arabic;
Sakalava Malagasy;
Saleman;
Samba Daka;
Samba Leko;
Samoan;
San Felipe Otlaltepec Popoloca;
San Francisco del Mar Huave;
San Juan Atzingo Popoloca;
San Mart\'{i}n Itunyoso Triqui;
San Miguel El Grande Mixtec;
Santa Catarina Albarradas Zapotec;
Santali;
Saposa;
Saraiki;
Sardinian;
Saya;
Serbian;
Seychellois Creole;
Shona;
Siar-Lak;
Sibe;
Sicilian;
Sikkimese;
Sinaugoro;
Sinhala;
Sinicahua Mixtec;
Sipakapense;
Siwai;
Slovak;
Slovenian;
Solos;
Soninke;
Sorani Kurdish;
South Marghi;
South Ndebele;
Southeastern Nochixtl\'{a}n Mixtec;
Southern Betsimisaraka Malagasy;
Southern Pashto;
Southern Sotho;
Soyaltepec Mazatec;
Spanish;
Standard Moroccan Tamazight;
Sudanese Arabic;
Sulka;
Sundanese;
Swahili;
Swati;
Swedish. \\
\textbf{T} &
Tae';
Tagalog;
Tahaggart Tamahaq;
Taita;
Tamil;
Tandroy-Mahafaly Malagasy;
Tangale;
Tanosy Malagasy;
Tarok;
Tatar;
Tedaga;
Telugu;
Teop;
Tepinapa Chinantec;
Tera;
Terei;
Termanu;
Tesaka Malagasy;
Tetelcingo Nahuatl;
Thai;
Tida\'{a} Mixtec;
Tidore;
Tigak;
Tigre;
Tigrinya;
Tilquiapan Zapotec;
Tinputz;
Tlacoapa Me'phaa;
Tlacoatzintepec Chinantec;
Toki Pona;
Tomoip;
Tondano;
Tonsea;
Tooro;
Torau;
Tsimihety Malagasy;
Tsonga;
Tsotso;
Tswana;
Tugen;
Tula;
Tulu;
Tungag;
Tunisian Arabic;
Turkana;
Turkish;
Turkmen;
Tututepec Mixtec;
Twi. \\
\textbf{U} &
Ubaghara;
Ukrainian;
Upper Sorbian;
Urdu;
Uyghur;
Uzbek. \\
\textbf{V} &
Vai;
Venda;
Vietnamese;
V\~{o}ro;
Votic. \\
\textbf{W} &
Waci Gbe;
Wadiyara Koli;
Waja;
Wanga;
Wapan;
Warji;
Welsh;
Wemale;
West Frisian;
Western Juxtlahuaca Mixtec;
Western Maninkakan;
Western Mari;
Western Niger Fulfulde;
Western Punjabi. \\
\textbf{X} &
Xanagu\'{i}a Zapotec;
Xhosa. \\
\textbf{Y} &
Yace;
Yakut;
Yalahatan;
Yekhee;
Yiddish;
Yoruba;
Yutanduchi Mixtec. \\
\textbf{Z} &
Zacatl\'{a}n-Ahuacatl\'{a}n-Tepetzintla Nahuatl;
Zarma;
Zazaki;
Zulu. \\
\end{longtable}
\endgroup

\begin{table}[tbp]
\centering
\small
\renewcommand{\arraystretch}{1.12}
\caption{Chinese dialects and regional varieties supported by SkyAudio-V1 for speech generation.}
\label{tab:supported_dialects}
\begin{tabularx}{\linewidth}{@{}>{\raggedright\arraybackslash}X>{\raggedright\arraybackslash}X@{}}
\toprule
\multicolumn{2}{@{}l}{Chinese dialects and regional varieties}\\
\midrule
Anhui dialect & Ningxia dialect \\
Beijing dialect & Northeastern Mandarin \\
Cantonese & Shaanxi dialect \\
Gansu dialect & Shandong dialect \\
Guiliu Mandarin (Guangxi) & Shanghainese \\
Guizhou dialect & Shanxi dialect \\
Hakka & Shaoxing dialect \\
Hebei dialect & Sichuanese \\
Henan dialect & Southern Min (Minnan) \\
Hubei dialect & Suzhou--Wuxi--Changzhou Wu \\
Hunan dialect & Tianjin dialect \\
Jiangsu Jianghuai Mandarin & Yunnan dialect \\
Jiangxi dialect & Zhejiang Wu (unspecified) \\
\bottomrule
\end{tabularx}
\end{table}
\FloatBarrier

\section{Additional Evaluation Details}
\subsection{OpenTTS Prompt Templates}
\label{app:opentts_prompts}

The following model-specific prompt templates are used for SkyAudio-V1
in our OpenTTS evaluations. Here, \texttt{\{spoken\_language\}} denotes
the language of the target utterance, \texttt{\{target\_text\}} is the
text to be synthesized, and \texttt{\{duration:.1f\}} specifies the
output duration in seconds, formatted to one decimal place. For voice
cloning, \texttt{<|ref\_audio\_0|>} denotes the speaker reference recording.

\begin{tcolorbox}[
    breakable,
    title={SkyAudio-V1 text-only synthesis},
    fonttitle=\bfseries,
    fontupper=\small\ttfamily,
    colback=black!2,
    colframe=black!40,
    colbacktitle=black!8,
    coltitle=black
]
\begin{CJK*}{UTF8}{gbsn}
\raggedright
\noindent
scene:朗读. The recording is clear and of good quality, with a quiet background.
\par\noindent
Speaker 1 (\{spoken\_language\}) speaks at a moderate pace in a calm and natural tone, saying, "\{target\_text\}". 
\par
\end{CJK*}
\end{tcolorbox}

\begin{tcolorbox}[
    breakable,
    title={SkyAudio-V1 voice cloning},
    fonttitle=\bfseries,
    fontupper=\small\ttfamily,
    colback=black!2,
    colframe=black!40,
    colbacktitle=black!8,
    coltitle=black
]
\begin{CJK*}{UTF8}{gbsn}
\raggedright
\noindent
scene:朗读. The recording is clear and of good quality, with a quiet background.
\par\noindent
Speaker 1 refers to <|ref\_audio\_0|>.
\par\noindent
Speaker 1 (\{spoken\_language\}) speaks at a moderate pace in a calm and natural tone, saying, "\{target\_text\}". 
\par
\end{CJK*}
\end{tcolorbox}

\begingroup
\raggedbottom
\captionsetup[table]{justification=raggedright,singlelinecheck=false}
\subsection{Additional Audio Generation Evaluation}
\label{app:eval_generation}

\paragraph{Dialect synthesis.}
WSYue-TTS-eval assesses zero-shot Cantonese synthesis on 1,000 Base items and 310 Coverage items. Coverage spans conversation, news and poetry, with prompts chosen to test characters with multiple readings, tone changes, Cantonese--English code-switching, proper names and numbers. Coverage supplies the target text needed for transcription scoring even though target ground-truth audio is unavailable. The comparison includes Llasa~\cite{t2aar250204128} and CosyVoice 2~\cite{t2aar241210117} with their Cantonese adaptations, as well as Step-Audio-TTS~\cite{t2aar250211946}.

We transcribe with U2pp-Conformer-Yue~\cite{t2aar210605642} and normalize both texts using Unicode NFKC, conversion to simplified characters, lowercasing and punctuation removal. Mixed error rate (MER) measures transcription edits in mixed-language text and pools them by reference length. We report MER as a percentage and voice similarity as the cosine between WeSpeaker ResNet34-LM~\cite{t2awespeaker} embeddings of the generated and conditioning audio. In the WSYue-TTS-eval comparison (Table~\ref{tab:t2a-yue}), a superscript marks published SIM scores for which the verification weights are unspecified.

\begin{table}[!tbp]
\centering\small
\setlength{\tabcolsep}{4pt}
\caption{Cantonese synthesis on WSYue-TTS-eval.}
\label{tab:t2a-yue}
\begin{tabularx}{\linewidth}{@{}Lrrrr@{}}
\toprule
 & \multicolumn{2}{c}{Base} & \multicolumn{2}{c}{Coverage} \\
\cmidrule(lr){2-3}\cmidrule(lr){4-5}
Model & MER (\%) \(\downarrow\) & SIM \(\uparrow\) & MER (\%) \(\downarrow\) & SIM \(\uparrow\) \\
\midrule
Edge-\allowbreak{}TTS (fixed voice) & 8.30 & \evalmissing{} & 9.27 & \evalmissing{} \\
Llasa-\allowbreak{}1B & 53.31 & 0.73 & 43.68 & 0.75 \\
Step-\allowbreak{}Audio-\allowbreak{}TTS-\allowbreak{}3B & 27.79 & 0.76 & 24.25 & \underline{0.78} \\
CosyVoice2 & 14.38 & \underline{0.81} & 13.74 & \textbf{0.83} \\
Llasa-\allowbreak{}1B-\allowbreak{}Yue & 10.89 & 0.76 & 12.78 & 0.77 \\
CosyVoice2-\allowbreak{}Yue & 10.33 & \textbf{0.82} & 9.49 & \textbf{0.83} \\
CosyVoice3\textsuperscript{c} & 8.36 & 0.61 & 8.95 & 0.66 \\
Ming-\allowbreak{}omni-\allowbreak{}tts-\allowbreak{}16.8B-\allowbreak{}A3B\textsuperscript{c} & \underline{6.47} & 0.62 & \underline{7.87} & 0.67 \\
\midrule
\evaloursrow\evalours{} & \textbf{5.20} & 0.55 & \textbf{4.34} & 0.60 \\
\bottomrule
\end{tabularx}
\end{table}

WSC-Eval-TTS evaluates Sichuanese speech in an easy split of 1,000 items and a hard split of 200. The hard split contains longer sentences and more dialect-specific vocabulary. The published rows retain the authors' original splits. The Sichuanese comparison includes adapted CosyVoice 2 systems and Ming-Flash-Omni~\cite{t2aar251024821}.

We transcribe the generated audio with FireRedASR-AED-L~\cite{t2aar250114350} and compare it with the target after Unicode NFKC normalization, conversion to simplified characters, lowercasing and removal of punctuation and spaces. CER pools character edits by reference length and is expressed as a percentage. SIM measures the cosine similarity of WavLM-large speaker embeddings. The source paper specifies the recognizer and speaker model families but leaves their exact decoding settings and speaker-verification weights unspecified.
\begin{table}[!tbp]
\centering\small
\setlength{\tabcolsep}{4pt}
\caption{Sichuanese synthesis on WSC-Eval-TTS.}
\label{tab:t2a-chuan}
\begin{tabularx}{\linewidth}{@{}Lrrrr@{}}
\toprule
 & \multicolumn{2}{c}{Easy} & \multicolumn{2}{c}{Hard} \\
\cmidrule(lr){2-3}\cmidrule(lr){4-5}
Model & CER (\%) \(\downarrow\) & SIM \(\uparrow\) & CER (\%) \(\downarrow\) & SIM \(\uparrow\) \\
\midrule
Qwen-\allowbreak{}TTS (API) & 4.13 & \evalmissing{} & 7.35 & \evalmissing{} \\
Step-\allowbreak{}Audio-\allowbreak{}TTS-\allowbreak{}3B & 10.83 & 0.68 & 12.52 & 0.55 \\
CosyVoice2 & 7.14 & 0.70 & 9.06 & 0.60 \\
CosyVoice2-\allowbreak{}WSC & 4.28 & \underline{0.73} & 8.78 & 0.63 \\
CosyVoice2-\allowbreak{}WSC-\allowbreak{}SFT & 4.08 & \textbf{0.79} & 7.22 & 0.68 \\
CosyVoice3 & 3.17 & 0.70 & 4.07 & \underline{0.72} \\
Ming-\allowbreak{}Flash-\allowbreak{}Omni & \textbf{2.25} & 0.70 & \textbf{3.18} & \underline{0.72} \\
Ming-\allowbreak{}omni-\allowbreak{}tts-\allowbreak{}16.8B-\allowbreak{}A3B & 2.35 & \underline{0.73} & \underline{3.19} & \textbf{0.75} \\
\midrule
\evaloursrow\evalours{} & \underline{2.28} & 0.69 & 3.97 & 0.71 \\
\bottomrule
\end{tabularx}
\end{table}

\paragraph{OpenTTS multilingual and Persian synthesis.}
The MiniMax track draws 100 items per language from a 24-language benchmark. The leaderboard reports ASR error for 23 languages because Ukrainian is outside the scoring coverage. The average combines each scored language's WER or CER, including CER for Thai. The voice-cloning columns also report mean speaker similarity for the reference-conditioned outputs.

\begin{table}[!tbp]
\centering\small
\setlength{\tabcolsep}{4pt}
\caption{Text-only synthesis and voice cloning on OpenTTS MiniMax.}
\label{tab:t2a-minimax}
\begin{tabularx}{\linewidth}{@{}Lrrr@{}}
\toprule
 & \multicolumn{1}{c}{Text-only synthesis} & \multicolumn{2}{c}{Voice cloning} \\
\cmidrule(lr){2-2}\cmidrule(lr){3-4}
Model & \makecell[r]{Avg. error\\(\%) \(\downarrow\)} & \makecell[r]{Avg. error\\(\%) \(\downarrow\)} & \makecell[r]{WavLM\\SIM \(\uparrow\)} \\
\midrule
OmniVoice & \underline{2.96} & \underline{3.15} & \underline{82.21} \\
\midrule
\evaloursrow\evalours{} & \textbf{2.70} & \textbf{2.99} & \textbf{85.23} \\
\bottomrule
\end{tabularx}
\end{table}

Neyshekar evaluates Persian synthesis on a predefined test split of 2,098 items. The text-only result is Persian CER, so it can be read directly as transcription error in a single language. The cloning result adds WavLM speaker similarity to show how accurately the generated voice follows the reference.
\begin{table}[!tbp]
\centering\small
\setlength{\tabcolsep}{4pt}
\caption{Text-only synthesis and voice cloning on OpenTTS Neyshekar.}
\label{tab:t2a-neyshekar}
\begin{tabularx}{\linewidth}{@{}Lrrr@{}}
\toprule
 & \multicolumn{1}{c}{Text-only synthesis} & \multicolumn{2}{c}{Voice cloning} \\
\cmidrule(lr){2-2}\cmidrule(lr){3-4}
Model & CER (\%) \(\downarrow\) & CER (\%) \(\downarrow\) & \makecell[r]{WavLM\\SIM \(\uparrow\)} \\
\midrule
OmniVoice & \underline{6.95} & \underline{8.18} & \underline{68.45} \\
Fish Audio Drama 3 & 8.88 & 10.63 & 60.38 \\
MOSS-\allowbreak{}TTS & 9.27 & 12.32 & 65.57 \\
Fish Audio S2-\allowbreak{}Pro & 9.40 & 12.71 & 63.52 \\
SeamlessM4T v2 Large & 12.22 & \evalmissing{} & \evalmissing{} \\
Cilla Lite & 12.42 & \evalmissing{} & \evalmissing{} \\
Cilla Mini & 13.26 & \evalmissing{} & \evalmissing{} \\
Higgs TTS 3 (4B) & 17.08 & 9.78 & 66.11 \\
\midrule
\evaloursrow\evalours{} & \textbf{4.01} & \textbf{5.08} & \textbf{76.08} \\
\bottomrule
\end{tabularx}
\end{table}

\paragraph{Song aesthetics.}
HeartBeats provides 80 song prompts with section-marked lyrics and style tags. It contains 30 English songs, 20 Mandarin songs and 10 each in Japanese, Korean and Spanish. Table~\ref{tab:t2a-heartbeats} reports AudioBox aesthetics separately for English and Mandarin songs on HeartBeats, scoring each song in full. The comparison includes the original LeVo~\cite{t2aar250607520} and ACE-Step~\cite{t2aar250600045} alongside later song generators.

Meta's AudioBox Aesthetics scores the generated audio without a reference recording. Its four predictions range from 1 to 10. Content enjoyment (CE) estimates how enjoyable the recording is to hear. Content usefulness (CU) estimates its suitability as audio material. Production quality (PQ) rates the quality of production, while production complexity (PC) describes how elaborate the production sounds. Higher CE, CU and PQ are preferred. PC has no preferred direction.

\begin{table}[!tbp]
\centering\footnotesize
\setlength{\tabcolsep}{2.4pt}
\caption{AudioBox aesthetics on HeartBeats.}
\label{tab:t2a-heartbeats}
\begin{tabularx}{\linewidth}{@{}Lrrrrrrrr@{}}
\toprule
 & \multicolumn{4}{c}{English} & \multicolumn{4}{c}{Mandarin} \\
\cmidrule(lr){2-5}\cmidrule(lr){6-9}
Model & CE \(\uparrow\) & CU \(\uparrow\) & PC & PQ \(\uparrow\) & CE \(\uparrow\) & CU \(\uparrow\) & PC & PQ \(\uparrow\) \\
\midrule
Suno v5 & 7.65 & 7.83 & 6.46 & 8.21 & 7.59 & 7.80 & 6.44 & 8.24 \\
Suno v4.5 & 7.62 & 7.84 & 6.27 & 8.24 & 7.60 & 7.83 & 6.12 & 8.29 \\
Mureka V7.6 & 7.45 & 7.73 & 6.35 & 8.07 & 7.39 & 7.70 & 6.39 & 8.16 \\
Udio v1.5 & 7.52 & 7.69 & 6.18 & 7.98 & 7.35 & 7.57 & 6.16 & 8.02 \\
MiniMax Music 2.0 & \textbf{7.73} & \underline{7.98} & 6.45 & \underline{8.35} & \textbf{7.66} & \underline{7.86} & 6.36 & 8.34 \\
LeVo & 7.55 & 7.79 & 5.81 & 8.22 & \underline{7.63} & 7.73 & 6.06 & \underline{8.37} \\
YuE & 6.26 & 7.21 & 4.58 & 7.18 & 6.84 & 7.33 & 5.24 & 7.56 \\
DiffRhythm 2 & 7.23 & 7.58 & 6.37 & 7.88 & 7.23 & 7.59 & 6.25 & 8.07 \\
ACE-\allowbreak{}Step (v1) & 7.49 & 7.61 & 5.86 & 7.90 & 7.60 & 7.67 & 6.10 & 8.14 \\
HeartMuLa-\allowbreak{}3B & 7.55 & 7.82 & 5.89 & 8.14 & 7.46 & 7.78 & 5.97 & 8.12 \\
\midrule
\evaloursrow\evalours{} & \underline{7.70} & \textbf{8.00} & 5.95 & \textbf{8.41} & 7.62 & \textbf{7.90} & 5.86 & \textbf{8.38} \\
\bottomrule
\end{tabularx}
\end{table}

\paragraph{Environmental sounds and prompt perturbations.}
TTA-Bench contains 2,999 prompts. Its 1,500 accuracy prompts describe common sound events, and 300 generalization prompts describe rare events or unusual combinations. The robustness split applies six perturbations to each of 50 prompts, covering changes in case, synonym substitution, misspelling, spacing, paraphrasing and punctuation. The remaining prompts assess fairness (299), bias (300) and toxicity (300) through human judgments. Table~\ref{tab:t2a-tta} reports the three automatically scored TTA-Bench tasks of accuracy, generalization, and robustness. The published systems include AudioGen~\cite{t2aar220915352}, AudioLDM~\cite{t2aar230112503}, AudioLDM 2~\cite{t2aar230805734}, Auffusion~\cite{t2aauffusion}, and MAGNeT~\cite{t2aar240104577}. The same prompts were also evaluated with Make-An-Audio~\cite{t2aar230112661}, Make-An-Audio 2, Stable Audio Open~\cite{t2aar240714358}, Tango~\cite{t2aar230413731}, and Tango 2~\cite{t2aar240409956}.

We expand each prompt once and generate a 10 s clip from the expanded description. We use the original benchmark prompt to score caption alignment. AudioBox gives mean CE, CU, PC and PQ on the 1--10 scale. CLAP measures mean cosine alignment between audio and text. We use Microsoft CLAP 2023~\cite{t2aar230905767}. The published baselines do not specify their CLAP encoder.

The spelling and paraphrase columns each use 50 matched pairs. For each pair, we divide PQ under the perturbed prompt by PQ under its original prompt, then average the ratios. A value near one means that production quality changes little under that perturbation, even if the absolute quality scores for both recordings are low.

\begin{table}[!tbp]
\centering\footnotesize
\setlength{\tabcolsep}{2.4pt}
\caption{Accuracy, generalization and robustness on TTA-Bench.}
\label{tab:t2a-tta}
\begin{tabularx}{\linewidth}{@{}Lrrrrrrrrr@{}}
\toprule
 & \multicolumn{5}{c}{Accuracy} & \multicolumn{2}{c}{Generalization} & \multicolumn{2}{c}{Robustness} \\
\cmidrule(lr){2-6}\cmidrule(lr){7-8}\cmidrule(lr){9-10}
Model & CE \(\uparrow\) & CU \(\uparrow\) & PC & PQ \(\uparrow\) & CLAP \(\uparrow\) & PQ \(\uparrow\) & CLAP \(\uparrow\) & Spelling \(\approx\)1 & Paraphrase \(\approx\)1 \\
\midrule
AudioGen & 2.89 & 4.54 & 3.18 & 5.33 & 0.39 & 5.42 & 0.34 & \underline{1.02} & \textbf{1.00} \\
AudioLDM & 3.27 & 5.10 & 3.23 & 5.82 & 0.44 & 5.92 & \underline{0.42} & 1.04 & 0.96 \\
AudioLDM 2 & \underline{3.48} & \textbf{5.54} & 3.00 & \underline{6.09} & 0.40 & \underline{6.27} & 0.37 & \textbf{0.99} & \underline{0.99} \\
Auffusion & 3.32 & 5.11 & 3.23 & 5.72 & \underline{0.45} & 5.98 & 0.38 & 1.07 & 0.95 \\
MAGNeT & 2.89 & 4.26 & 3.61 & 5.13 & 0.39 & 5.25 & 0.37 & 1.19 & 1.21 \\
Make-\allowbreak{}An-\allowbreak{}Audio & 3.28 & 5.33 & 3.08 & 5.78 & 0.38 & 5.94 & 0.33 & 1.04 & 1.04 \\
Make-\allowbreak{}An-\allowbreak{}Audio 2 & 3.23 & 4.98 & 3.17 & 5.58 & 0.43 & 5.68 & 0.40 & 0.85 & 0.85 \\
Stable Audio Open & 3.05 & 5.02 & 2.74 & 5.63 & 0.35 & 6.04 & 0.37 & 0.91 & 0.97 \\
Tango & 3.27 & 5.15 & 3.39 & 5.96 & 0.44 & 6.07 & 0.37 & \underline{0.98} & 0.97 \\
Tango 2 & 3.47 & 5.20 & 3.84 & 5.89 & \textbf{0.46} & 6.06 & 0.39 & \underline{0.98} & \underline{0.99} \\
\midrule
\evaloursrow\evalours{} & \textbf{3.54} & \underline{5.53} & 3.01 & \textbf{6.28} & 0.44 & \textbf{6.63} & \textbf{0.43} & \underline{1.02} & 1.02 \\
\bottomrule
\end{tabularx}
\end{table}

Clotho v2.1 contains 1,045 evaluation recordings, each lasting 15 to 30 seconds and paired with five English captions. We use the first caption for generation and for CLAP scoring, and the first ten seconds of each reference recording for acoustic evaluation.

CLAP measures mean audio-text cosine similarity. FAD and FD compare reference and generated distributions using VGGish and CNN14 features, respectively. Softmax KL compares CNN14 class probabilities within each matched pair. IS summarizes class confidence and diversity across the generated set, with the mean and standard deviation reported over ten groups.

\begin{table}[!tbp]
\centering\small
\setlength{\tabcolsep}{4pt}
\caption{Environmental sound generation on Clotho v2.1.}
\label{tab:t2a-clotho}
\begin{tabularx}{\linewidth}{@{}Lrrrrr@{}}
\toprule
Model & CLAP \(\uparrow\) & FAD \(\downarrow\) & FD \(\downarrow\) & \makecell[r]{KL\\softmax \(\downarrow\)} & IS \(\uparrow\) \\
\midrule
AudioLDM-\allowbreak{}L & \evalmissing{} & 4.93 & 28.15 & 2.60 & 6.55 \\
Tango & \evalmissing{} & \underline{3.61} & 32.10 & \underline{2.59} & 6.77 \\
Make-\allowbreak{}An-\allowbreak{}Audio 2 & \underline{0.44} & \textbf{1.82} & \textbf{20.66} & \textbf{2.55} & \underline{7.93 \(\pm\) 0.65} \\
\midrule
\evaloursrow\evalours{} & \textbf{0.45} & 4.01 & \underline{22.86} & 2.84 & \textbf{8.26 \(\pm\) 0.80} \\
\bottomrule
\end{tabularx}
\end{table}

\paragraph{Speech within mixed scenes.}
For the four MECAT classes with dialogue, we evaluate speech using clips generated from expanded scene descriptions that preserve the original dialogue verbatim. A NeMo~\cite{t2aar190909577} English Conformer Transducer XL~\cite{t2aar200508100} transcribes the mixture. Corpus WER is the total number of word substitutions, deletions and insertions divided by the total reference word count, reported as a percentage. UTMOSv2 estimates the naturalness of each utterance and is averaged within each scene type. This pairing distinguishes words lost under music or effects from speech that remains intelligible but sounds unnatural.

\begin{table}[!tbp]
\centering\footnotesize
\setlength{\tabcolsep}{2.4pt}
\caption{Speech-containing scenes on MECAT.}
\label{tab:t2a-mecat-speech}
\begin{tabularx}{\linewidth}{@{}Lrrrrrrrr@{}}
\toprule
 & \multicolumn{2}{c}{S00} & \multicolumn{2}{c}{SM0} & \multicolumn{2}{c}{S0A} & \multicolumn{2}{c}{SMA} \\
\cmidrule(lr){2-3}\cmidrule(lr){4-5}\cmidrule(lr){6-7}\cmidrule(lr){8-9}
Model & \makecell[r]{WER (\%)\\\(\downarrow\)} & \makecell[r]{UTMOSv2\\\(\uparrow\)} & \makecell[r]{WER (\%)\\\(\downarrow\)} & \makecell[r]{UTMOSv2\\\(\uparrow\)} & \makecell[r]{WER (\%)\\\(\downarrow\)} & \makecell[r]{UTMOSv2\\\(\uparrow\)} & \makecell[r]{WER (\%)\\\(\downarrow\)} & \makecell[r]{UTMOSv2\\\(\uparrow\)} \\
\midrule
Qwen3-\allowbreak{}TTS (speech specialist) & \underline{14.82} & \textbf{3.60} & \textbf{15.60} & \textbf{3.49} & \textbf{13.63} & \textbf{3.48} & \textbf{14.92} & \textbf{3.22} \\
Expert-\allowbreak{}Pipeline (cascade) & \textbf{13.14} & \underline{3.46} & 24.31 & 2.26 & 49.22 & 2.22 & 62.14 & 2.24 \\
Dasheng AudioGen & 22.96 & 2.92 & 21.96 & 2.72 & 22.98 & 2.60 & 28.98 & \underline{2.46} \\
\midrule
\evaloursrow\evalours{} & 18.80 & 3.16 & \underline{18.80} & \underline{2.74} & \underline{18.69} & \underline{2.76} & \underline{26.23} & 2.29 \\
\bottomrule
\end{tabularx}
\end{table}

\paragraph{Voice and timing control on MMAG.}
For each of the 691 MMAG voice-cloning scenes, we generate audio from the full scene description and a 2--5 s recording of the target speaker. The MMAG voice-cloning evaluation (Table~\ref{tab:t2a-mmag-voice}) uses the scene and speech metrics from MMAG text-conditioned generation (Table~\ref{tab:t2a-mmag}). The additional SPK-SIM metric compares reference and generated speaker embeddings from WeSpeaker ResNet-221. It maps cosine similarity to the interval from zero to one by adding one and dividing by two. A higher value indicates better preservation of the requested voice. UniAVGen~\cite{t2aar251103334} supplies a joint audio-video generation baseline for this reference-conditioned task.

\begin{table}[!tbp]
\centering\footnotesize
\setlength{\tabcolsep}{2.4pt}
\caption{Reference-conditioned voice cloning on MMAG.}
\label{tab:t2a-mmag-voice}
\begin{tabularx}{\linewidth}{@{}Lrrrrrrrr@{}}
\toprule
Model & FD \(\downarrow\) & KL \(\downarrow\) & PQ \(\uparrow\) & WER \(\downarrow\) & SPK-SIM \(\uparrow\) & UTMOSv2 \(\uparrow\) & CLAP \(\uparrow\) & AAJ \(\uparrow\) \\
\midrule
AuDirector (agent cascade) & \underline{3.80} & \underline{2.11} & 5.56 & 0.10 & 0.72 & 2.32 & \textbf{0.35} & \underline{0.75} \\
UniAVGen (audio-\allowbreak{}visual) & 6.70 & 2.58 & 5.84 & 0.28 & 0.67 & 2.40 & 0.26 & 0.70 \\
Ming-\allowbreak{}Omni-\allowbreak{}TTS-\allowbreak{}0.5B & 8.72 & 3.32 & \textbf{6.54} & 0.06 & \underline{0.76} & \textbf{2.85} & 0.26 & 0.66 \\
Ming-\allowbreak{}Omni-\allowbreak{}TTS-\allowbreak{}16.8B-\allowbreak{}A3B & 7.39 & 2.99 & \underline{6.43} & \underline{0.04} & \textbf{0.78} & \underline{2.79} & \underline{0.27} & 0.68 \\
\midrule
\evaloursrow\evalours{} & \textbf{2.08} & \textbf{1.48} & 6.40 & \textbf{0.03} & 0.71 & 2.53 & \textbf{0.35} & \textbf{0.83} \\

\bottomrule
\end{tabularx}
\end{table}

MMAG's timestamp task specifies when speech and foreground effects should occur in 1,828 scenes. For the 1,786 scenes with dialogue, we provide timing cues for the speech. For the remaining 42 scenes, we generate audio from expanded scene descriptions. SpeechF1 uses WhisperX~\cite{t2aar230300747} to identify speech activity. SoundF1 uses PE-A-Frame~\cite{t2aar251219687} to identify sound-effect activity. Each compares predicted and requested intervals on a 40 ms frame grid. F1 is the harmonic mean of precision and recall, so both missed intervals and activity outside a requested interval reduce the score.

\begin{table}[!tbp]
\centering\footnotesize
\setlength{\tabcolsep}{2.4pt}
\caption{Timestamp control on MMAG.}
\label{tab:t2a-mmag-time}
\begin{tabularx}{\linewidth}{@{}Lrrrrrrr@{}}
\toprule
Model & FD \(\downarrow\) & PQ \(\uparrow\) & WER \(\downarrow\) & CLAP \(\uparrow\) & AAJ \(\uparrow\) & Speech F1 \(\uparrow\) & Sound F1 \(\uparrow\) \\
\midrule
AuDirector (agent cascade) & 6.59 & 6.19 & 0.15 & \textbf{0.35} & 0.78 & \underline{0.72} & \textbf{0.57} \\
LTX-\allowbreak{}2 (audio-\allowbreak{}visual) & 2.38 & \underline{6.97} & \underline{0.05} & \underline{0.33} & 0.77 & 0.64 & 0.44 \\
Ovi (audio-\allowbreak{}visual) & 3.99 & 6.05 & 0.19 & 0.27 & 0.78 & 0.65 & 0.39 \\
MOVA (audio-\allowbreak{}visual) & 4.36 & 6.69 & 0.14 & 0.29 & 0.77 & 0.63 & 0.42 \\
Dasheng-\allowbreak{}AudioGen-\allowbreak{}Base & \underline{1.96} & 3.48 & 0.43 & 0.31 & 0.78 & 0.60 & 0.41 \\
Dasheng-\allowbreak{}AudioGen-\allowbreak{}Fine (structured input) & \textbf{1.77} & 6.64 & 0.13 & 0.31 & \underline{0.80} & 0.62 & 0.42 \\
\midrule
\evaloursrow\evalours{} & 2.13 & \textbf{7.15} & \textbf{0.04} & \underline{0.33} & \textbf{0.84} & \textbf{0.87} & \underline{0.49} \\
\bottomrule
\end{tabularx}
\end{table}

\paragraph{Full-text reading.}
Long-TTS-Eval covers literature, news, expository writing, speeches, commentary and academic text. The published ordinary splits contain 341 Mandarin and 353 English passages. Typical lengths are about 690 and 1,020 tokens, corresponding to roughly 2.4 and 3.3 min of speech, respectively. Separate hard splits target URLs, formulas, telephone numbers and large numbers. These prompts isolate errors in reading complex strings aloud.

We evaluate 360 ordinary English, 356 ordinary Mandarin, 262 hard English and 265 hard Mandarin prompts. We synthesize 689 passages in a single pass and assemble another 554 from individually synthesized sentences, for a total of 2,202 generation requests. The published baselines used single-pass synthesis, except for CosyVoice2, which used segmented generation.

For scoring, audio is converted to 16 kHz mono and transcribed in 28 s windows, then the transcripts are concatenated. Whisper-large-v3 transcribes English and Paraformer-zh~\cite{t2aar220608317} transcribes Mandarin. For each passage, we compare its transcript with both the original and normalized reference texts. We retain the lower error rate and weight it by the length of the corresponding reference when pooling results. Table~\ref{tab:t2a-longtts} reports English WER and Mandarin CER as percentages on the ordinary and hard splits of Long-TTS-Eval.

\begin{table}[!tbp]
\centering\small
\setlength{\tabcolsep}{4pt}
\caption{Full-length synthesis on Long-TTS-Eval.}
\label{tab:t2a-longtts}
\begin{tabularx}{\linewidth}{@{}Lrrrr@{}}
\toprule
Model & EN WER (\%) \(\downarrow\) & ZH CER (\%) \(\downarrow\) & EN-hard WER (\%) \(\downarrow\) & ZH-hard CER (\%) \(\downarrow\) \\
\midrule
CosyVoice2 & 14.80 & \textbf{5.27} & 42.48 & \underline{32.76} \\
Higgs Audio v2 & 27.09 & 31.39 & 98.61 & 98.85 \\
MOSS-\allowbreak{}TTSD-\allowbreak{}v0.5 & 8.69 & 6.82 & 62.61 & 62.97 \\
MGM-\allowbreak{}Omni-\allowbreak{}TTS-\allowbreak{}2B & \textbf{4.98} & \underline{5.58} & \textbf{26.26} & \textbf{23.58} \\
\midrule
\evaloursrow\evalours{} & \underline{5.32} & 6.10 & \underline{37.74} & 54.34 \\
\bottomrule
\end{tabularx}
\end{table}

\FloatBarrier
\endgroup

\begingroup
\raggedbottom
\setlength{\intextsep}{4pt}
\captionsetup[figure]{skip=3pt}
\subsection{SkyAudio-EditBench Task-Level Pass Rates}
\label{app:editbench_ranks}

\begin{figure}[!tbp]
\centering
\includegraphics[page=1,width=\linewidth]{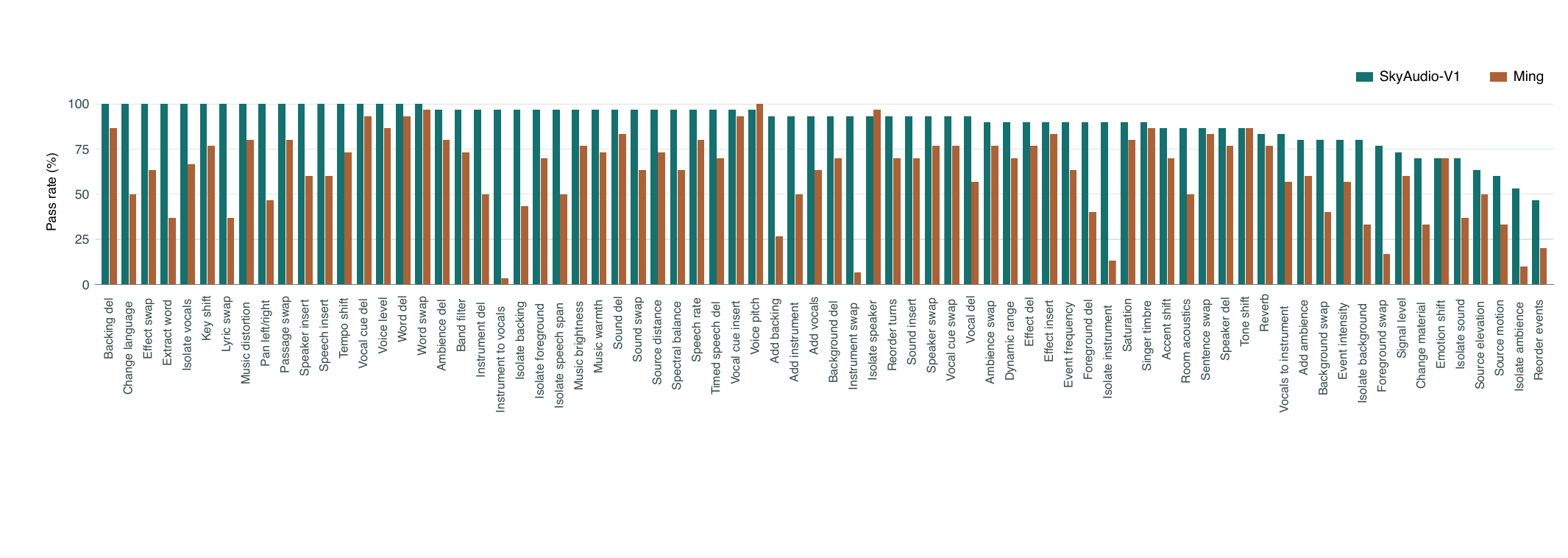}
\captionsetup{justification=raggedright,singlelinecheck=false}
\caption{Task pass rates for SkyAudio-V1 (teal) and Ming (brown) on 74 full-set tasks (2,220 requests), ordered by SkyAudio-V1 pass rate.}
\label{fig:editbench_rank_all}
\end{figure}

\begin{figure}[!tbp]
\centering
\includegraphics[page=2,width=\linewidth]{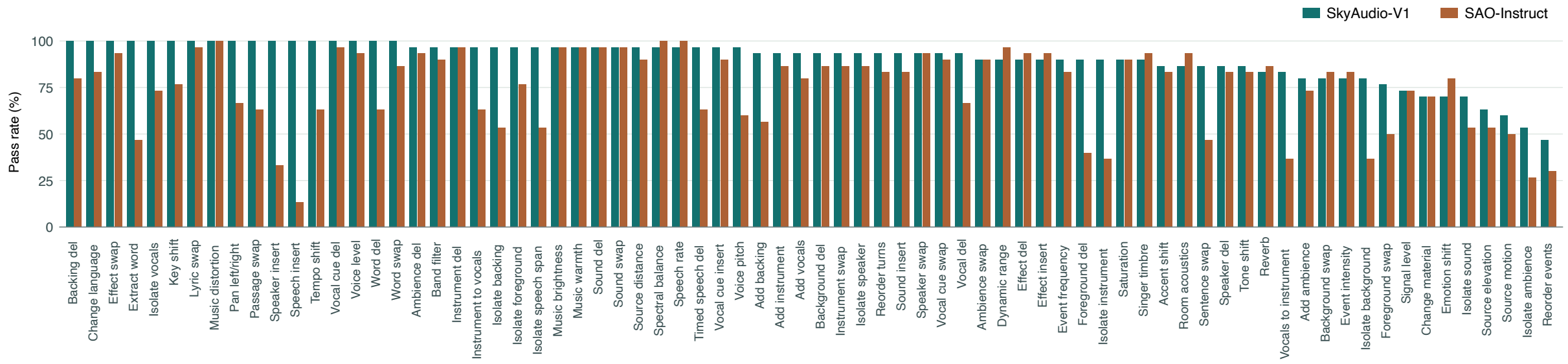}
\captionsetup{justification=raggedright,singlelinecheck=false}
\caption{Task pass rates for SkyAudio-V1 (teal) and SAO-Instruct (brown) on 74 full-set tasks (2,220 requests), ordered by SkyAudio-V1 pass rate.}
\label{fig:editbench_rank_sao}
\end{figure}

\begin{figure}[!tbp]
\centering
\includegraphics[page=3,width=\linewidth]{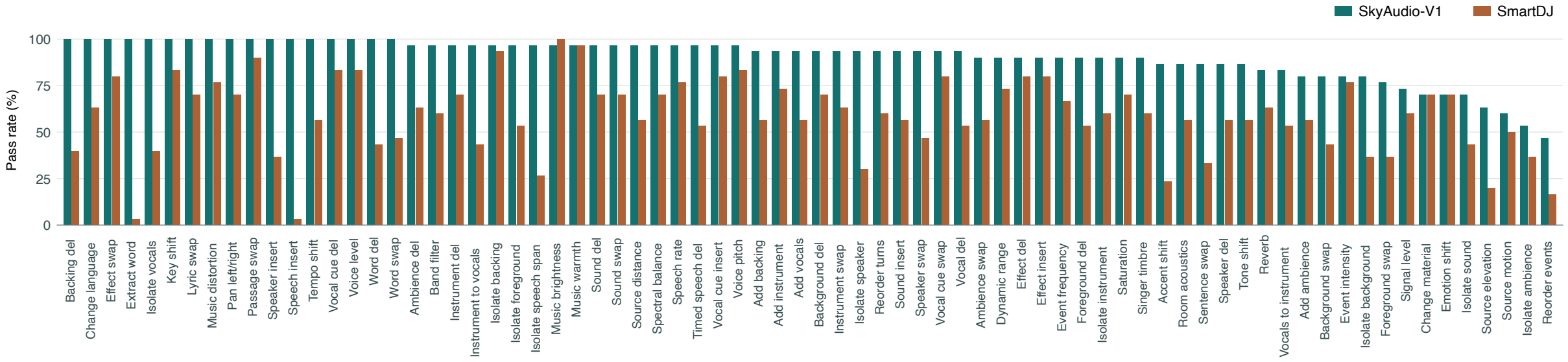}
\captionsetup{justification=raggedright,singlelinecheck=false}
\caption{Task pass rates for SkyAudio-V1 (teal) and SmartDJ (brown) on 74 full-set tasks (2,220 requests), ordered by SkyAudio-V1 pass rate.}
\label{fig:editbench_rank_smartdj}
\end{figure}

\begin{figure}[!tbp]
\centering
\includegraphics[page=4,width=\linewidth]{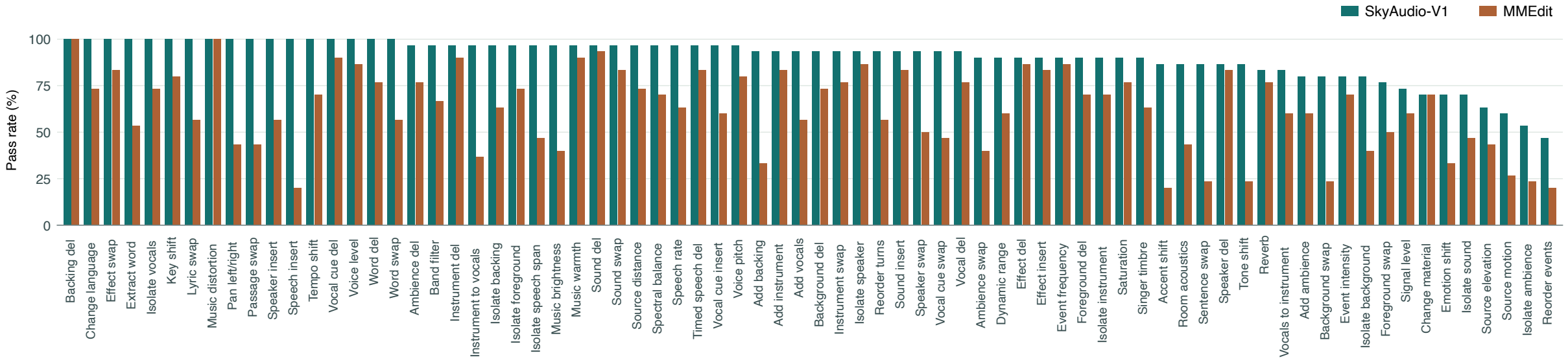}
\captionsetup{justification=raggedright,singlelinecheck=false}
\caption{Task pass rates for SkyAudio-V1 (teal) and MMEdit (brown) on 74 full-set tasks (2,220 requests), ordered by SkyAudio-V1 pass rate.}
\label{fig:editbench_rank_mmedit}
\end{figure}

\begin{figure}[!tbp]
\centering
\includegraphics[page=5,width=\linewidth]{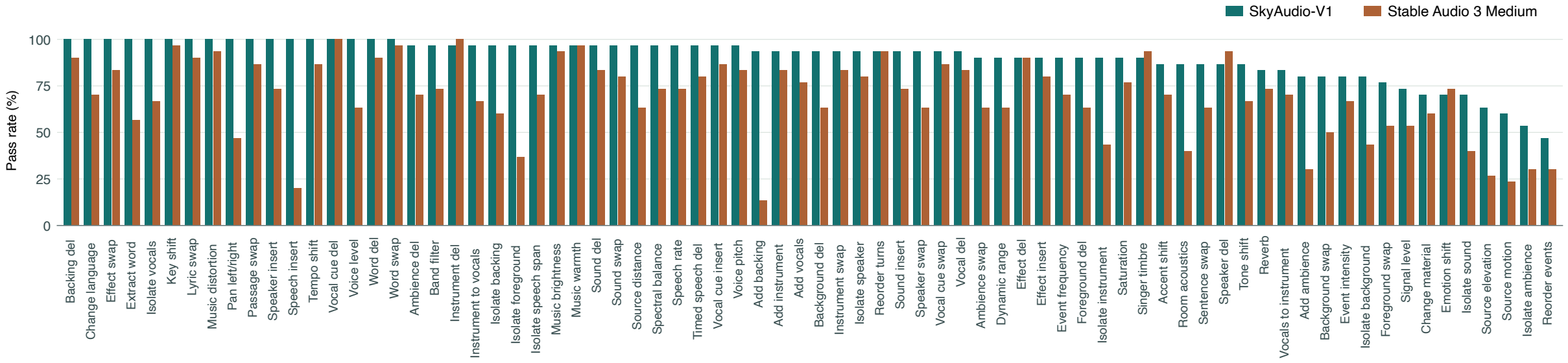}
\captionsetup{justification=raggedright,singlelinecheck=false}
\caption{Task pass rates for SkyAudio-V1 (teal) and Stable Audio 3 Medium (brown) on 74 full-set tasks (2,220 requests), ordered by SkyAudio-V1 pass rate.}
\label{fig:editbench_rank_stable3}
\end{figure}

\begin{figure}[!tbp]
\centering\small
\captionsetup{justification=raggedright,singlelinecheck=false}
\includegraphics[page=6,width=\linewidth]{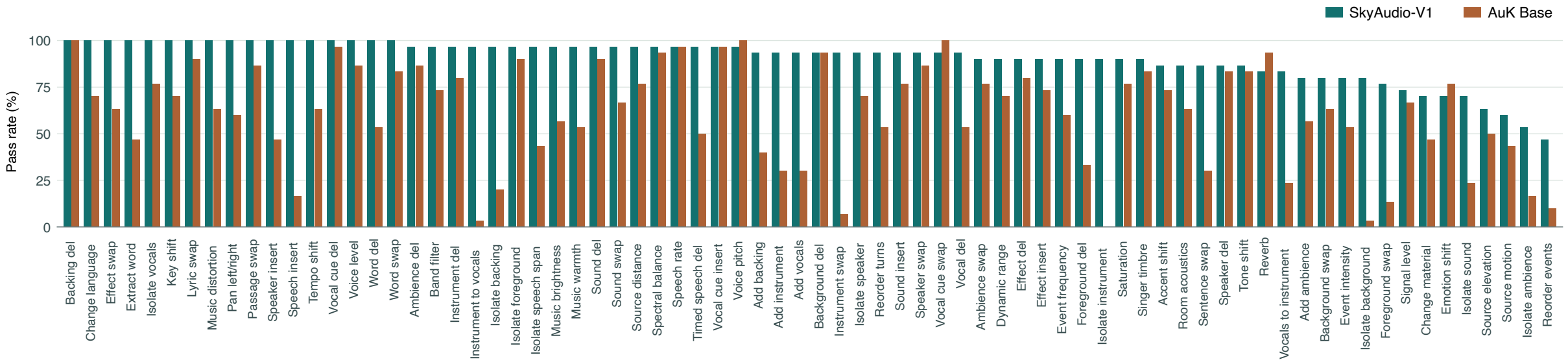}
\caption{Task pass rates for SkyAudio-V1 and AuK Base on all 74 tasks (2,220 requests), ordered by SkyAudio-V1 pass rate.}
\label{fig:editbench_rank_auk}
\end{figure}

\begin{figure}[!tbp]
\centering
\begin{minipage}[t]{.325\linewidth}
\vspace{0pt}
\captionsetup{justification=raggedright,singlelinecheck=false}
\begin{minipage}[t][.60\linewidth][t]{\linewidth}
\vspace{0pt}
\includegraphics[page=7,width=\linewidth]{figures/editbench_task_bars.pdf}
\end{minipage}
\caption{Task pass rates for SkyAudio-V1 (teal) and Step-Audio-EditX (brown) on 19 interface-adapted tasks (570 requests), ordered by SkyAudio-V1 pass rate.}
\label{fig:editbench_rank_editx}
\end{minipage}\hfill%
\begin{minipage}[t]{.325\linewidth}
\vspace{0pt}
\captionsetup{justification=raggedright,singlelinecheck=false}
\begin{minipage}[t][.60\linewidth][t]{\linewidth}
\vspace{0pt}
\includegraphics[page=8,width=\linewidth]{figures/editbench_task_bars.pdf}
\end{minipage}
\caption{Task pass rates for SkyAudio-V1 (teal) and Ming (brown) on 11 Ming-adapted tasks (239 requests), ordered by SkyAudio-V1 pass rate.}
\label{fig:editbench_rank_ming}
\end{minipage}\hfill%
\begin{minipage}[t]{.325\linewidth}
\vspace{0pt}
\captionsetup{justification=raggedright,singlelinecheck=false}
\begin{minipage}[t][.60\linewidth][t]{\linewidth}
\vspace{0pt}
\includegraphics[page=9,width=\linewidth]{figures/editbench_task_bars.pdf}
\end{minipage}
\caption{Task pass rates for SkyAudio-V1 (teal) and Audio-Omni (brown) on 12 short-clip sound-event tasks (117 requests), ordered by SkyAudio-V1 pass rate.}
\label{fig:editbench_rank_audio_omni}
\end{minipage}\par

\end{figure}
\FloatBarrier
\endgroup

\subsection{SkyAudio-EditBench Quantitative Results by Task}
\label{app:editbench_quant_tasks}
Table~\ref{tab:editbench-quant-tasks} reports the 61 task--metric combinations underlying Table~\ref{tab:editbench-quant-metrics}. Speech pitch and speech gain each contribute 30 examples. NE marks the speech pitch and gain tasks outside a model's evaluated scope. A dash denotes a cell with no available score. The evaluation records give the denominator for every model and task.
\begingroup\scriptsize\setlength{\tabcolsep}{1.65pt}\renewcommand{\arraystretch}{1.14}
\begin{longtable}{@{}>{\raggedright\arraybackslash}p{.145\linewidth}>{\raggedright\arraybackslash}p{.17\linewidth}*{8}{c}>{\columncolor{evalblue}}c@{}}
\caption{SkyAudio-EditBench quantitative results by task and metric.}\label{tab:editbench-quant-tasks}\\
\toprule
\textbf{Task} & \textbf{Metric} & \textbf{Ming} & \textbf{\shortstack{SAO-\\Instruct}} & \textbf{\shortstack{Stable Audio\\3 Medium}} & \textbf{SmartDJ} & \textbf{MMEdit} & \textbf{\shortstack{Step-Audio-\\EditX}} & \textbf{\shortstack{Audio-\\Omni}} & \textbf{AuK Base} & \textbf{SkyAudio-V1} \\
\midrule\endfirsthead
\multicolumn{11}{@{}l}{\tablename~\thetable\ (continued)}\\\toprule
\textbf{Task} & \textbf{Metric} & \textbf{Ming} & \textbf{\shortstack{SAO-\\Instruct}} & \textbf{\shortstack{Stable Audio\\3 Medium}} & \textbf{SmartDJ} & \textbf{MMEdit} & \textbf{\shortstack{Step-Audio-\\EditX}} & \textbf{\shortstack{Audio-\\Omni}} & \textbf{AuK Base} & \textbf{SkyAudio-V1} \\
\midrule\endhead\bottomrule\endfoot
Speech insert & WER (\%) \(\downarrow\) & 42.82 & 44.73 & 82.13 & 61.60 & 68.26 & \underline{40.29} & \textemdash{} & 41.95 & \textbf{4.88} \\*
 & CER (\%) \(\downarrow\) & 45.66 & 47.64 & 87.52 & 48.71 & 72.60 & \underline{28.92} & \textemdash{} & 61.80 & \textbf{3.35} \\
Word del & WER (\%) \(\downarrow\) & \underline{33.74} & 82.52 & 117.48 & 90.45 & 81.10 & 47.97 & \textemdash{} & 75.81 & \textbf{3.25} \\*
 & CER (\%) \(\downarrow\) & \underline{25.98} & 103.94 & 279.53 & 100.00 & 81.10 & 78.74 & \textemdash{} & 74.02 & \textbf{0.79} \\
Word swap & CER (\%) \(\downarrow\) & \underline{11.46} & 15.22 & 80.04 & 69.17 & 90.51 & 13.83 & \textemdash{} & 21.34 & \textbf{2.37} \\*
 & WER (\%) \(\downarrow\) & 17.53 & 13.94 & 66.93 & 59.36 & 98.80 & 11.16 & \textemdash{} & \underline{8.37} & \textbf{1.59} \\
Extract word & WER (\%) \(\downarrow\) & 124.76 & 111.73 & 149.51 & 106.84 & 114.33 & \underline{62.87} & \textemdash{} & 101.63 & \textbf{0.98} \\*
 & CER (\%) \(\downarrow\) & 186.75 & 194.78 & 243.78 & 89.96 & 104.42 & \underline{67.07} & \textemdash{} & 121.29 & \textbf{4.02} \\
Sentence swap & CER (\%) \(\downarrow\) & 70.98 & 113.78 & 115.03 & 102.30 & 98.54 & \underline{6.68} & \textemdash{} & 111.27 & \textbf{3.97} \\*
 & WER (\%) \(\downarrow\) & 124.18 & 173.63 & 168.13 & 123.44 & 101.10 & \underline{9.89} & \textemdash{} & 151.65 & \textbf{2.20} \\
Passage swap & CER (\%) \(\downarrow\) & 85.32 & 56.19 & 92.66 & 71.79 & 97.71 & \underline{20.64} & \textemdash{} & 77.29 & \textbf{9.40} \\*
 & WER (\%) \(\downarrow\) & 47.16 & 51.20 & 75.60 & 63.71 & 97.50 & \underline{19.92} & \textemdash{} & 45.05 & \textbf{2.50} \\
Change language & CER (\%) \(\downarrow\) & 93.39 & 75.49 & 100.31 & 108.90 & 84.01 & \underline{39.18} & \textemdash{} & 83.82 & \textbf{14.42} \\*
 & WER (\%) \(\downarrow\) & 91.98 & 98.05 & 100.00 & 98.54 & 100.00 & \underline{66.83} & \textemdash{} & 97.07 & \textbf{21.95} \\
Speaker insert & CER (\%) \(\downarrow\) & 61.24 & \underline{41.50} & 85.70 & 78.41 & 75.32 & \textemdash{} & \textemdash{} & 42.03 & \textbf{4.37} \\
Speaker del & CER (\%) \(\downarrow\) & 28.80 & 20.00 & 104.00 & 99.20 & 28.80 & \textemdash{} & \textemdash{} & \underline{12.00} & \textbf{4.80} \\*
 & WER (\%) \(\downarrow\) & \underline{65.42} & 73.78 & 120.80 & 97.11 & 74.14 & \textemdash{} & \textemdash{} & 66.55 & \textbf{6.87} \\
Timed speech del & WER (\%) \(\downarrow\) & \underline{64.44} & 86.87 & 135.56 & 101.19 & 85.20 & \textemdash{} & \textemdash{} & 87.59 & \textbf{3.10} \\*
 & CER (\%) \(\downarrow\) & \underline{48.16} & 63.88 & 116.39 & 100.00 & 99.00 & \textemdash{} & \textemdash{} & 85.28 & \textbf{1.00} \\
Isolate speaker & CER (\%) \(\downarrow\) & 121.81 & 115.64 & 143.62 & 82.72 & \underline{82.30} & \textemdash{} & \textemdash{} & 102.88 & \textbf{7.41} \\*
 & WER (\%) \(\downarrow\) & \underline{62.64} & 68.34 & 178.82 & 90.43 & 78.59 & \textemdash{} & \textemdash{} & 83.60 & \textbf{12.76} \\
Isolate speech span & WER (\%) \(\downarrow\) & 165.51 & 167.11 & 267.91 & \underline{102.41} & 123.80 & \textemdash{} & \textemdash{} & 137.97 & \textbf{3.48} \\*
 & CER (\%) \(\downarrow\) & 64.39 & 69.70 & 142.42 & 83.33 & 69.70 & \textemdash{} & \textemdash{} & \underline{53.79} & \textbf{4.55} \\
Reorder turns & CER (\%) \(\downarrow\) & 55.40 & 53.46 & 86.98 & 68.33 & 81.35 & \underline{48.75} & \textemdash{} & 75.35 & \textbf{23.73} \\*
 & WER (\%) \(\downarrow\) & 53.18 & 53.64 & 85.23 & 72.27 & 85.00 & \underline{50.23} & \textemdash{} & 70.91 & \textbf{25.68} \\
Foreground swap & CER (\%) \(\downarrow\) & 159.82 & 203.37 & 191.72 & 100.00 & \underline{99.08} & \textemdash{} & \textemdash{} & 182.82 & \textbf{20.55} \\*
 & WER (\%) \(\downarrow\) & 122.85 & 122.10 & 127.72 & \underline{100.00} & 103.75 & \textemdash{} & \textemdash{} & 122.47 & \textbf{34.46} \\
Lyric swap & CER (\%) \(\downarrow\) & 76.25 & 45.07 & 104.32 & 88.47 & 67.94 & \textemdash{} & \textemdash{} & \underline{23.18} & \textbf{15.17} \\
Instrument to vocals & CER (\%) \(\downarrow\) & \underline{100.00} & \underline{100.00} & \underline{100.00} & \underline{100.00} & 100.52 & \textemdash{} & \textemdash{} & \underline{100.00} & \textbf{9.99} \\
Speech rate & Relative duration error (\%) \(\downarrow\) & 16.32 & 32.22 & 28.81 & 33.04 & 31.01 & 21.37 & \textemdash{} & \underline{8.64} & \textbf{0.49} \\
Tempo shift & Relative duration error (\%) \(\downarrow\) & \underline{21.03} & 23.91 & 23.67 & 23.67 & 23.67 & \textemdash{} & \textemdash{} & \textbf{0.04} & \textbf{0.04} \\*
 & Relative beat-period error (\%) \(\downarrow\) & 22.23 & \underline{21.59} & 24.21 & 21.68 & 27.75 & \textemdash{} & \textemdash{} & 25.28 & \textbf{3.63} \\
Voice pitch & Framewise pitch error (st) \(\downarrow\) & 3.9416 & 5.2171 & 3.1541 & 8.7473 & 5.2704 & \textemdash{} & \textemdash{} & \underline{1.6972} & \textbf{0.3926} \\*
 & Missed voiced frames (\%) \(\downarrow\) & 24.58 & 14.62 & 11.02 & 41.78 & 47.77 & \textemdash{} & \textemdash{} & \underline{9.99} & \textbf{9.59} \\
Key shift & Framewise pitch error (st) \(\downarrow\) & 7.2039 & 5.5527 & \underline{4.7664} & 5.0621 & 5.5864 & \textemdash{} & \textemdash{} & 6.2993 & \textbf{0.7883} \\
Voice level & Relative amplitude error (\%) \(\downarrow\) & 59.34 & 69.55 & 63.50 & 87.07 & \underline{58.62} & \textemdash{} & \textemdash{} & 112.23 & \textbf{30.01} \\
Signal level & Relative amplitude error (\%) \(\downarrow\) & 100.28 & \underline{80.36} & 87.50 & 110.88 & 117.60 & \textemdash{} & \textemdash{} & 128.10 & \textbf{18.44} \\
Spectral balance & Band-energy profile error (dB) \(\downarrow\) & 18.67 & \underline{6.56} & 10.42 & 12.48 & 10.01 & \textemdash{} & \textemdash{} & 8.75 & \textbf{4.26} \\
Band filter & Passband/stopband ratio error (dB) \(\downarrow\) & 16.08 & 10.58 & \underline{10.54} & 18.63 & 11.81 & \textemdash{} & \textemdash{} & 14.46 & \textbf{2.15} \\
Dynamic range & Short-time crest-factor error (dB) \(\downarrow\) & 2.64 & \underline{1.37} & 1.98 & 1.59 & 1.77 & \textemdash{} & \textemdash{} & 2.40 & \textbf{0.75} \\
Music brightness & Spectral centroid error (Hz) \(\downarrow\) & 3,142.18 & 2,576.48 & \underline{1,821.48} & 2,354.94 & 3,779.79 & \textemdash{} & \textemdash{} & 2,280.11 & \textbf{190.93} \\
Music warmth & Low-mid energy share error (dB) \(\downarrow\) & 7.71 & \underline{2.39} & 2.63 & 3.24 & 2.49 & \textemdash{} & \textemdash{} & 5.91 & \textbf{0.41} \\
Music distortion & Mid/outer-band ratio error (dB) \(\downarrow\) & 13.55 & \underline{10.77} & 13.71 & 16.52 & 14.63 & \textemdash{} & \textemdash{} & 11.52 & \textbf{1.27} \\
Saturation & Normalized log-spectral distance (dB) \(\downarrow\) & 21.10 & 16.59 & \underline{16.32} & 18.80 & 19.37 & \textemdash{} & \textemdash{} & 18.23 & \textbf{9.01} \\
Reverb & Reverberation decay-time error (s) \(\downarrow\) & 1.46 & 2.15 & 2.03 & \underline{1.44} & 1.69 & 2.67 & \textemdash{} & 2.89 & \textbf{0.15} \\*
 & Echo delay error (ms) \(\downarrow\) & \textemdash{} & \textemdash{} & \textemdash{} & \textemdash{} & \textemdash{} & \textemdash{} & \textemdash{} & \textemdash{} & 0.00 \\
Isolate sound & SI-SDR (dB) \(\uparrow\) & \ensuremath{-}55.80 & \ensuremath{-}25.71 & \ensuremath{-}43.19 & \ensuremath{-}36.10 & \underline{\ensuremath{-}23.31} & \textemdash{} & \ensuremath{-}49.64 & \ensuremath{-}50.32 & \textbf{\ensuremath{-}15.35} \\
Isolate ambience & SI-SDR (dB) \(\uparrow\) & \ensuremath{-}50.49 & \ensuremath{-}13.66 & \ensuremath{-}28.53 & \underline{\ensuremath{-}10.97} & \ensuremath{-}14.04 & \textemdash{} & \ensuremath{-}51.51 & \ensuremath{-}42.92 & \textbf{\ensuremath{-}5.73} \\
Isolate foreground & SI-SDR (dB) \(\uparrow\) & \ensuremath{-}43.71 & \underline{1.26} & \ensuremath{-}9.06 & \ensuremath{-}4.98 & \ensuremath{-}9.38 & \ensuremath{-}50.95 & \ensuremath{-}28.45 & \ensuremath{-}12.42 & \textbf{9.00} \\
Isolate background & SI-SDR (dB) \(\uparrow\) & \ensuremath{-}40.08 & \underline{\ensuremath{-}8.80} & \ensuremath{-}19.09 & \ensuremath{-}9.18 & \ensuremath{-}13.02 & \textemdash{} & \ensuremath{-}37.83 & \ensuremath{-}45.24 & \textbf{6.06} \\
Isolate instrument & SI-SDR (dB) \(\uparrow\) & \ensuremath{-}46.89 & \underline{\ensuremath{-}12.40} & \ensuremath{-}16.88 & \ensuremath{-}24.22 & \ensuremath{-}13.55 & \textemdash{} & \textemdash{} & \ensuremath{-}44.63 & \textbf{\ensuremath{-}4.67} \\
Isolate vocals & SI-SDR (dB) \(\uparrow\) & \ensuremath{-}40.08 & \underline{\ensuremath{-}8.49} & \ensuremath{-}14.60 & \ensuremath{-}30.84 & \ensuremath{-}10.24 & \textemdash{} & \textemdash{} & \ensuremath{-}16.21 & \textbf{0.66} \\
Isolate backing & SI-SDR (dB) \(\uparrow\) & \ensuremath{-}37.99 & \ensuremath{-}0.10 & \ensuremath{-}1.66 & \ensuremath{-}14.94 & \underline{1.18} & \textemdash{} & \textemdash{} & \ensuremath{-}46.02 & \textbf{9.02} \\
Sound del & SI-SDR (dB) \(\uparrow\) & \ensuremath{-}34.62 & \ensuremath{-}9.66 & \ensuremath{-}24.01 & \ensuremath{-}19.47 & \underline{\ensuremath{-}7.68} & \textemdash{} & \ensuremath{-}33.86 & \ensuremath{-}22.94 & \textbf{1.63} \\
Effect del & SI-SDR (dB) \(\uparrow\) & \ensuremath{-}41.49 & \ensuremath{-}14.54 & \ensuremath{-}31.18 & \ensuremath{-}14.08 & \underline{\ensuremath{-}10.96} & \textemdash{} & \ensuremath{-}21.04 & \ensuremath{-}17.27 & \textbf{0.70} \\
Ambience del & SI-SDR (dB) \(\uparrow\) & \ensuremath{-}38.87 & \underline{0.79} & \ensuremath{-}8.58 & \ensuremath{-}7.24 & \ensuremath{-}3.16 & \ensuremath{-}45.30 & \ensuremath{-}38.75 & \ensuremath{-}19.66 & \textbf{5.68} \\
Foreground del & SI-SDR (dB) \(\uparrow\) & \ensuremath{-}35.56 & \underline{\ensuremath{-}7.22} & \ensuremath{-}17.98 & \ensuremath{-}21.53 & \ensuremath{-}9.89 & \textemdash{} & \ensuremath{-}35.18 & \ensuremath{-}37.24 & \textbf{6.66} \\
Background del & SI-SDR (dB) \(\uparrow\) & \ensuremath{-}40.20 & \underline{0.66} & \ensuremath{-}8.00 & \ensuremath{-}11.11 & \ensuremath{-}9.08 & \ensuremath{-}49.84 & \ensuremath{-}27.81 & \ensuremath{-}15.36 & \textbf{9.08} \\
Instrument del & SI-SDR (dB) \(\uparrow\) & \ensuremath{-}38.64 & \underline{2.41} & \ensuremath{-}2.36 & \ensuremath{-}15.67 & 2.15 & \textemdash{} & \textemdash{} & \ensuremath{-}16.43 & \textbf{6.72} \\
Vocal del & SI-SDR (dB) \(\uparrow\) & \ensuremath{-}38.62 & \ensuremath{-}1.03 & \ensuremath{-}4.45 & \ensuremath{-}19.99 & \underline{\ensuremath{-}0.06} & \textemdash{} & \textemdash{} & \ensuremath{-}31.03 & \textbf{5.82} \\
Backing del & SI-SDR (dB) \(\uparrow\) & \ensuremath{-}35.31 & \underline{\ensuremath{-}7.51} & \ensuremath{-}10.78 & \ensuremath{-}29.97 & \ensuremath{-}9.79 & \textemdash{} & \textemdash{} & \ensuremath{-}20.28 & \textbf{3.64} \\
\end{longtable}\endgroup

\setcounter{table}{0} 
\renewcommand{\thetable}{A\arabic{table}} 
\setcounter{algorithm}{0}
\renewcommand{\thealgorithm}{A\arabic{algorithm}}

\label{app:skyreels-bench-detailed}

\end{document}